\RequirePackage[l2tabu, orthodox]{nag}
\documentclass[12pt]{article}

\newif\ifanonymous
\anonymousfalse

\newif\ifmtpro
\newif\ifsimple
\newif\ifhipster

\mtprotrue

\ifmtpro
\usepackage[T1]{fontenc}
\usepackage[full]{textcomp}
\usepackage{newtxtext}
\usepackage{cabin}
\usepackage[varqu,varl]{inconsolata}
\usepackage[final,expansion=alltext]{microtype}
\usepackage[english]{babel}

\usepackage{amsmath}
\usepackage{amssymb}
\usepackage{mathptmx}

\usepackage{bm}
\fi

\ifsimple
\usepackage[T1]{fontenc}
\usepackage{newtxtext}
\usepackage{bm}
\usepackage{amsthm}
\usepackage{newtxmath}
\usepackage[bb=mt,cal=mt]{mathalpha}
\fi

\ifhipster
\usepackage{ccfonts}
\usepackage[T1]{fontenc}
\usepackage{textcomp}
\usepackage[final]{microtype}
\usepackage[english]{babel}

\usepackage{amssymb}
\usepackage[bb=mt,cal=mt]{mathalpha}
\usepackage{upgreek}

\usepackage{everysel}
\EverySelectfont{\fontdimen2\font=0.4em\fontdimen3\font=0.2em\fontdimen4\font=0.1em\fontdimen7\font=0.1em\hyphenchar\font=`\-}
\usepackage{bm}

\fi

\usepackage{amsmath}
\usepackage{amsthm}
\usepackage{amsfonts}
\usepackage{thmtools}
\usepackage{mathtools}

\usepackage[parfill]{parskip}
\usepackage{afterpage}
\usepackage{setspace}

\RequirePackage[bf,tiny]{titlesec}

\usepackage[
paper  = letterpaper,
left   = 1.25in,
right  = 1.25in,
top    = 1.0in,
bottom = 1.0in,
]{geometry}

\usepackage[usenames,dvipsnames]{xcolor}

\usepackage{lineno}
\usepackage[colorinlistoftodos,
prependcaption,
textsize=footnotesize,
backgroundcolor=blue!10,
linecolor=black!10,
bordercolor=yellow!20]{todonotes}

\usepackage{graphicx}
\usepackage[labelfont=bf]{caption}
\usepackage[format=hang]{subcaption}

\usepackage[algoruled,ruled,vlined]{algorithm2e}

\usepackage{listings}
\usepackage{fancyvrb}
\fvset{fontsize=\normalsize}

\lstdefinestyle{mystyle}{
    commentstyle=\color{OliveGreen},
    keywordstyle=\color{BurntOrange},
    numberstyle=\tiny\color{black!60},
    stringstyle=\color{darkblue},
    basicstyle=\ttfamily,
    breakatwhitespace=false,
    breaklines=true,
    captionpos=b,
    keepspaces=true,
    numbers=left,
    numbersep=5pt,
    showspaces=false,
    showstringspaces=false,
    showtabs=false,
    tabsize=2
}
\usepackage{enumitem}

\usepackage{natbib}
\usepackage[colorlinks,linktoc=all]{hyperref}
\usepackage[all]{hypcap}
\hypersetup{citecolor=MidnightBlue}
\hypersetup{urlcolor=MidnightBlue}
\hypersetup{linkcolor=black}

\usepackage[nameinlink]{cleveref}
\creflabelformat{equation}{#1#2#3}
\crefname{equation}{eq.}{eqs.}
\Crefname{equation}{Eq.}{Eqs.}
\Crefname{problem}{Problem}{Problem}
\Crefname{section}{\S}{\S}

\usepackage
[acronym,nowarn,section,nogroupskip,nonumberlist]{glossaries}
\glsdisablehyper{}
\setglossarystyle{long3col}
\makeglossaries

\usepackage{blindtext}
\usepackage{framed}

\usepackage{booktabs}
\usepackage{multirow}
\usepackage{longtable}
\usepackage{etoolbox,siunitx}
\robustify\bfseries
\newcommand{\dd}{\mathrm{d}}

\DeclareMathOperator*{\argmax}{arg\,max}
\DeclareMathOperator*{\argmin}{arg\,min}

\newcommand{\GradW}{\nabla_{\textbf{W2}}}

\newcommand{\EE}[2]{\mathbb{E}_{#1}\left[#2\right]}

\newcommand{\KL}[2]{D_{\textsc{KL}}\left( #1 \parallel #2\right)}

\newcommand{\rmp}{\mathrm{p}}

\newcommand{\cC}{\mathcal{C}}

\newcommand{\cE}{\mathcal{E}}
\newcommand{\cF}{\mathcal{F}}
\newcommand{\cG}{\mathcal{G}}

\newcommand{\cL}{\mathcal{L}}

\newcommand{\cN}{\mathcal{N}}
\newcommand{\cO}{\mathcal{O}}
\newcommand{\cP}{\mathcal{P}}
\newcommand{\cQ}{\mathcal{Q}}

\newcommand{\cU}{\mathcal{U}}

\newcommand{\cW}{\mathcal{W}}
\newcommand{\cX}{\mathcal{X}}

\newcommand{\cZ}{\mathcal{Z}}

\newcommand{\bv}{\bm{v}}
\newcommand{\bw}{\bm{w}}
\newcommand{\bx}{\bm{x}}

\newcommand{\bz}{\bm{z}}

\renewcommand{\H}{\mathbb{H}}
\newcommand{\I}{\mathbb{I}}

\newcommand{\diverge}{\textsc{d}}

\makeatother

\theoremstyle{plain} \newtheorem{lemma}{\textbf{Lemma}} 
\newtheorem{theorem}{\textbf{Theorem}}
\newtheorem{corollary}{\textbf{Corollary}} \newtheorem{assumption}{\textbf{Assumption}}

 \newtheorem{definition}{\textbf{Definition}}

\newtheorem{proposition}{\textbf{Proposition}}

\theoremstyle{definition}

\newtheorem{model}{\textbf{Model}}

\newcommand{\R}{\mathbb{R}}

\newcommand{\W}{\mathbb{W}}
\renewcommand{\P}{\mathbb{P}}

\newcommand{\X}{\mathcal{X}}

\newcommand{\iid}{\stackrel{iid}{\sim}}

\newcommand{\rmq}{\textrm{q}}
\newcommand{\p}{\textrm{p}}
\newcommand{\q}{\textrm{q}}

\usepackage{cleveref}
\crefname{proposition}{Proposition}{Proposition}
\crefname{assumption}{Assumption}{Assumptions}
\crefname{equation}{eq.}{eqs.}
\Crefname{equation}{Eq.}{Eqs.}
\crefname{observation}{Observation}{Observation}
\Crefname{algocf}{Algorithm}{Algorithms}
\crefname{algocf}{algorithm}{algorithms}

\newcounter{problem}
\newenvironment{problem}[1][]{\refstepcounter{problem}\equation

}{\endequation}

\crefname{problem}{problem}{problems}
\Crefname{problem}{Problem}{Problems}

\newcommand{\init}{\textrm{init}}

\newcommand{\TV}{\textsc{TV}}

\usepackage{tikz}
\usetikzlibrary{trees}
\usepackage{xcolor}
\numberwithin{equation}{section}

\newcommand{\drvbdisplayspacing}{\setlength{\abovedisplayskip}{3pt}\setlength{\belowdisplayskip}{3pt}\setlength{\abovedisplayshortskip}{2pt}\setlength{\belowdisplayshortskip}{2pt}}
\everydisplay\expandafter{\the\everydisplay\drvbdisplayspacing}

\ifanonymous
  \hypersetup{pdfauthor={}}
\fi

\begin{document}
\savegeometry{drvb-appendix-layout}
\newgeometry{left=1in,right=1in,top=1in,bottom=1in}
\begingroup
\doublespacing
\setlength{\parindent}{1.5em}
\setlength{\parskip}{0pt plus 1pt}
\captionsetup{font={normalsize,doublespacing}}

\begin{center}
  {\Large\bfseries Distributionally Robust Posterior Sampling: A Variational Approach} \\
  \ifanonymous\else
  Bohan Wu \quad Pei Tian \quad Yixin Wang \quad David Blei \\
  Columbia University
  \fi
  \vspace{0.25in}
\end{center}
\begin{abstract}
\normalsize
We study the problem of distributionally robust Bayesian inference when the observed data distribution is contaminated. We propose \emph{Distributionally Robust Variational Bayes} (DRVB), a generalized Bayes method designed to limit the effect of data contamination on the posterior. The idea is to solve a minimax variational Bayes problem over an ambiguity set around the empirical distribution. Our theoretical results establish asymptotic guarantees and finite-sample robustness guarantees under several contamination models. Computationally, we develop a sampling algorithm using gradient flows on probability spaces. In numerical experiments, we apply DRVB to Bayesian linear models and probabilistic principal component analysis. We find that DRVB succeeds at generating robust posterior samples from contaminated data, while the comparison methods suffer from contamination-induced bias.
\end{abstract}

\clearpage
\section{Introduction}
The goal of a distributionally robust procedure is to draw inferences about a target population when the observed data come from a different distribution \citep{Blanchet2019,DuchiNamkoong2021DROTheory,huber1964robust}. The data distribution may shift due to the way the data are collected. For example, patient movement during acquisition can produce artifacts in brain MRI scans \citep{RobinMedical2019}. The data may also be contaminated by outliers or altered through data poisoning attacks \citep{barreno2010security,biggio2012poisoning,steinhardt2017certified,tran2018spectral}.

In the Bayesian setting, the target of inference is the posterior
$\rmp(\theta\mid\bx)$, where $\theta$ is the latent variable and $\bx$ consists of observations drawn
from a population distribution $\rmp_0$. When only contaminated
observations $\bx^{\text{dirty}}$ from a distribution
$\rmp_0^{\text{dirty}}$ are available, a procedure produces a
generalized posterior $\rmq(\theta)$ from these observations.
We call the procedure distributionally robust if, under a specified
contamination model, the discrepancy between $\rmq(\theta)$ and
the clean posterior $\rmp(\theta\mid\bx)$ is controlled by
the degree of contamination measured by some
distributional divergence.

In this paper, we introduce \emph{Distributionally Robust Variational Bayes (DRVB)}. DRVB solves a variational Bayes problem against the worst-case data distribution in a neighborhood of the empirical distribution.
Under the conditions in \Cref{sect-robustness}, the resulting \emph{distributionally robust posterior} remains close to the clean posterior.

\begin{figure}[t]
    \centering
    \includegraphics[width=\textwidth]{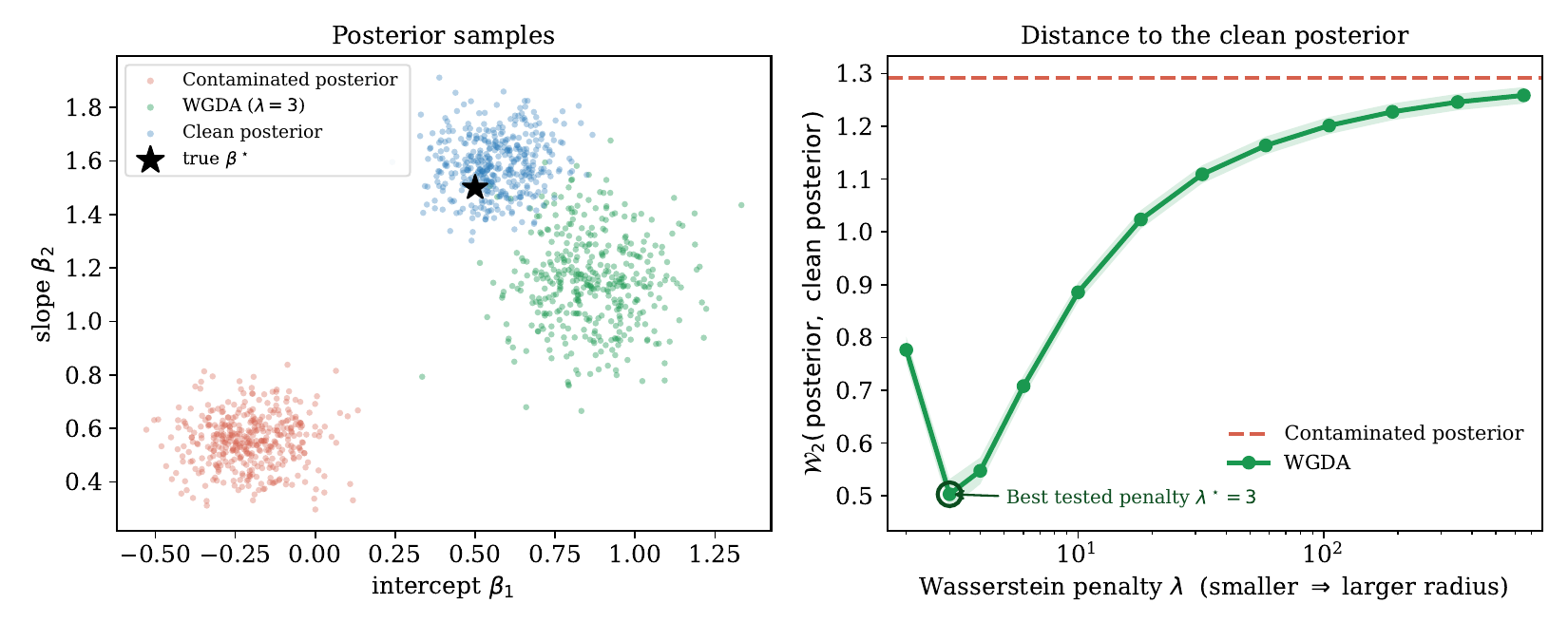}
    \caption{In the linear regression example, DRVB debiases the posterior toward the clean posterior, and the radius of the ambiguity set controls how much of the bias it removes. Left: posterior samples of the coefficients $(\beta_1,\beta_2)$. Contamination pulls the Langevin Monte Carlo (LMC) posterior samples away from the true $\beta^\star$, while DRVB at the optimal choice of the tuning parameter $\lambda$ returns most of the way to the clean posterior. Right: the $\W_2$ distance between the WGDA posterior and the clean posterior against the penalty $\lambda$. The distance is minimized at an optimal radius $\lambda^\star$, recovering about $60\%$ of the contamination bias, with larger $\lambda$ under-correcting and smaller $\lambda$ over-correcting. WGDA uses $p=3$.}
    \label{fig:reg_intro}
\end{figure}

\subsection{Related Work} \label{sec-related-works}
This work relates to three threads of research: robust Bayesian analysis, distributionally robust optimization, and generalized Bayes.

\textbf{Robust Bayesian Analysis.}  Different notions of robustness have been studied in the Bayesian literature. The area of \emph{robust Bayesian analysis} deals with quantifying the sensitivity of exact or approximate posterior inference under perturbations of the priors~\citep{Berger1994, Gustafson2002, Giordano2018,Sheng2025Stability}. A commonly studied example is the $\epsilon$-contamination class, a family of mixture priors indexed by the weight $\epsilon \in [0,1]$ \citep{Berger1985book,Berger1986,Sivaganesan1989}. However, these works do not address shift in the data distribution.

Classical robust statistics studies inference under data contamination \citep{box1953non,tukey1960survey,huber1964robust,loh2025theoretical}. In the Bayesian setting, \citet{Bhatia2023BayesianRobustness} develop a robust unadjusted Langevin algorithm and bound the Wasserstein distance between its sampling distribution and the clean posterior under Huber contamination.

Other approaches to model misspecification include coarsened posteriors \citep{Miller2018}, Wasserstein approximate Bayesian computation \citep{Bernton2019ABCWasserstein}, disparity-based inference \citep{hooker2014bayesian}, generalized posteriors based on kernel Stein discrepancies \citep{Matsubara2022robust}, adaptive nonparametric perturbations \citep{wu2024adaptive}, likelihood reweighting \citep{dewaskar2025robustifying}, geometric medians of subset posteriors \citep{Minsker2017}, and generalized variational objectives \citep{Knoblauch2022}. The semiparametric approach targets well-defined functionals of the data-generating distribution $\p_0$ \citep{Lyddon2019,Pompe2021-nj,Yiu2023Semiparametric,wu2024adaptive}. \citet{ghosh2016robust} construct a robust posterior using the density power divergence. \citet{marusic2025theoretical} define breakdown points and influence functions for posterior distributions. DRVB uses a minimax variational formulation with ambiguity sets tailored to different contamination models.

\textbf{Distributionally robust optimization (DRO):} The DRVB method is a variational Bayes equivalent of the \emph{distributionally robust optimization (DRO)} problem, which derives solutions to stochastic programs that remain stable under perturbations of the observed data. DRO is a standard approach to data uncertainty in optimization problems \citep{Blanchet2019,DuchiNamkoong2021DROTheory,blanchet2024distributionally}. DRO casts learning under distributional uncertainty as a minimax problem. Applications include robust logistic regression \citep{shafieezadeh2015distributionally}, neural networks under group shifts \citep{sagawa2019distributionally}, and certified adversarial robustness \citep{sinha2017certifying}.  An example of DRO is the Wasserstein DRO which considers a set of perturbation based on the Wasserstein distance \citep{pflug2007ambiguity,sinha2017certifying,blanchet2019quantifying,lee2018minimax,mohajerin2018data,gao2023distributionally,nietert2022outlier,nietert2023robust,nietert2024outlier}.

Besides the Wasserstein distance, another choice of discrepancy is the $f$-divergence which controls the distribution shift in the tail of $\hat \p_n$ \citep{DuchiNamkoong2021DROTheory}.   Given the duality between sampling and optimization, the distributionally robust sampling approach can be viewed as a formulation of the classical DRO over the space of probability measures. Most closely related to the present work, \citet{Trillos2023DRO} study Wasserstein ascent-descent dynamics for adversarial training of a classifier; we instead target Bayesian posterior inference, pairing contamination-matched ambiguity sets with finite-sample guarantees at the level of the full posterior.

\textbf{Generalized Bayes.}
Variational inference adopts an optimization-centric view of Bayesian inference by recasting posterior sampling as an optimization problem \citep{Wainwright2008,Blei2017,Knoblauch2022}. This perspective gave rise to the field of \emph{generalized Bayes}, which replaces the model likelihood with general loss functions and other modifications of the variational objective \citep{Jiang2008-zw,Zhang2006-sq,Bissiri2016,Jewson2018-mw,Shao2018-ef,Miller2021,Knoblauch2022,Fiksel2022}.  The proposed method belongs to the class of generalized Bayes procedures introduced by \citet{Knoblauch2022}, in the sense that the distributionally robust posterior can be viewed as a generalized Bayes posterior and evaluated using the same set of desiderata \citep{Knoblauch2022}.

\subsection{Plan and Organization}
In this paper, we make the following contributions in this work: 
\begin{itemize}
\item we introduce the \emph{distributionally robust variational Bayes (DRVB)}  method to reliably sample from a posterior distribution under data contamination.
\item we establish statistical and algorithmic guarantees for the DRVB procedures. 
\item we derive a Wasserstein gradient descent--ascent algorithm to sample from the DRVB solution.
\item In our empirical studies using linear regression and probabilistic PCA, we show that DRVB is more robust than alternative methods such as Langevin Monte Carlo and variational inference in several contamination settings, and achieves smaller Wasserstein distances to the clean posterior.
\end{itemize}

The rest of the paper is organized as follows. In \Cref{sect-DRVB}, we introduce the \emph{Distributionally Robust Variational Bayes} (DRVB) method. \Cref{sect-theory} details some theoretical properties of the distributionally robust posterior. In \Cref{sect-algorithm}, we design a Wasserstein gradient descent ascent algorithm to solve the DRVB problem based on the calculus on the Wasserstein space.  In \Cref{sect-VI}, we adapt DRVB to the variational inference setting where the exact posterior sampling is expensive and instead the optimization domain is constrained from $\cP_{2, ac}(\Theta)$ to a tractable family of probability distributions.

\section{Distributionally Robust Variational Bayes (DRVB)}\label{sect-DRVB}
In this section, we start with a brief review of variational Bayes, and propose our distributionally robust variational Bayes method. 
\subsection{Variational Bayes} \label{sect-VB}
Let $\Theta \subseteq \R^d$ be an open subset of the Euclidean space and $\cX$ be an arbitrary subset of $\R^\kappa$.  Let $\cP(\cX)$ be the space of all probability distributions on $\cX$. The data $\bx = (x_1, \dots, x_n)$ consist of $n$ independent and identically distributed observations from an unknown population distribution $\p_0 \in \cP(\cX)$. To model the data, we posit a parametric family $\{ \p_\theta\}_{\theta \in \Theta}$ of distributions over $\cX$. When comparing clean and contaminated data, we use tildes for clean quantities.

We consider the Bayesian model specified as a joint distribution over the observed data $\bx$ and a latent variable $\theta$, with independent likelihood $\p(x_i \mid \theta) := \p_\theta(x_i)$ for $i = 1, \cdots, n$ and prior distribution $\p(\theta)$:
\begin{equation} \label{eq:log-joint}
    \p(\bx, \theta) = \left(\prod_{i = 1}^n \p(x_i \mid \theta) \right) \p(\theta).
\end{equation}
The negative log joint distribution decomposes additively as
\begin{equation*}
-\log \p\left(\bx , \theta \right) = \sum_{i = 1}^n \ell\left(x_i, \theta \right),
\end{equation*}
where $\ell(x_i, \theta) := -\log \p(x_i \mid \theta) - \frac{1}{n} \log \p(\theta)$.

The main target of Bayesian inference is the posterior distribution $\p(\theta \mid \bx)$.  By Gibbs’ variational principle, the posterior can be written as the solution to the \emph{variational Bayes (VB)} problem over the space of probability measures \citep{Knoblauch2022}:
\begin{equation} \label{true-Bayes}
    \q^\star(\theta) = \arg \min_{\q \in \cP(\Theta)} \left\{\EE{\q(\theta)}{\sum_{i = 1}^n \ell\left(x_i, \theta \right)} + \H\left(\q\right) \right\}.
\end{equation}
Here $\H(\q)=\int q(\theta)\log q(\theta)\,d\theta$ is the negative entropy. Equivalently, $\q^\star$ minimizes the Kullback-Leibler (KL) divergence to the exact posterior:
\begin{equation} 
    \q^\star(\theta) = \arg \min_{\q \in \cP(\Theta)} \KL{\q}{\p \left(\theta \mid \bx \right)}.
\end{equation}
The unique minimizer of \Cref{true-Bayes} is the exact posterior, i.e., $\q^\star(\theta) = \p(\theta \mid \bx)$.

The move from model~\eqref{eq:log-joint} to the optimization problem~\eqref{true-Bayes} leverages the duality between sampling and optimization: variational Bayes recasts \emph{posterior sampling} as an \emph{optimization} problem involving the minimization of the infinite-dimensional functional $\KL{\cdot}{\p(\theta \mid \bx)}$.  This duality allows us to leverage the metric geometry on the space of probability measures, such as the Wasserstein geometry, to design new sampling algorithms with guarantees \citep{Chewi2023,CheNilRig25OT}.  In this view, distributionally robust posterior inference can be equivalently viewed as solving a distributionally robust version of \Cref{true-Bayes}. 

The formulation in \Cref{true-Bayes} can be extended to a loss $\ell: \cX \times \Theta \to \R$ that measures the fidelity of a parameter $\theta$ to the data point $x$. This echoes the \emph{generalized Bayes} perspective, which constructs Gibbs posteriors using loss functions chosen for the inference problem \citep{Bissiri2016,Knoblauch2022,Husain2022,frazier2024exact}.

\subsection{Main Method}
Let $\hat \p_n$ be the empirical distribution of the data $x_{1:n}$, with $x_i \iid \p_0$. To see how the data distribution affects the posterior, write \Cref{true-Bayes} as an optimization problem that involves $\hat \p_n$:
\begin{equation}  \label{true-Bayes-empirical}
    \q^\star(\theta) = \arg \min_{\q \in \cP_{2, ac}(\Theta)} \left\{n \EE{\q(\theta)}{\EE{\hat \p_n(x)}{\ell(x, \theta)}} + \H\left(\q\right) \right\}.
\end{equation}
When $\hat \p_n$ consists of i.i.d. samples drawn from $\p_0$, the posterior $\q^\star(\theta)$ correctly quantifies the uncertainty about the parameter $\theta$ under samples from $\p_0$. This guarantee is formalized by the Bernstein–von Mises theorem \citep{VdV2000,Bickel2012,Kleijn2012,Miller2021}, which states that when the model is correctly specified, i.e., $\p_0 = \p(\cdot \mid \theta^\star)$ for some ground-truth parameter $\theta^\star \in \Theta$, the posterior distribution is asymptotically Gaussian with the correct frequentist coverage. When the model is misspecified, the posterior remains asymptotically Gaussian but is centered at the \emph{KL-minimizing} parameter $\theta^\star := \arg \min_{\theta \in \Theta} \KL{\p_0}{\p(\bx \mid \theta)}$.

When the data are contaminated, the empirical distribution can remain separated from $\p_0$ even as $n \to \infty$, so the classical guarantees for a Bayes posterior no longer apply. In fact, contamination can induce a non-vanishing posterior bias because the discrepancy between the clean and contaminated empirical distributions is multiplied by $n$ in the variational objective \eqref{true-Bayes-empirical}.

To robustify Bayesian inference under data contamination, we propose \textit{Distributionally Robust Variational Bayes (DRVB)}. The idea of DRVB is to minimize the worst-case variational Bayes objective over a set of perturbed versions of $\hat \p_n$, 
\begin{equation} \label{Bayes-DRO}
    \left(\q_\delta^\star(\theta), \p^\star_\delta(x) \right) = \arg \min_{\q \in \cP_{2, ac}(\Theta)}    \max_{\substack{\diverge \left(\p, \hat \p_n \right) \leq \delta; \\ \p \in \cP(\cX)}} \cF \left( \q, \p \right),
\end{equation}
where $\diverge(\p, \hat \p_n)$ is a distributional divergence between $\p$ and $\hat \p_n$, and
\begin{equation}
    \cF\left( \q, \p \right) := n \EE{\q(\theta)}{\EE{\p(x)}{\ell \left(x, \theta \right) }} + \H\left(\q\right).
\end{equation}
We assume that $(\q_\delta^\star,\p_\delta^\star)$ is a finite saddle point of \eqref{Bayes-DRO}, so
\begin{equation*}
\cF(\q_\delta^\star,\p)\le\cF(\q_\delta^\star,\p_\delta^\star)
\le\cF(\q,\p_\delta^\star)
\end{equation*}
for every feasible pair $(\q,\p)$. We call $\q_\delta^\star$ the \emph{$\delta$-distributionally robust posterior} and $\{\p:\diverge(\p,\hat\p_n)\le\delta\}$ the \emph{ambiguity set}. The expected loss under $\p_\delta^\star$ is assumed finite, and its Gibbs density has a finite normalizing constant and second moment. The statistician's best response is then
\begin{equation}\label{eq:saddle-gibbs}
\q_\delta^\star(\theta)=Z_\delta^{-1}
\exp\left\{-n\EE{\p_\delta^\star}{\ell(x,\theta)}\right\}.
\end{equation}
Existence of such a saddle point is checked separately for the chosen loss and ambiguity set.

{Under the stated regularity conditions, we bound the discrepancy between $\q_\delta^\star$ and the clean posterior (\Cref{sect-robustness}). Under persistent contamination, we also characterize the limiting posterior shape and bound the displacement of its center (\Cref{thm:robust-bvm}).}

The minimax structure of \Cref{Bayes-DRO} carries a game-theoretic intepretation. The solution $(\q_\delta^\star,\p_\delta^\star)$ corresponds to a Nash equilibrium of the game between the data analyst and the adversary.  By hedging against the worse pertubation within the ambiguity set, the posterior $\q_\delta^\star$ remains stable even when $\p_0$ deviates from $\hat \p_n$ within the divergence radius $\delta$.
\subsection{Setting the Distributional Divergence} \label{sec-divergence}
The choice of distributional divergence $\diverge$ in problem~\eqref{Bayes-DRO} determines the type of contamination that a $\delta$-DR posterior could address. We consider three examples of commonly used divergences.

\begin{itemize}
\item \textbf{Wasserstein distance.} \citep{Villani2009} Let $\Pi(\p, \q) \subset \cP(\cX \times \cX)$ be the set of couplings between probability measures $\p, \q \in \cP(\cX)$. For $p \geq 1$, the $p$-Wasserstein distance on $\cP_p(\cX)$ is defined by
\begin{equation*}
\W_p(\p, \q) = \left( \inf_{\pi \in \Pi(\p, \q)} \EE{\pi(x, y)}{\|x - y\|^p} \right)^{1/p}.
\end{equation*}
The distance $\W_p$ defines a finite metric on $\cP_p(\cX)$--the space of probability measures on $\cX$ with finite $p^{\text{th}}$ moments (see \Cref{app-Wass-geometry}). When we evolve posterior distributions in the WGDA algorithm, we use the analogous parameter-space geometry $\left( \cP_{2,ac}(\Theta), \W_2 \right)$, which admits a formal Riemannian structure \citep{Villani2003,Villani2009,CheNilRig25OT}.

When $\diverge$ is the $p$-Wasserstein distance, the ambiguity set $\left\{ \p  \in \cP(\cX): \W_p(\p, \hat \p_n) \leq \delta \right\}$ allows $\p$ to be non-discrete or have support different from that of $\hat \p_n$.  Thus, the Wasserstein ambiguity set targets contaminations that shift or spread mass beyond the empirical support, for example when all atoms of the empirical distribution are shifted by a small amount.
\item \textbf{Total variation / Hellinger distance.} \citep{Tsybakov2008} The total variation (TV) distance between two probability measures $\p, \q \in \cP(\cX)$ is defined as
\begin{equation*}
d_{TV}(\p, \q) := \sup_{A \subseteq \cX} \left| \int_A \p(x) \dd x - \int_A \q(x) \dd x \right| = \frac{1}{2} \int_{\cX} \left| \p(x) - \q(x) \right| \dd x.
\end{equation*}
The supremum is over measurable subsets of $\cX$, and $\p(x)$ and $\q(x)$ denote densities with respect to a common dominating measure, written $\dd x$. The squared Hellinger distance is $d_H^2(\p,\q):=1-\int_{\cX}\sqrt{\p(x)\q(x)}\,\dd x$. The two distances satisfy $d_H^2(\p,\q)\leq d_{\mathrm{TV}}(\p,\q)\leq\sqrt{2}\,d_H(\p,\q)$. If $\diverge$ is the TV distance, the ambiguity set contains the $\delta$-contamination neighborhood in the classical sense \citep[Section~1.4]{HuberRonchetti2009}.

\item \textbf{$f$-divergence.} \citep{Csiszar1967} For $\p$ absolutely continuous with respect to $\q$, the $f$-divergence is
\begin{equation*}
    D_f\left(\p \parallel \q \right) := \EE{\q(x)}{f\left( \frac{\dd\p}{\dd\q}(x)\right)},
\end{equation*}
where $f:\R\to\R\cup\{+\infty\}$ is a proper lower semicontinuous convex function with $f(1)=0$ and $f(t)=+\infty$ for $t<0$. The KL divergence corresponds to $f(t)=t\log t$. For the weighted ambiguity sets considered here, we set $D_f(\p\|\q)=+\infty$ when $\p$ is not absolutely continuous with respect to $\q$.

If $\diverge$ is taken to be an $f$-divergence, the ambiguity set requires $\p$ to be absolutely continuous with respect to the empirical distribution. Consequently, $\p$ must be supported on the empirical support. In the empirical case, the worst-case distribution can be written as $\p_\delta^\star=\sum_{i=1}^n w_i^\star\delta_{x_i}$, where the optimal weights satisfy $\frac{1}{n}\sum_{i=1}^n f(nw_i^\star)\leq \delta$. At the optimum, these weights maximize the expected loss under $\q_\delta^\star$, giving an adversarially reweighted posterior. This is similar to the optimistically weighted likelihood of \citet{dewaskar2025robustifying}, which uses a data-reweighted posterior under a slightly different objective.

\end{itemize}
\subsection{Setting the Radius $\delta$}\label{sec-radius}
The radius $\delta$ sets the size of the ambiguity set. It can be chosen using an a priori bound on the contamination level or selected from the data. So far, we have assumed that $\delta \geq 0$ is fixed and known. If we have an \emph{a priori} estimate $\delta^{\mathrm{guess}}$ of how far the contaminated data distribution is from the clean distribution, then a natural choice is to take $\delta$ slightly larger than $\delta^{\mathrm{guess}}$.

When such prior knowledge is unavailable, one may instead consider the criterion $h_n(\delta) := \cF(\q_\delta^\star, \p_\delta^\star)$, where $(\q_\delta^\star, \p_\delta^\star)$ is a DRVB saddle point for a given $\delta$. The function $h_n$ is nondecreasing in $\delta$: if $\delta_1 < \delta_2$, then $\cF(\q_{\delta_1}^\star, \p_{\delta_1}^\star) \leq \cF(\q_{\delta_2}^\star, \p_{\delta_1}^\star) \leq \cF(\q_{\delta_2}^\star, \p_{\delta_2}^\star)$.\footnote{The first inequality follows from the saddle-point property at radius $\delta_1$. The second follows because $\p_{\delta_1}^\star$ is feasible at radius $\delta_2$ and $\p_{\delta_2}^\star$ maximizes $\cF(\q_{\delta_2}^\star,\p)$ over that ambiguity set.} When $\delta \geq \diverge(\p_0,\hat \p_n)$, the ambiguity set contains the clean population distribution $\p_0$. If the worst-case distribution is then attained near $\p_0$ and further enlarging the ambiguity set has only a marginal effect on the objective, the curve $\delta \mapsto h_n(\delta)$ may exhibit an elbow near $\delta = \diverge(\p_0,\hat \p_n)$. This suggests a heuristic for selecting $\delta$: evaluate $h_n$ on a grid of candidate radii, smooth the curve, and select the grid point with the largest decrease in slope, estimated from neighboring intervals.

\section{Theory of Distributionally Robust Posteriors} \label{sect-theory}
In this section, we develop the theory of the distributionally robust posterior. The main results are posterior consistency and asymptotic normality (the Bernstein-von Mises theorem) of the DR posterior in \Cref{sect-asymp}, and finite-sample robustness guarantees in \Cref{sect-robustness}.

Our theoretical results allow for model misspecification, i.e., cases where the loss function $\ell$ is not derived from the likelihood of the true data-generating process of $\bx$. The results in \Cref{sect-asymp} and \Cref{sect-robustness} are established for general data domains $\cX$. 

To make the dependence on sample size $n$ concrete, we write $\left(\q_{\delta_n, n}^\star(\theta), \p_{\delta_n, n}^\star(x) \right)$ for the Nash equilibrium of \eqref{Bayes-DRO}, given the data $x_1, \ldots, x_n$ and radius $\delta_n$. The sequence $\{\delta_n\}_{n \geq 1}$ is allowed to vary with $n$, and its scaling is set in \Cref{assum:radius}. Unless otherwise specified, the choice of discrepancy $\diverge$ is treated as general. The asymptotic results below use a fixed loss $\ell$ and a fixed population risk, as in generalized posterior inference \citep{Miller2021}. A sufficient extension for a fixed prior is stated after \Cref{thm:bvm1}.

\subsection{Posterior Consistency and the Bernstein-von Mises Theorem}
\label{sect-asymp}
Posterior consistency and the Bernstein–von Mises theorem provide frequentist justifications for Bayesian inference. In this section, we establish these results for the distributionally robust posterior. We show that when the data distribution is "barely" contaminated, the distributionally robust posterior defined in \eqref{Bayes-DRO} is consistent and asymptotically normal under regularity conditions. {We also characterize its limiting shape under persistent contamination.} Proofs for this subsection are given in \Cref{sec-proof1}.

As the main condition, we require the function $\ell$ to be convex in the parameter $\theta$.
\begin{assumption}[Convexity]\label{assum:convex}
The parameter space $\Theta\subseteq\R^d$ is open and convex.
The loss $\ell(x,\theta)$ is convex in $\theta$ for every $x\in\cX$.
The population risk
$f(\theta):=\EE{\p_0}{\ell(x,\theta)}$
and the adversarial risks
$f_{\delta_n,n}(\theta):=\EE{\p^\star_{\delta_n,n}}{\ell(x,\theta)}$
are finite for every $\theta\in\Theta$ and every $n\geq1$.
The population risk $f$ has a unique minimizer $\theta_0\in\Theta$.
\end{assumption}
\Cref{assum:convex} requires convexity of the loss $\ell$ in the parameter $\theta$, which holds for many models and aligns with the standard assumption in the DRO literature, as in \citet{blanchet2024distributionally}. Convexity and the assumed unique minimizer separate the population risk from its minimum outside every fixed neighborhood of $\theta_0$.

The assumption allows the statistical model $\{\p_\theta\}_{\theta \in \Theta}$ to be misspecified. Other sufficient conditions use uniformly consistent tests \citep[Theorem~10.1]{VdV2000} or direct separation of the generalized risk \citep[Theorem~2]{Miller2021}. Convexity gives a convenient way to verify separation here.

We also constrain the radius sequence $\{\delta_n\}_{n \geq 1}$.
\begin{assumption}[Choice of $\delta_n$]
\label{assum:radius}
There exists a positive sequence $\{\delta_n\}_{n\geq1}$ with
$\delta_n\to0$ such that
\begin{enumerate}[label=(\roman*)]
\item $\diverge(\hat\p_n,\p_0)\leq\delta_n$ with
$\p_0$-probability tending to one;
\item for every fixed $\theta\in\Theta$ and every sequence
$\{\p_n\}_{n\geq1}$ in the domain of $\diverge$ satisfying
$\diverge(\p_n,\p_0)\leq2\delta_n$,
\begin{equation*}
\EE{\p_n}{\ell(x,\theta)}
\longrightarrow
\EE{\p_0}{\ell(x,\theta)}.
\end{equation*}
\end{enumerate}
\end{assumption}

\Cref{assum:radius} says that $\hat\p_n$ is
a \emph{barely contaminated} version of $\p_0$.
Condition (ii) requires convergence of the expected loss for each $\theta \in \Theta$, uniformly over distributions within distance
$2\delta_n$ of $\p_0$. Together, the two assumptions imply posterior consistency.
\begin{theorem}[Posterior consistency]\label{thm:const}
Let $\cX\subseteq\R^\kappa$, let $\Theta\subseteq\R^d$ be open
and convex, and let $\diverge$ be a metric on a space of data
distributions containing $\p_0$ and $\hat\p_n$.
Suppose \Cref{assum:convex,assum:radius} hold and the DR posterior
$\q_{\delta_n,n}^\star$ is well-defined.
Then, for every $\epsilon>0$,
\begin{equation*}
\EE{\q_{\delta_n,n}^\star}
{\I_{\|\theta-\theta_0\|\geq\epsilon}}
\xrightarrow{\p_0}0.
\end{equation*}
Thus $\q_{\delta_n,n}^\star$ is weakly consistent at $\theta_0$.
\end{theorem}
The proof uses a direct tail bound for the Gibbs density
$\q_{\delta_n,n}^\star(\theta)\propto
\exp\{-n f_{\delta_n,n}(\theta)\}$.
The DR posterior concentrates around the population risk minimizer
$\theta_0$. 
The metric requirement in \Cref{thm:const} can be relaxed to cover $f$-divergence ambiguity sets, as long as the divergence controls the total variation distance through a Pinsker-like inequality.
\begin{proposition}[Posterior consistency with $f$-divergence]\label{prop:f-consistency}
Let $\diverge=D_f$ satisfy the $f$-Pinsker condition (\Cref{ass:f-pinsker}) with constant $\kappa_f$, let $\hat \p_n$ be the empirical distribution of i.i.d. observations from $\p_0$, and let $\delta_n\to0$. Suppose \Cref{assum:convex} holds and $\sup_{x\in\cX}|\ell(x,\theta)|<\infty$ for every $\theta\in\Theta$. Then, for each fixed $\theta$, $f_{\delta_n,n}(\theta)\to f(\theta)$ almost surely, and the $f$-divergence DR posterior $\q^\star_{\delta_n,n}$ is weakly consistent at $\theta_0$.
\end{proposition}

The following result establishes the Bernstein--von Mises (BvM) theorem for distributionally robust posteriors.
\begin{theorem}[Bernstein--von Mises]\label{thm:bvm1}
Let $\diverge$ be a metric, and let \Cref{assum:convex,assum:radius} hold. Suppose there is a bounded open ball $E$ containing $\theta_0$, with $\overline E\subset\Theta$, such that for every sufficiently large $n$ and every distribution $\p\in\cP(\cX)$ satisfying $\diverge(\p,\p_0)\le2\delta_n$:
\begin{enumerate}[label=(\roman*)]
\item $\ell(x,\cdot)$ is three times continuously differentiable
on $E$ for every $x\in\cX$, and, for every compact $K\subset E$ and $k = 1,2,3$, $\EE{\p}{\sup_{\theta\in K}
\|\nabla_\theta^k\ell(x,\theta)\|}<\infty$; 

\item there exists $C<\infty$ such that
$\sup_{\theta\in E}
\left\|\EE{\p}{\nabla_\theta^3\ell(x,\theta)}\right\|\le C$;
\item $H_0:=\nabla^2 f(\theta_0)
=\EE{\p_0}{\nabla_\theta^2\ell(x,\theta_0)}$
is positive definite.
\end{enumerate}
With $\p_0$-probability tending to one, $f_{\delta_n,n}$ has a unique minimizer $\theta_n\in E$, and $\theta_n\xrightarrow{\p_0}\theta_0$.

Let $\q^{\mathrm{sc}}_{\delta_n,n}$ be the distribution of $\sqrt n(\theta-\theta_n)$ under $\q^\star_{\delta_n,n}$. Then
\begin{equation} \label{eq:AN}
    d_{TV}\!\left(\q^{\mathrm{sc}}_{\delta_n,n},\cN(0,H_0^{-1})\right)\xrightarrow{\p_0}0.
\end{equation}
\end{theorem}
\Cref{thm:bvm1,eq:AN} give a Gaussian approximation with center $\theta_n$ and covariance $n^{-1}H_0^{-1}$. The assumptions justify a local quadratic expansion: the first permits differentiation under the expectation, the second bounds the Taylor remainder uniformly, and the third ensures positive curvature.

For a likelihood loss $\ell_0$ and a fixed prior density $\p(\theta)$, write $\ell_n(x,\theta)=\ell_0(x,\theta)+V(\theta)/n$, where $V(\theta)=-\log\p(\theta)$. The same arguments apply when the assumptions hold for $\ell_0$, $V$ is finite and convex on $\Theta$, and $V$ is three times continuously differentiable near $\theta_0$. The limiting risk is $\EE{\p_0}{\ell_0(x,\theta)}$, and the posterior center minimizes $\EE{\p^\star_{\delta_n,n}}{\ell_0(x,\theta)}+V(\theta)/n$.

Frequentist coverage also depends on the sampling distribution of $\theta_n$. Under correct model specification, a sufficient condition for Gaussian credible ellipsoids to achieve nominal coverage is $\sqrt n(\theta_n-\theta_0)\rightsquigarrow\cN(0,H_0^{-1})$ under $\p_0$.

As an example, consider
$\ell(x,\theta)=(x-\theta)^2/2$ on $\cX=\{0,1\}$ and $\Theta=\R$,
with $\p_0=\operatorname{Bernoulli}(a)$ for $0<a<1$.
The derivatives are $\nabla_\theta\ell=\theta-x, \nabla_\theta^2\ell=1,\nabla_\theta^3\ell=0$ so the derivative envelopes are bounded on compact parameter sets,
the third derivative vanishes, and $H_0=1$. The population risk is
strictly convex with unique minimizer $\theta_0=a$, so the convexity
assumption also holds.

\begingroup
For a fixed contamination level, the following result gives asymptotic normality and a bound on the displacement of the posterior center.
\begin{theorem}[Persistent contamination]\label{thm:robust-bvm}
Let $\Theta=\R^d$, $\diverge=\W_p$ with $p\ge1$, and suppose $\ell(x,\cdot)$ is continuously differentiable and $\alpha$-strongly convex. Let the observations be i.i.d.\ from a contaminated population $\p_{\mathrm{c}}\in\cP_p(\cX)$ with $\W_p(\p_{\mathrm{c}},\p_0)\le\epsilon\le\delta$, and let $\theta_0$ minimize the clean population risk. Assume the clean population and adversarial risks are finite and differentiation under their expectations is valid, and $x\mapsto\nabla_\theta\ell(x,\theta_0)$ is $L$-Lipschitz. Suppose that, for a deterministic law $\p^\star_\delta$ with $\W_p(\p^\star_\delta,\p_{\mathrm{c}})\le\delta$,
\begin{equation*}
f_{\delta,n}(\theta)\xrightarrow{\p_{\mathrm{c}}}f_\delta(\theta):=\EE{\p^\star_\delta}{\ell(x,\theta)}
\qquad\text{for every }\theta\in\Theta.
\end{equation*}
Assume $f_\delta$ is finite on $\R^d$, and let $\theta_\delta$ be its unique minimizer. Suppose $f_\delta$ is twice continuously differentiable near $\theta_\delta$, with $H_\delta:=\nabla^2f_\delta(\theta_\delta)\succ0$. On a fixed ball $E_\delta$ around $\theta_\delta$, assume $f_{\delta,n}$ is three times continuously differentiable with probability tending to one and
$\sup_{\theta\in E_\delta}\|\nabla^3f_{\delta,n}(\theta)\|=O_{\p_{\mathrm{c}}}(1)$.
Then the unique minimizers $\theta_n$ of $f_{\delta,n}$ satisfy $\theta_n\xrightarrow{\p_{\mathrm{c}}}\theta_\delta$, and
\begin{equation*}
d_{TV}\!\left(\mathrm{law}_{\q^\star_{\delta,n}}\bigl(\sqrt n(\theta-\theta_n)\bigr),\cN(0,H_\delta^{-1})\right) \xrightarrow{\p_{\mathrm{c}}}0,\qquad \|\theta_\delta-\theta_0\| \le\frac{L}{\alpha}(\delta+\epsilon).
\end{equation*}
\end{theorem}
Convergence of the adversarial risk is an additional assumption. Persistent contamination may change both the limiting center and the curvature $H_\delta$.

\begin{corollary}[Gaussian location model]\label{cor:robust-normal-location}
Let $\cX=\Theta=\R^d$, $\diverge=\W_p$ with $p\ge2$, and
$\ell(x,\theta)=\tfrac12(x-\theta)^\top\Sigma^{-1}(x-\theta)$ for $\Sigma\succ0$.
Suppose the observations are i.i.d.\ from $\p_{\mathrm{c}}\in\cP_p(\R^d)$ with $\W_p(\p_{\mathrm{c}},\p_0)\le\epsilon$, and the radius is fixed at $\delta$.
Write $\theta_0=\EE{\p_0}{X}$, $\bar x_n=n^{-1}\sum_i x_i$, and $m_n=\EE{\p^\star_{\delta,n}}{X}$. Then
\begin{equation*}
\q^\star_{\delta,n}=\cN(m_n,\Sigma/n),
\qquad
\|m_n-\theta_0\|\le\delta+\epsilon+\|\bar x_n-\EE{\p_{\mathrm{c}}}{X}\|.
\end{equation*}
The last term converges almost surely to zero. For $p=2$, $m_n=\bar x_n$, so the limiting bias is at most $\epsilon$.
\end{corollary}
For $p>2$, convergence of the posterior center follows under the risk convergence assumption of \Cref{thm:robust-bvm}.
\endgroup

\subsection{Stability under Local Contamination}\label{sect-robustness}

{We now quantify the finite-sample discrepancy between the DR posterior and the clean posterior under local contamination.}

Let $\tilde \bx_n = (\tilde x_1, \ldots, \tilde x_n)$ be the \emph{clean} samples drawn from the population $\p_0 \in \cP(\cX)$ for $\cX \subseteq \R^\kappa$.  An adversary perturbs the clean samples $\tilde \bx_n$ to form the \emph{contaminated} samples $\bx_n = (x_1, \ldots, x_n)$, which we observe in practice.  {The clean empirical distribution is $\tilde\p_n=n^{-1}\sum_{i=1}^n\delta_{\tilde x_i}$, and the oracle benchmark is the posterior $\tilde\q_n:=\p(\theta\mid\tilde\bx_n)$.}

\begin{model}[Local Contamination]\label{model:local-contam}
Let $\rho \geq 0$, $p \in [1,\infty)$, and let
\begin{equation*}
S_0=\{\tilde x_1,\ldots,\tilde x_n\}\subset\R^{\kappa}
\end{equation*}
be a clean dataset of size $n$. The adversary perturbs each clean sample $\tilde x_i$ to a contaminated sample $x_i$ subject to an average transport budget of at most $\rho$. Formally, define
\begin{equation}
\cW_p(S_0,\rho)
:= \left\{ S=\{x_1,\ldots,x_n\}: \frac{1}{n}\sum_{i=1}^n \|x_i-\tilde x_i\|^p \leq \rho \right\}.
\end{equation}
The adversary returns an arbitrary contaminated dataset $S\in\cW_p(S_0,\rho)$.
\end{model}
In the local contamination model (\Cref{model:local-contam}), every observation may be perturbed, subject to a bound on the average $p$th power of the Euclidean perturbation magnitudes.

For the analysis, we posit a slightly stronger version of \Cref{assum:convex}.
\begin{assumption}[Strongly convex loss] \label{assum:scx}
The loss function $\ell(x, \theta)$ is $\alpha$-strongly convex in $\theta$ for every $x \in \cX$.
\end{assumption}
Convexity and a unique population minimizer support consistency. Strong convexity also gives quantitative control: the reciprocal curvature $\alpha^{-1}$ scales the posterior response to a perturbation of the data distribution.

{
\begin{assumption}[Regularity for finite-sample stability]
\label{ass:stability-regularity}
The parameter space is $\Theta=\R^d$, and $\ell(x,\cdot)$ is continuously differentiable for every $x$. For $\nu=\tilde\p_n$ and $\nu=\p^\star_{\delta_n,n}$, the expected loss $\EE{\nu(x)}{\ell(x,\theta)}$ is finite and continuously differentiable, with
\begin{equation*}
\nabla_\theta\EE{\nu(x)}{\ell(x,\theta)}=\EE{\nu(x)}{\nabla_\theta\ell(x,\theta)}.
\end{equation*}
\end{assumption}
These conditions specify the domain and differentiability required by the transport-information inequality in \Cref{prop:tii}. The posterior transport order $r$ may differ from the data transport order $p$. We also use $\W_\infty$, the infimum over couplings of the essential supremum of the distance between the coupled parameters.
}

To handle local contamination (\Cref{model:local-contam}), we take $\diverge$ to be the $p$-Wasserstein distance.  The next assumption imposes a Lipschitz condition on the score function with respect to the $x$ variable.
\begin{assumption}[Lipschitz gradient]
\label{ass:lipschitz-score}
There is a measurable function $\theta\mapsto L_\theta<\infty$ such that $x\mapsto\nabla_\theta\ell(x,\theta)$ is $L_\theta$-Lipschitz on $\cX$, 
\begin{equation*}
\|
\nabla_\theta\ell(x,\theta)
-
\nabla_\theta\ell(x',\theta)
\|
\le
L_\theta\|x-x'\|,
\qquad
\forall x,x'\in\cX.
\end{equation*}
\end{assumption}

{
The Wasserstein data geometry yields a bound for every posterior transport order.
\begin{theorem}
\label{thm:finite-sample-local}
Let $\diverge=\W_p$ for some $p\in[1,\infty)$, and suppose \Cref{model:local-contam} holds with parameters $(p,\rho)$. Under \Cref{ass:stability-regularity,assum:scx,ass:lipschitz-score}, for any radius $\delta_n\ge0$ and every $r\in[1,\infty)$ such that $\EE{\tilde\q_n}{L_\theta^r}<\infty$,
\begin{equation*}
\W_r(\tilde\q_n,\q^\star_{\delta_n,n})
\le \frac{\left(\EE{\tilde\q_n}{L_\theta^r}\right)^{1/r}}{\alpha}
\left(\delta_n+\rho^{1/p}\right).
\end{equation*}
If $L_\theta\le L$ for every $\theta$, then
\begin{equation*}
\W_\infty(\tilde\q_n,\q^\star_{\delta_n,n})
\le \frac{L}{\alpha}\left(\delta_n+\rho^{1/p}\right).
\end{equation*}
For $\delta_n\ge\rho^{1/p}$ this is at most $2L\delta_n/\alpha$.
\end{theorem}
Thus, the accuracy of the DRVB posterior is controlled by the sum of the perturbation radius $\delta_n$ and contamination parameter $\rho^{1/p}$.

The assumptions identify two distinct sources of stability. Strong convexity provides a transport-information inequality that we leverage in the proof, while Lipschitz continuity in $x$ bounds the perturbation of the posterior scores. These results apply whenever the averaged clean and adversarial losses have a positive curvature, as stated in the pointwise strong convexity of \Cref{assum:scx}.

The constants in these bounds can still depend on the dimensionality of the data space. For the Gaussian location loss, $\alpha=\lambda_{\min}(\Sigma^{-1})$ and $L=\lambda_{\max}(\Sigma^{-1})$, giving $L/\alpha=\mathrm{cond}(\Sigma)$. For the loss $\ell(x,\theta)=-\log\p(x\mid\theta)-n^{-1}\log\p(\theta)$, a fixed Gaussian prior with precision $\Lambda$ contributes $\lambda_{\min}(\Lambda)/n$ to $\alpha$.
}

{For the quadratic loss of \Cref{cor:robust-normal-location}, the stability bound has a constant of $1$ and requires no condition number of $\Sigma$. For any two finite-second-moment data laws $\mu,\nu$, their quadratic-loss Gibbs posteriors satisfy
\begin{equation}\label{eq:gaussian-exact-stability}
\W_r(\q_\mu,\q_\nu)=\|\EE{\mu}{X}-\EE{\nu}{X}\|,
\qquad 1\le r\le\infty.
\end{equation}
Thus, under local sample contamination, $\W_r(\tilde\q_n,\q^\star_{\delta_n,n})\le\delta_n+\rho^{1/p}$, with $\tilde\q_n=\p(\theta\mid\tilde\bx_n)$. }

{In \Cref{app-additional-robustness}, we also establish stability under global and weighted contamination, with total variation and $f$-divergence ambiguity sets, respectively.}

\section{Sampling Algorithms}  \label{sect-algorithm}
In this section, we develop a sampling algorithm to solve the Wasserstein DRVB problem, using the tools of Wasserstein gradient flow \citep{Villani2003,CheNilRig25OT}.  

Let $\Theta = \R^d$, let $\cX\subseteq\R^\kappa$ be closed and convex, and let $\diverge$ be the $\W_p$ distance with order $p \ge 2$. Here $y$ denotes a full observed data point and $x$ its adversarial perturbation. Recall that $\hat \p_n =n^{-1}\sum_i\delta_{y_i}$ is the empirical distribution. For $\lambda > 0$, the Lagrangian version of the DRVB problem is
\begin{equation}  \label{alg-setup}
(\q_\lambda^\star,\p_\lambda^\star)\in
\arg\min_{\q\in\cP_{2,ac}(\Theta)}\max_{\p\in\cP_p(\cX)}
\left\{\H(\q)+n\EE{\q}{\EE{\p}{\ell(x,\theta)}}-\lambda\W_p^p(\p,\hat\p_n)\right\}.
\end{equation}
When the saddle point exists, it also solves the primal DRVB problem at the radius $\delta(\lambda)=\W_p(\p_\lambda^\star,\hat\p_n)$. Conversely, a constrained saddle point is represented by an appropriate multiplier when the requisite minimax and Lagrange-duality conditions hold \citep[Section~5.2.3]{Boyd2004}.

For a coupling $\pi \in \cP(\cX \times \cX)$ with marginals $\pi_x$ and $\pi_y$, define
$\cC_p^p(\pi)=\int\|x-y\|^p\,d\pi(x,y)$. The equivalent lifted problem is
\begin{equation}\label{alg-setp-reparam}
\begin{aligned}
(\q_\lambda^\star,\pi_\lambda^\star)&\in
\arg\min_{\q\in\cP_{2,ac}(\Theta)}
\max_{\substack{\pi\in\cP_p(\cX\times\cX)\\\pi_y=\hat\p_n}}
\cU(\q,\pi),
\end{aligned}
\end{equation}
where 
\begin{equation*}
    \cU(\q,\pi)=\H(\q)+n\EE{\q}{\EE{\pi_x}{\ell(x,\theta)}}-\lambda\cC_p^p(\pi).
\end{equation*}
\Cref{prop:reparam-equiv} proves equality of the objectives for every $\q$. The adversary evolves the conditional distribution $\pi(dx\mid y)$ while keeping the empirical data distribution as its marginal.

\begingroup
 Along attained saddle points the effective transport cost is nonincreasing in $\lambda$: writing $J(\p)=\inf_\q\cF(\q,\p)$, the two optimality inequalities for $\max_\p\{J(\p)-\lambda\W_p^p(\p,\hat\p_n)\}$ give $(\lambda_2-\lambda_1)(\delta(\lambda_2)^p-\delta(\lambda_1)^p)\le0$.

\subsection{Wasserstein Gradient Descent-Ascent}
Write $s_\theta=\nabla_\theta\ell$ and $s_x=\nabla_x\ell$, assuming the indicated derivatives and expectations exist. The first-variation calculation gives
\begin{equation}\label{W2-grad-U}
\nabla_{\W_2,\q}\cU(\q,\pi)
=\nabla_\theta\frac{\delta\cU}{\delta\q}(\theta)
=n\EE{\pi_x}{s_\theta(x,\theta)}+\nabla_\theta\log\q(\theta).
\end{equation}
For fixed $\pi$, its descending flow is the law of
\begin{equation}\label{Langevin}
d\theta_t^\pi=-n\EE{\pi_x}{s_\theta(x,\theta_t^\pi)}\,dt+\sqrt2\,dB_t.
\end{equation}
Under the integrability and well-posedness conditions \citep{Jordan1998}, its invariant law is
\begin{equation*}
\q_\pi(\theta)\propto\exp\{-n\EE{\pi_x}{\ell(x,\theta)}\}.
\end{equation*} 
The prior term is included through the term $\ell=-\log\p(x\mid\theta)-n^{-1}\log\p(\theta)$.

Conditional on an observed sample $y$, the ascent gradient term is  
\begin{equation}\label{W2-grad-pi}
b_\q(x;y)=n\EE{\q}{s_x(x,\theta)}-\lambda p\|x-y\|^{p-2}(x-y),
\end{equation}
with the cost gradient defined as zero at $x=y$. On the unconstrained data domain $\R^\kappa$, the coupled flow is
\begin{equation}\label{unconstrained-flow}
\begin{aligned}
d\theta_t&=-n\EE{\pi_{t,x}}{s_\theta(x,\theta_t)}\,dt+\sqrt2\,dB_t,\\
dx_t&=b_{\q_t}(x_t;y_0)\,dt,\qquad dy_t=0,\qquad y_0\sim\hat\p_n.
\end{aligned}
\end{equation}
For a constrained convex $\cX$, let $T_\cX(x)$ denote its tangent cone and $\operatorname{Proj}_{T_\cX(x)}$ Euclidean projection onto that cone. The feasible flow is
\begin{equation}\label{joint-flow}
\begin{aligned}
(\text{Sampling})\quad d\theta_t&=-n\EE{\pi_{t,x}}{s_\theta(x,\theta_t)}\,dt+\sqrt2\,dB_t,\\
(\text{Adversary})\quad \dot x_t&=\operatorname{Proj}_{T_\cX(x_t)}b_{\q_t}(x_t;y_0),\qquad dy_t=0.
\end{aligned}
\end{equation}
The parameter law is $\q_t$, and $\pi_t=\operatorname{Law}(x_t,y_0)$. The projection is the identity in the interior of $\cX$. Increasing $\lambda$ penalizes displacement from the observed samples; the constraint $x=y_0$ recovers posterior sampling on the observed data.

For a concave nonsmooth adversary objective, the corresponding projected differential inclusion uses a supergradient in $x$ (equivalently, a subgradient of the negative objective). The smooth analysis below applies to differentiable losses. For fixed-support reweighting, the weight-space method in \Cref{app-weighted-convex} applies directly.

\paragraph{Discretization and implementation.}
For a time step $\tau_k>0$, the projected Euler updates with the Euler-Maruyama discretization give
\begin{equation}
\begin{aligned}
\theta_{k+1} &=\theta_k-\tau_k n\EE{\pi_{k,x}}{s_\theta(x,\theta_k)}+\sqrt{2\tau_k}\,\xi_k, \qquad \xi_k\sim\cN(0,I_d), \\
x_{k+1} &=\operatorname{Proj}_{\cX}\left[x_k+\tau_k n\EE{\q_k}{s_x(x_k,\theta)}-\tau_k\lambda p\|x_k-y_0\|^{p-2}(x_k-y_0)\right].
\end{aligned}
\end{equation}
\Cref{alg-WGDA} uses $\tau_k=\eta_k/\lambda$ in both updates, which is a common change of time scale. 

\begin{algorithm}[H]
\caption{Wasserstein Gradient Descent-Ascent (WGDA)}
\label{alg-WGDA}
\KwIn{Initial particles $\{\theta_0^j\}_{j=1}^m$ and observed samples $\{y_i\}_{i=1}^n$, where $x_0^i=y_i$; number of iterations $T$; step size $\eta_k>0$; tuning parameter $\lambda>0$}
\For{$k=0,\ldots,T-1$}{
Estimate the $\theta$ score from the current data particles:
\[
\hat s_\theta(\theta)=\frac1{n_k}\sum_{r=1}^{n_k}s_\theta(X_k^r,\theta),\qquad
X_k^r\overset{\mathrm{iid}}\sim\frac1n\sum_{i=1}^n\delta_{x_k^i}.
\]
Update each $\theta$ particle using independent $\xi_k^j\sim\cN(0,I_d)$:
\[
\theta_{k+1}^j=\theta_k^j-\frac{n\eta_k}{\lambda}\hat s_\theta(\theta_k^j)+\sqrt{2\eta_k/\lambda}\,\xi_k^j.
\]
Estimate the $x$ score from the current parameter particles:
\[
\hat s_x(x)=\frac1{m_k}\sum_{r=1}^{m_k}s_x(x,\Theta_k^r),\qquad
\Theta_k^r\overset{\mathrm{iid}}\sim\frac1m\sum_{j=1}^m\delta_{\theta_k^j}.
\]
Update each $x$ particle:
\begin{equation*}
    x_{k+1}^i=\operatorname{Proj}_{\cX}\left[x_k^i+\frac{n\eta_k}{\lambda}\hat s_x(x_k^i)-\eta_kp\|x_k^i-y_i\|^{p-2}(x_k^i-y_i)\right].
\end{equation*}
}
\Return{Parameter particles $\{\theta_T^j\}_{j=1}^m$ and perturbed samples $\{x_T^i\}_{i=1}^n$}
\end{algorithm}
The algorithm above uses minibatches to approximate the scores: $s_\theta$ is approximated using $n_k$ data samples, and $s_x$ is approximated using $m_k$ samples of $\theta$. At each iteration, the data distribution is the empirical distribution of $x_k^1,\ldots,x_k^n$, and the latent variable distribution is the empirical distribution of the $m$ particles $\theta_k^1,\ldots,\theta_k^m$.

\paragraph{Convergence.}
In \Cref{sec-wgda-convergence}, we establish convergence of the mean-field flow \eqref{joint-flow} under \Cref{ass:adv-curvature,assum:scx}. For $p=2$ and $\lambda>nM/2$, the gradient flow has a unique saddle point and satisfies
\begin{equation*}
\mathsf D^2\big((\q_t,\pi_t),(\q_\lambda^\star,\pi_\lambda^\star)\big)
\le e^{-2\gamma t}\mathsf D^2\big((\q_0,\pi_0),(\q_\lambda^\star,\pi_\lambda^\star)\big),
\end{equation*}
where $\gamma=\min\{n\alpha,2\lambda-nM\}$.
Here, $M$ is an upper bound on $\nabla_x^2\ell$, and $\mathsf D$ combines the $\W_2$ distance between parameter laws with conditional $\W_2$ distances between perturbation distributions given the observed samples.
\endgroup

\subsection{Illustration on Simple Linear Regression}
As a toy illustration, consider the univariate linear regression$\tilde y_i = \beta_1 + \beta_2\tilde x_i + \varepsilon_i$ with a single covariate $\tilde x_i\sim\cN(0,1)$, coefficients $\beta^\star=(\beta_1^\star,\beta_2^\star)=(0.5,1.5)$, and noise $\varepsilon_i\sim\cN(0,1)$. We draw $n=80$ observations and contaminate the responses at the $12\%$ of points with the largest covariate values by a fixed location shift.

We fix the covariates and perturb only the scalar responses. Since the response loss is quadratic, we use $\W_3$ so the transport penalty grows faster than the loss for large perturbations. We also vary $\lambda$ to change the effective radius of the ambiguity set.

We compare the DRVB posterior sampled by WGDA against the contaminated posterior sampled by Langevin Monte Carlo (LMC), using the clean posterior as the benchmark.  Each posterior distribution is displayed as samples in the $(\beta_1,\beta_2)$ space.

\Cref{fig:reg_intro} illustrates the results in two panels. The left panel shows that while contamination substantially displaces the LMC posterior from the clean version, DRVB corrects the posterior distribution towards the clean posterior and the true $\beta^\star$. As $\lambda$ decreases from large values, the radius $\delta$ grows. There is an optimal value $\lambda^\star$ at which WGDA recovers about $60\%$ of the displacement. Shrinking $\lambda$ beyond that over-shrinks the posterior, and the gap increases again. The optimal $\lambda^\star$ reflects the bias-variance tradeoff in the selection of the ambiguity radius, where a small radius leaves the contamination bias in place and a large radius over-corrects the posterior distribution.

\subsection{Comparison with Other Methods}
There are other methods that aim for robust Bayesian inference under distribution shift or model misspecification, including the coarsened posterior \citep{Miller2018} and Wasserstein approximate Bayesian computation (WABC; \citealp{Bernton2019ABCWasserstein}).

Draw $\theta$ from the prior and simulate $X_1,\ldots,X_n$ independently from $\p(\cdot\mid\theta)$. Let $\p_n^{\mathrm{sim}}=n^{-1}\sum_{i=1}^n\delta_{X_i}$. For a fixed tolerance $\delta$, the coarsened posterior is
\begin{equation}\label{c-posterior}
\q_\delta^c(\theta):=\p\left(\theta\mid\diverge(\p_n^{\mathrm{sim}},\hat\p_n)<\delta\right).
\end{equation}
For relative entropy coarsening, \citet{Miller2018} use an estimate of the KL divergence and replace the fixed tolerance by an independent exponential threshold with rate $a_{\mathrm{PP}}$. They approximate the resulting coarsened posterior by a power posterior with likelihood exponent $a_{\mathrm{PP}}/(a_{\mathrm{PP}}+n)$. With a fixed tolerance and a Wasserstein discrepancy, the conditioning construction in \Cref{c-posterior} gives the WABC target for simulated datasets of size $n$.

DRVB provides a gradient-based particle approximation to the generalized posterior, with a mean-field convergence guarantee under the curvature conditions of \Cref{thm:wgda-convergence}. Its coupling formulation perturbs the observed samples without solving an optimal transport problem at each iteration. This differs from the rejection-based Wasserstein comparison of \citet{Bernton2019ABCWasserstein}, which evaluates transport distances between simulated and observed data. Finite step sizes, particle approximation, and Monte Carlo score estimates contribute computational error in WGDA.

\section{Variational Inference} \label{sect-VI}
When the parameter space $\Theta \subseteq \R^d$ is high-dimensional, exact sampling methods suffer from expensive computation or slow mixing rate \citep{Robert2004}. A standard solution is variational inference (VI; \citep{Wainwright2008,Blei2017}), which constrains the optimization problem~\eqref{true-Bayes} to a tractable family of distributions $\cQ \subseteq  \cP_{2, ac}(\Theta)$. Common choices of $\cQ$ include space of Gaussian distributions or the space of product measures.  To account for distribution shift, we design a distributionally robust approach to VI by extending DRVB.

\subsection{Choosing a Variational Family for DRVB}
To extend variational inference to a distributional robust setting,  we could minimize the objective in \eqref{Bayes-DRO} over a constrained subset $ \cQ\left(\Theta \right)$ of $\cP_{2, ac}(\Theta)$, called the \emph{variational family}:
\begin{problem} \label{classical-VI}
(\q_\delta^\star, \p_\delta^\star)\in \arg \min_{\q \in \cQ(\Theta)}  \max_{\diverge \left(\p, \hat \p_n \right) \leq \delta} \cF \left( \q, \p \right).
\end{problem}
The main motivation for VI is computational. When we choose $\cQ\left(\Theta \right)$ as the set of all Gaussians, the algorithm becomes a gradient flow of the mean and covariance.

Common choices of $\cQ$ include the family of product distributions (corresponding to mean-field variational inference) and the exponential family \citep{Wainwright2008}. In conditionally conjugate models, mean-field VI admits efficient updates via coordinate ascent variational inference (CAVI) \citep{Blei2017}. However, in the robust setting of \Cref{classical-VI}, CAVI is not directly applicable since it relies on fixed-point equations for the mean-field solution \citep{Lacker2023}.

To compute \eqref{classical-VI}, one can parametrize $\cQ$ using vectors in Euclidean space and apply gradient-based methods, such as black-box variational inference \citep{Ranganath2014}, or parametrize $\cQ$ using one-dimensional transport maps and apply the projected gradient descent method of \citet{Jiang2023}. If $\cQ$ is a parametric family indexed by $\omega \in \Omega \subseteq \R^k$, the gradient flow in $\theta$ is replaced by a projected gradient flow on the parameter space $\Omega$.

\subsection{DRVB for Latent Variable Models}
Bayesian models for large datasets often feature both local and global latent variables. Given observed data $\bx := \{x_1,\dots,x_n\}$, each $x_i$ is paired with a local latent variable $z_i\in\mathbb R^m$. The joint distribution of $\bz = \{z_1,\dots,z_n\}$ is governed by a global latent parameter $\theta$. Model fidelity is quantified via a separable loss $\ell(\bx,\bz,\theta)=\sum_{i=1}^n \ell(x_i,z_i,\theta)$, which can correspond to negative log-likelihood in standard probabilistic specifications. For Bayesian models we take $\ell(x,z,\theta)=-\log\p(x,z\mid\theta)-n^{-1}\log\p(\theta)$. In the algorithm, $s_\theta=\nabla_\theta\ell$ and $s_x=\nabla_x\ell$ refer to this full loss.

As practical examples, $x_i$ may represent an image with $z_i$ a five-dimensional vector encoding its latent feature representation. A canonical case is the Gaussian mixture model, where $z_i$ indexes cluster membership for $x_i$, $\theta$ collects cluster means and covariance matrices, and $\ell$ equals the negative model log-likelihood. A further illustrative example is probabilistic principal component analysis (PPCA; \citet{Tipping1999PPCA}), in which $z_i$ provides the low-dimensional latent embedding of $x_i$ and $\theta$ contains observation noise parameters plus the loading matrix.

Standard posterior inference for such hierarchical models relies on mean-field variational inference (MFVI). Let $\cQ$ be the mean-field variational family satisfying
\begin{equation}
\cQ =  \left\{\q(\bz, \theta) =  \prod_{i = 1}^n \q(z_i) \q(\theta) \right\}.
\end{equation}

Since $z_i$ is defined per sample, we use amortized neural networks to reformulate the variational objective as an empirical risk minimization problem \citep{Amos2023}. Concretely, we parameterize each local variational factor as $\q(z_i;f(x_i))$, where $\cE$ is a class of encoder networks and $f\in\cE$ maps each input $x_i$ to the local variational parameters. Let
\begin{equation}
{\Psi(x,\theta,f)} := \EE{\q(z; f(x))}{\ell(x, z, \theta)} + \H\left(\q(z; f(x))\right).
\end{equation}
The amortized variational inference problem is written as 
\begin{equation}
(f^\star, \q^\star(\theta)) \in \arg \min_{f \in \cE, \q(\theta) \in \cP_{2, ac}(\Theta)}
\left\{ \EE{\q(\theta)}{\sum_{i = 1}^n {\Psi(x_i,\theta,f)}} + \H\left(\q(\theta)\right) \right\}.
\end{equation}

We next extend this approach to the distributionally robust setting. The amortized DRVB formulation jointly optimizes the encoder network $f$ and global variational posterior $\q(\theta)$ against worst-case data perturbations, stated below as an optimization problem:
\begin{problem} \label{amortized-DRVB}
\begin{aligned}
&(f_\lambda^\star,\q_\lambda^\star,\pi_\lambda^\star)\in
\arg\min_{\substack{f\in\cE\\\q\in\cP_{2,ac}(\Theta)}}
\max_{\substack{\pi\in\cP_p(\cX\times\cX)\\\pi_y=\hat\p_n}} \left\{n\EE{\q(\theta)}{\EE{\pi_x(x)}{\Psi(x,\theta,f)}}
+\H(\q)-\lambda\cC_p^p(\pi)\right\}.
\end{aligned}
\end{problem}
The corresponding distributionally robust variational posterior factorizes as
\begin{equation*}
\q_\lambda^\star(\bz,\theta) = \bigl[\prod_{i=1}^n \q(z_i;f_\lambda^\star(x_i))\bigr]\,\q_\lambda^\star(\theta).
\end{equation*} In \Cref{app-amortized-DRVB}, we develop an amortized Wasserstein gradient descent–ascent algorithm to numerically solve the optimization in \eqref{amortized-DRVB}.

\section{Empirical Studies}
The empirical studies answer the following three questions:
\begin{enumerate}
    \item How does the DRVB posterior perform when we vary $\lambda$ and the contamination models? Does the sampling algorithm converge to a robust posterior?
    \item How well does the DRVB posterior recover the clean posterior for $\beta$ under different contamination models in the regression benchmarks?
    \item Does the robustness property of DRVB hold in models with local latent variables?
\end{enumerate}
To answer the first question, we conduct simulation studies using a univariate linear regression model (\Cref{sec:slr-simulation}). To answer the second question, we apply the DRVB algorithms to Bayesian linear regression of the Diabetes and LaLonde datasets (\Cref{sec:realistic-linreg}). To answer the third question, we use probabilistic PCA to examine recovery of the posterior for the noise parameter and recovery of the local latent embeddings (\Cref{sec:ppca-simulation}).

\subsection{General Setting}
\label{sec:empirical-setting}
We consider global, local, and weighted contamination (\Cref{sect-robustness,app-additional-robustness}). Let $\tilde x_i$ denote the $i$th clean observation, with empirical distribution $\tilde\p_n=n^{-1}\sum_{i=1}^n\delta_{\tilde x_i}$. Under global and local contamination, $x_i$ denotes the corresponding observed data point and $\hat\p_n=n^{-1}\sum_{i=1}^n\delta_{x_i}$. For each mechanism, we draw the noise variables $c_i$ from one of five candidate distributions, including exponential, normal, Laplace, Cauchy, and uniform. In regression, $\tilde y_i$ and $y_i$ denote the clean and contaminated responses, respectively.

In global and local contamination, we select a random subset $S$ of $n_c$ observations and contaminate their responses. Denote $b_i=\mathbf1\{i\in S\}$ as contamination indicator, $\epsilon=n_c/n$ as contamination ratio, and $\upsilon\geq0$ as the contamination magnitude. In global contamination, we replace the selected responses with:
\begin{equation*}
y_i=(1-b_i)\tilde y_i+b_i\upsilon c_i,
\end{equation*}
so that $d_{\mathrm{TV}}(\hat\p_n,\tilde\p_n)\le\epsilon$. In local contamination, we add $\upsilon c_i$ to the selected responses:
\begin{equation*}
y_i=\tilde y_i+b_i\upsilon c_i,
\end{equation*}
so that $\displaystyle \W_p^p(\hat\p_n,\tilde\p_n)\le\frac{\upsilon^p}{n}\sum_{i\in S}|c_i|^p$ for $p\geq1$.

In weighted contamination, the clean sample values remain fixed but their sampling weights are exponentially tilted by tilt intensity $m_{\mathrm{w}} > 0$:
\begin{equation*}
\hat w_i=\frac{\exp(m_{\mathrm{w}}c_i)}
{\sum_{j=1}^n\exp(m_{\mathrm{w}}c_j)}\qquad
\hat\p_n=\sum_{i=1}^n\hat w_i\delta_{\tilde x_i}
\end{equation*}
The resulting discrepancy is $D_{\mathrm{KL}}(\hat\bw\|n^{-1}\mathbf1)=\sum_{i=1}^n\hat w_i\log(n\hat w_i)$.

We benchmark DRVB against Langevin Monte Carlo (LMC, \citealp{Dalalyan2017}) on the contaminated data, Metropolis Markov chain Monte Carlo (Metropolis MCMC, \citealp{metropolis1953equation}), Hamiltonian Monte Carlo (HMC, \citealp{neal2011mcmc}), the No-U-Turn sampler (NUTS, \citealp{Hoffman2014}), normalizing-flow-adapted NUTS (NF), automatic differentiation variational inference (ADVI, \citealp{kucukelbir2017advi}), Stein variational gradient descent (SVGD, \citealp{Liu2016SVGD}), the coarsened power posterior (PP, \citealp{Miller2018}), and Wasserstein approximate Bayesian computation (WABC, \citealp{Bernton2019ABCWasserstein}). \Cref{app:baselines-methods} describes each of these algorithms in detail.

We measure posterior recovery by the Wasserstein distance to the clean posterior, using $\W_2$ for $\beta$ in regression and $\W_1$ for $\log\sigma$ in PPCA. Smaller distances indicate better performance. Curves report the median over up to $10$ independent replicates at each value of $\lambda$ for Wasserstein WGDA (algorithm for global / local contamination) or $\delta$ for $f$-DRVB (algorithm for weighted contamination).

\subsection{Univariate Linear Regression}
\label{sec:slr-simulation}

We generate $n=500$ independent observations from $\tilde x_i\sim\cN(0,0.1)$ and $\tilde y_i\mid\tilde x_i\sim\cN(\tilde x_i\beta^\star,1)$, with $\beta^\star=1.25$. Global contamination replaces $10\%$ of the responses using one of five noise families. We compare Wasserstein WGDA with the contaminated LMC posterior and the clean posterior estimated by LMC, and vary $\lambda$ to assess sensitivity to the ambiguity radius. The experiment uses $p = 3$ transport cost. See \Cref{app:empirical_details} for details.

\subsubsection{Posterior Recovery and Sensitivity to the Radius}
\label{sec:slr-verification}

\Cref{fig:SLR_Convergence,fig:SLR_Performance} show that WGDA reduces the displacement caused by contamination. Its posterior mean stabilizes between the means of the contaminated LMC posterior and the clean posterior, and its posterior density moves toward the clean posterior.

\begin{figure}[h!]
\centering
\includegraphics[width=\textwidth]{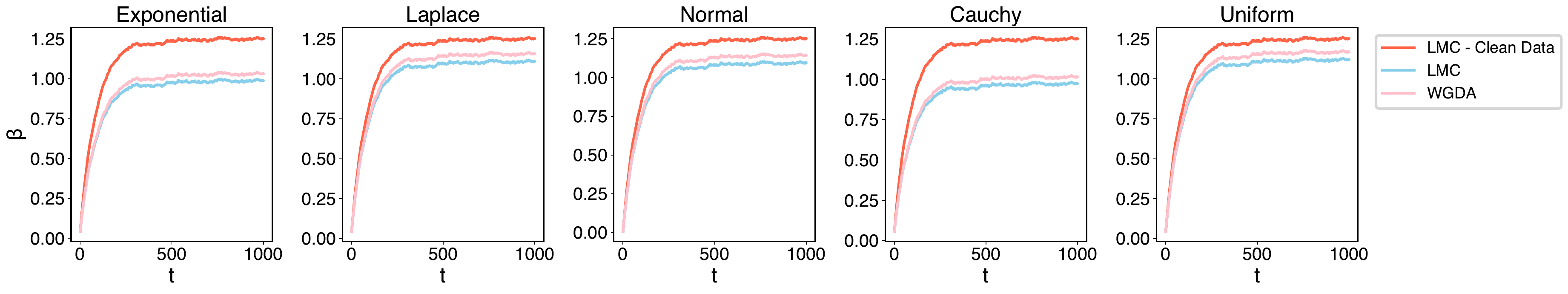}
\caption{\textbf{WGDA posterior-mean trajectories under global contamination.} The five panels show exponential, Laplace, normal, Cauchy, and uniform response contamination at $\lambda=10^{-4}$.}
\label{fig:SLR_Convergence}
\end{figure}

\begin{figure}[h!]
\centering
\includegraphics[width=\textwidth]{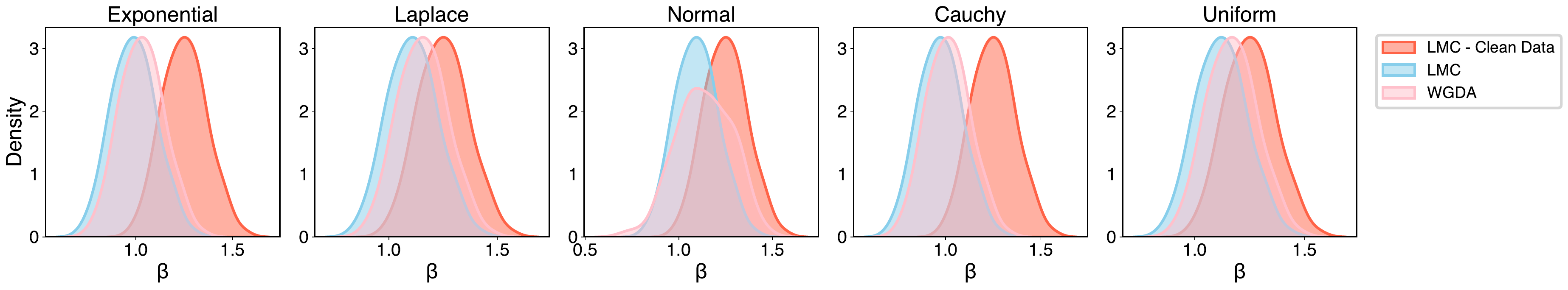}
\caption{\textbf{Posterior recovery under global contamination.} Kernel density estimates compare WGDA, the contaminated LMC posterior, and the clean posterior at $\lambda=10^{-4}$. WGDA brings the posterior location closer to the clean posterior across the five noise families.}
\label{fig:SLR_Performance}
\end{figure}

\Cref{fig:SLR_Hyperparam} summarizes the $\W_2$ distance to the clean posterior for $\beta$ over $10$ replicates. Smaller $\lambda$ gives better recovery over the displayed range. As $\lambda$ increases, the adversarial distribution stays closer to the observed data and WGDA approaches the contaminated LMC posterior. The size of the improvement varies across noise families, with a smaller relative gain under Cauchy contamination.

\begin{figure}[h!]
\centering
\includegraphics[width=\textwidth]{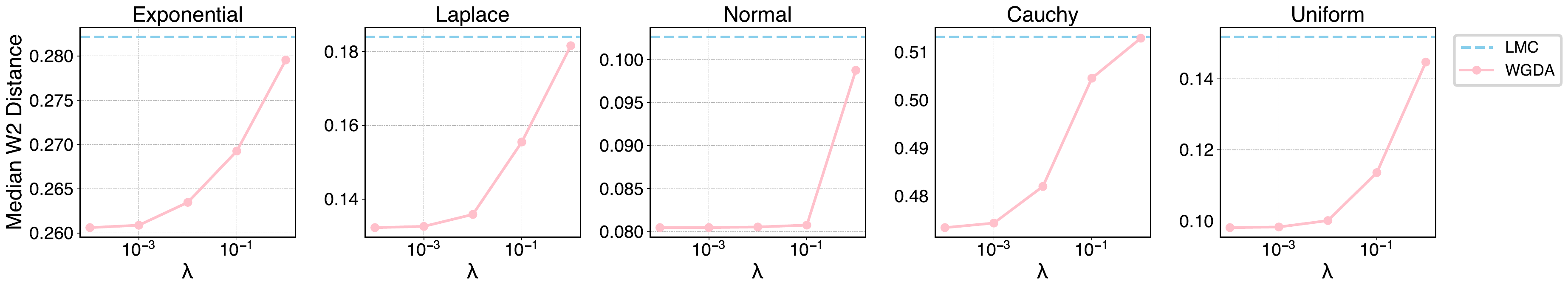}
\caption{\textbf{Accuracy of DRVB for Bayesian linear regression, measured in $\W_2$ across varying $\lambda$.} Each point is the median $\W_2$ distance to the clean posterior for $\beta$ over $10$ replicates. Increasing $\lambda$ reduces the effective ambiguity radius and moves WGDA toward the contaminated posterior sampled by LMC.}
\label{fig:SLR_Hyperparam}
\end{figure}

\subsection{Linear Regression Examples }
\label{sec:realistic-linreg}
We use the Diabetes and LaLonde NSW datasets to examine posterior recovery under contamination in realistic scenarios. The goal is to understand the performance of DRVB in the Bayesian analysis of real datasets. Both datasets contain continuous and discrete covariates. We also analyze the LaLonde data using only treatment and pre-treatment earnings in 1975 as covariates, as in the earlier analyses of \cite{lalondedata,Dehejia1999}; see  \Cref{app:lalonde-control}.
See \Cref{app:linear_regression_details} for experimental details.

\subsubsection{Diabetes Dataset}
\label{sec:diabetes_exp}
The Diabetes dataset \citep{diabetes_sklearn} contains $442$ observations. The response measures disease progression one year after baseline, and the covariates include age, sex, body mass index, average blood pressure, and six blood serum measurements. We regress the response on 10 covariates, using $353$ observations for training and fitting 11 coefficients including the intercept.

\begin{figure}[h!]
\centering
\includegraphics[width=\textwidth]{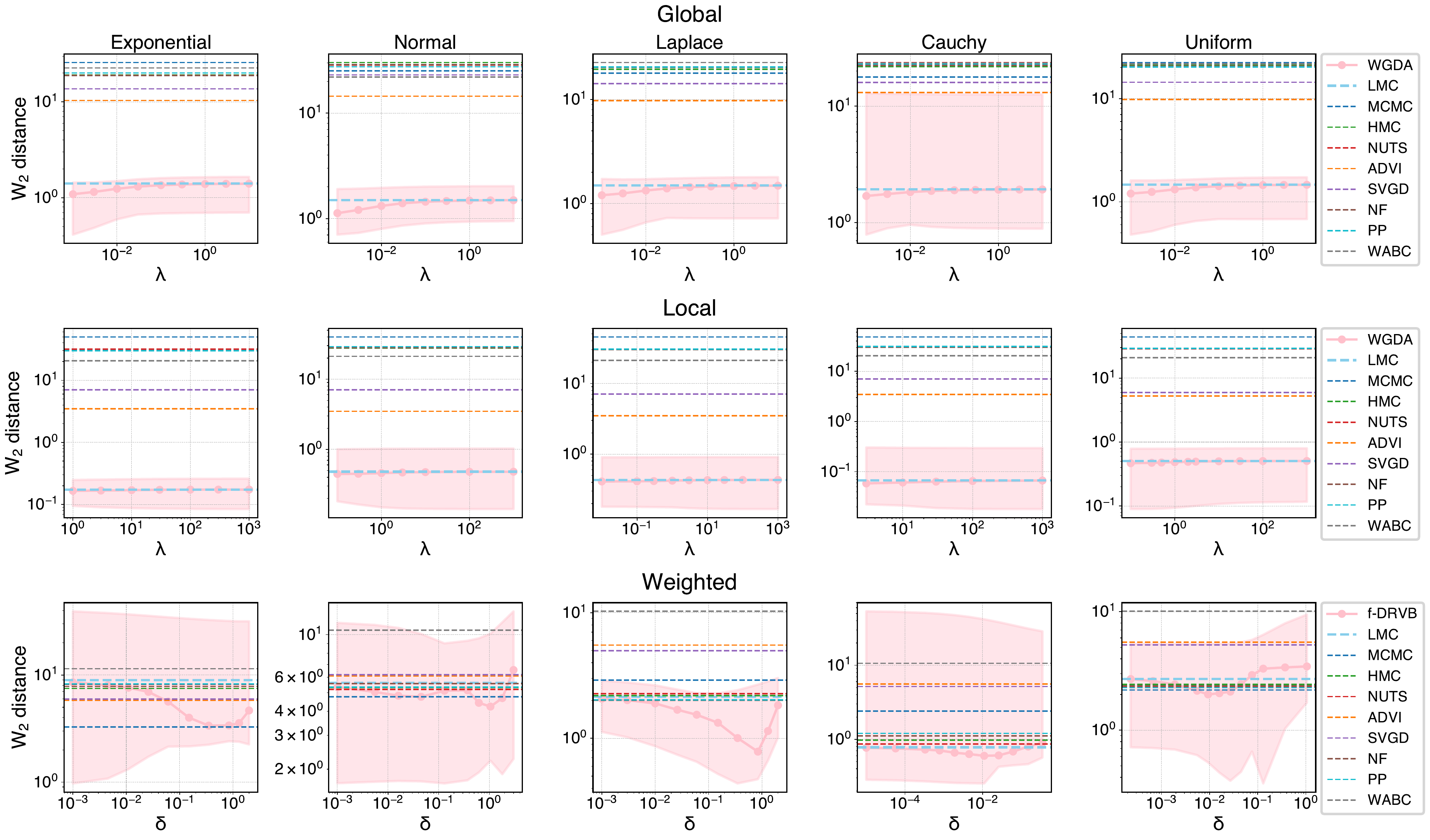}
\caption{\textbf{Accuracy of DRVB and other methods for diabetes data, measured in $\W_2$ across $3$ contamination regimes. }Curves show the median $\W_2$ distance to the clean posterior for $\beta$ over up to $10$ replicates. Rows correspond to global, local, and weighted contamination, and columns to noise families. The horizontal axis is $\lambda$ for WGDA and $\delta$ for $f$-DRVB. Smaller distances indicate better recovery.}
\label{fig:diabetes_core}
\end{figure}

\Cref{fig:diabetes_core} shows that WGDA improves posterior recovery under global exponential, normal, Laplace, and uniform contamination by reducing the distance to the clean posterior for $\beta$. The weighted formulation also improves recovery at suitable values of $\delta$. The improvement under global Cauchy contamination is small, possibly because of the heavy-tailed noise. Under local contamination, the contaminated LMC posterior is already close to the clean posterior, so DRVB provides only a small additional improvement.

The amount of correction offered by DRVB depends on the tuning parameter $\lambda$, which controls the effective ambiguity radius. Larger $\lambda$ restricts the adversarial perturbation and moves WGDA toward the contaminated LMC posterior. Under weighted contamination, increasing $\delta$ improves recovery over part of the displayed range, although the gains diminish at larger radii.

\subsubsection{LaLonde NSW}
\label{sec:lalonde_nsw_exp}
We use the LaLonde National Supported Work (NSW) dataset used in the work of Dehejia and Wahba\citep{Dehejia1999,lalondedata}, which contains $445$ participants. The data has a binary treatment variable that represents participation in the job-training problem. We model the post-treatment earnings in 1978 of each subject using an intercept and nine covariates, including treatment assignment, age, years of schooling, Black and Hispanic indicators, marital status, an indicator for having no degree, and pre-treatment earnings in 1974 and 1975. After a training--validation split, we have $356$ training samples and $89$ test samples. 

\begin{figure}[h!]
\centering
\includegraphics[width=\textwidth]{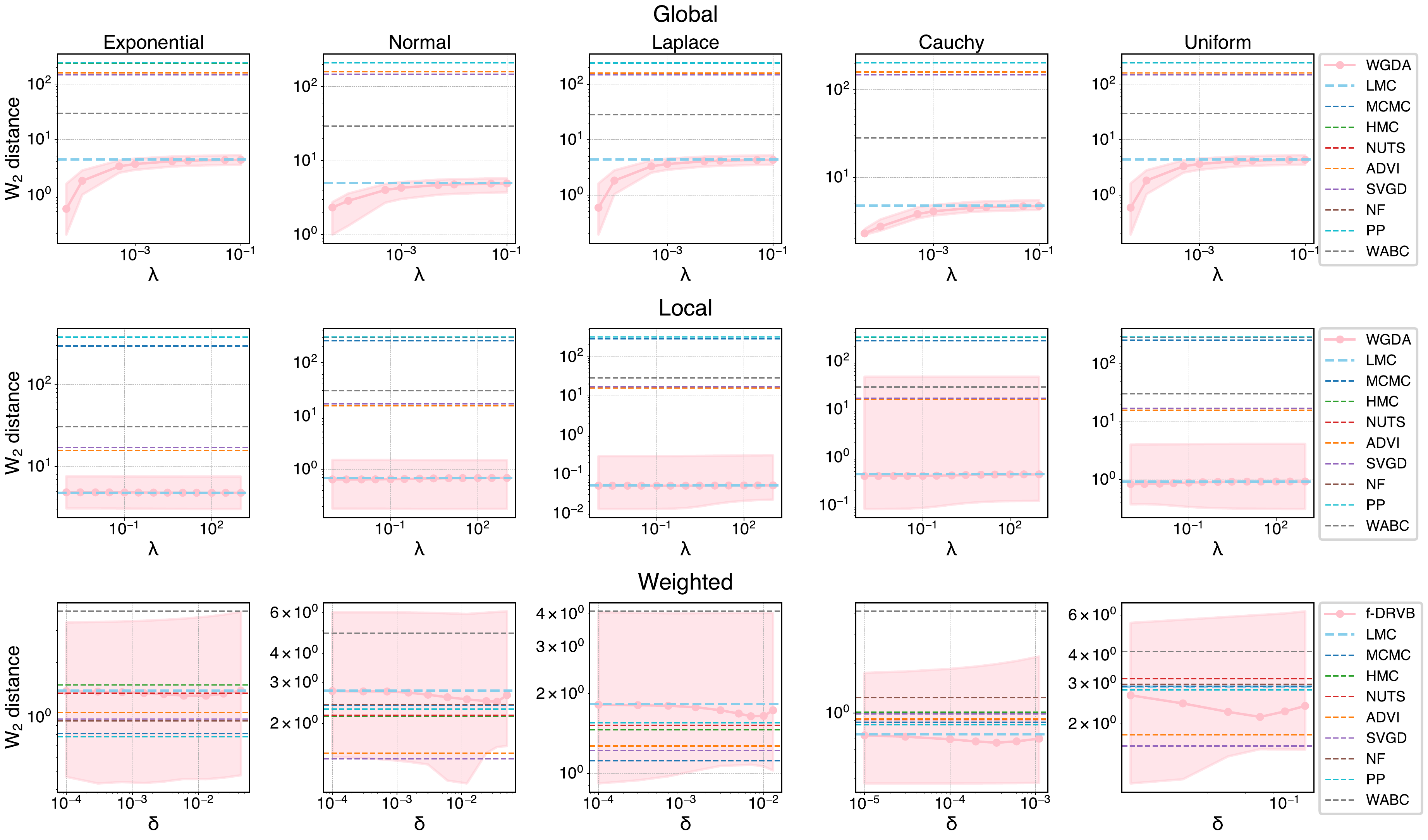}
\caption{\textbf{Accuracy of DRVB and other methods for the LaLonde NSW data, measured in $\W_2$ across $3$ contamination regimes.} Curves show the median $\W_2$ distance to the clean posterior for $\beta$ over up to $10$ replicates, with the same layout as \Cref{fig:diabetes_core}. WGDA yields its clearest improvement under global contamination. Under weighted contamination, several baselines attain smaller distances than $f$-DRVB.}
\label{fig:lalonde_core}
\end{figure}

The first and second rows of \Cref{fig:lalonde_core} display the results for global and local contamination. 
At smaller $\lambda$, WGDA is closer to the clean posterior than the contaminated LMC posterior across the global contamination settings. Its distance increases towards the level attained by the contaminated posterior as $\lambda$ increases. Under local contamination, the two methods have similar distances over the displayed range. The last row of \Cref{fig:lalonde_core} displays the results for weighted contamination. Although $f$-DRVB improves on the contaminated LMC posterior in several settings, some baselines remain closer to the clean posterior. One possible explanation is that reweighting changes the proportions of discrete subgroups, and the minimax objective need not recover their clean proportions.

The posterior intervals in \Cref{app:additional_results} provide more information about the inferential aspects of DRVB by comparing the point estimates and $95\%$ credible intervals under the DRVB posterior compared with the clean posterior.

\subsection{Probabilistic Principal Component Analysis}
\label{sec:ppca-simulation}

We fit the PPCA model \citep{Tipping1999PPCA}, $x_i=\mu+Wz_i+e_i$, with mean $\mu$, $z_i\sim\cN(0,I_d)$, and $e_i\sim\cN(0,\sigma^2I_\kappa)$. The global parameters are $(W,\sigma^2)$. In the simulation, we use $n=100$, $d=2$, $\kappa=10$, and $\sigma^{2\star}=0.5$. The simulated latent variables are bimodal, which allows us to assess the fitted Gaussian latent model under misspecification (\Cref{app:simulated_ppca_details}). We consider all three contamination mechanisms and five noise families. \Cref{app:empirical_details} provides the contamination parameters and posterior score derivation.

In PPCA, the loading matrix $W$ and latent variables $z_i$ are identifiable only up to rotation. Thus, we compare methods using the $\W_1$ distance between their marginal posterior for $\log\sigma$ and its clean-data counterpart. Moreover, we assess recovery of the local latent variables $z_i$ after Procrustes alignment in \Cref{app-amortized-wgda-property}.

\subsubsection{Posterior Recovery and Sensitivity Analysis}
\label{sec:ppca-recovery}
\begin{figure}[h!]
\centering
\includegraphics[width=\textwidth]{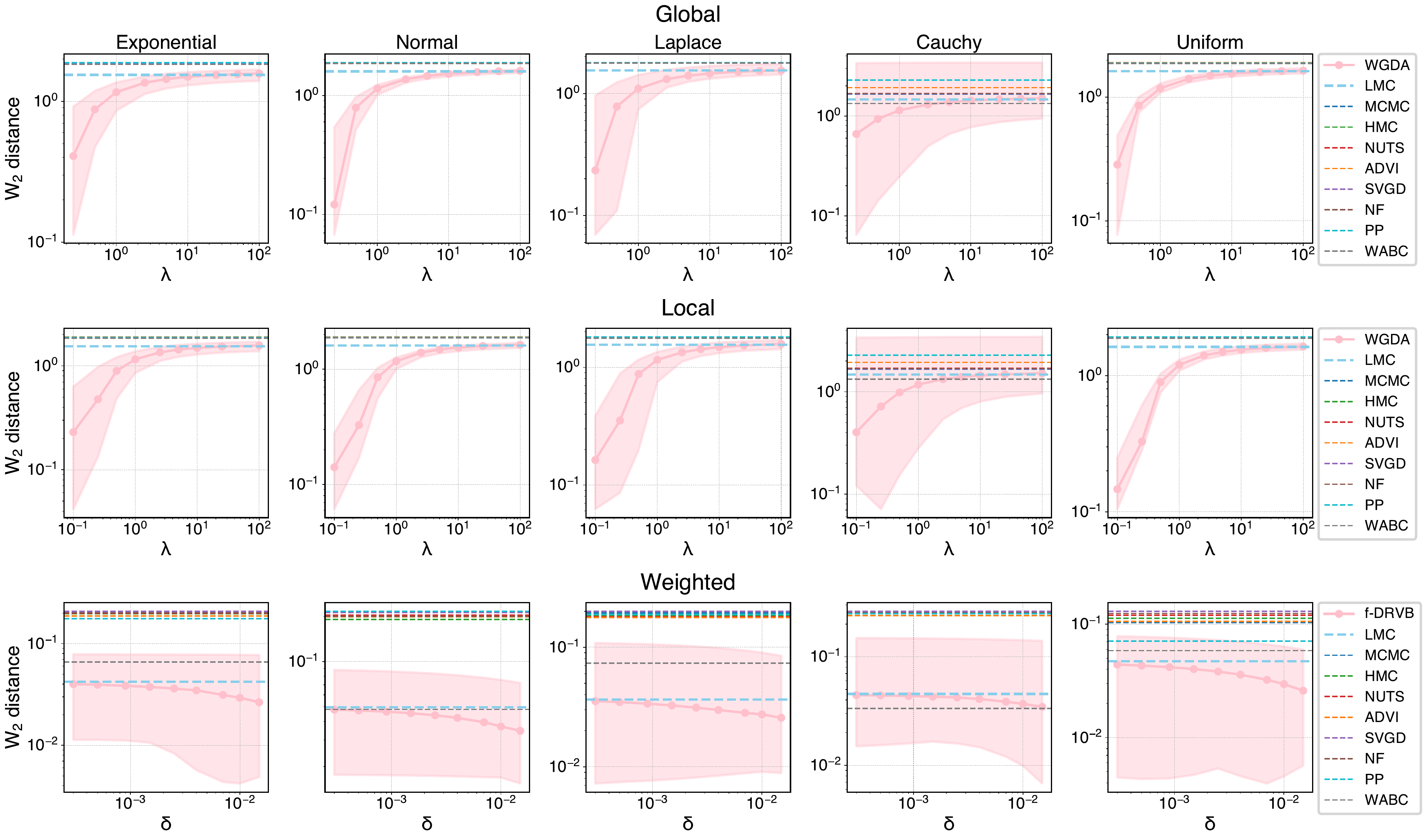}
\caption{\textbf{Accuracy of DRVB and other methods for probabilistic PCA, measured in $\W_1$ across $3$ contamination regimes.} Each curve reports the median $\W_1$ distance to the clean posterior for $\log\sigma$ over up to $10$ replicates. The horizontal axis is $\lambda$ for global and local contamination and $\delta$ for weighted contamination.}
\label{fig:PPCA_grid}
\end{figure}

\Cref{fig:PPCA_grid} shows that, at suitable radii, DRVB draws for $\log\sigma$ are closer to the clean posterior under all three contamination models. Under global and local contamination, smaller $\lambda$ generally reduces the distance to the clean posterior, while larger $\lambda$ moves WGDA toward the contaminated posterior. Under weighted contamination, the distance generally decreases as $\delta$ increases.

\section{Discussion}
In this paper, we propose the Distributionally Robust Variational Bayes (DRVB) as a method to perform robust posterior sampling under data contamination. We derive our method from a distributionally robust generalization of the variational Bayes problem. Our theory establishes asymptotic normality and finite-sample robustness guarantees for the resulting generalized posterior.  On the computational side, we developed a Wasserstein Gradient Descent-Ascent (WGDA) algorithm to sample from the Wasserstein DRVB solution based on the technique of gradient flow. Finally, we demonstrate our algorithms in simulations and regression benchmarks.  

One direction is to study DRVB with a kernel-based discrepancy, such as the maximum mean discrepancy (MMD; \citealp{Gretton2012-do}) or the kernelized Stein discrepancy (KSD; \citealp{Liu2016-bp}). Both discrepancies have been used in robust Bayesian inference under model misspecification \citep{wu2024adaptive}.

On the theory side, our finite-sample guarantees require strong convexity of the loss $\ell$ in the direction of parameter $\theta$. It is interesting to explore ways to relax the strong convexity assumptions, as well as algorithms to perform DRVB in the non-convex case. 

One advantage of DRVB over other robust Bayes methods is its flexibility with latent variable models. As variational inference is frequently used in representation modeling \citep{Kingma2019survey}, it is also of interest to design distributionally robust representation learning algorithms using some version of the amortized DRVB method.

\ifanonymous\else
\subsubsection*{Acknowledgments}
We thank Nicolas Garcia Trillos for valuable discussions, and Binghe Zhu for contributing to the early stages of this project.

Yixin Wang was supported in part by funding from the Office of Naval Research under grant N00014-23-1-2590, the Department of Energy under grant DE-SC0026902, the National Science Foundation under grants DMS-2310831, DMS-2428059, IIS-2435696, and IIS-2440954, Two Sigma Investments LP, the Science of Trustworthy AI program at Schmidt Sciences, and LG Management Development Institute AI Research.
\fi

{
\bibliographystyle{plainnat}
\bibliography{bib}

@article{Jiang2008-zw,
  author    = {Jiang, Wenxin and Tanner, Martin A},
  title     = {{Gibbs} Posterior for Variable Selection in High-Dimensional Classification and Data Mining},
  journal   = {The Annals of Statistics},
  year      = {2008},
  volume    = {36},
  number    = {5},
  pages     = {2207--2231},
  publisher = {Institute of Mathematical Statistics},
  doi       = {10.1214/07-aos547}
}

@article{Lyddon2019,
  author    = {Simon P Lyddon and C C Holmes and S G Walker},
  title     = {General {Bayesian} updating and the loss-likelihood bootstrap},
  journal   = {Biometrika},
  year      = {2019},
  volume    = {106},
  number    = {2},
  pages     = {465--478},
  publisher = {Oxford University Press},
  doi       = {10.1093/biomet/asz006}
}

@misc{Pompe2021-nj,
  author        = {Emilia Pompe},
  title         = {Introducing prior information in Weighted Likelihood Bootstrap with applications to model misspecification},
  year          = {2021},
  howpublished  = {arXiv preprint arXiv:2103.14445},
  eprint        = {2103.14445},
  archiveprefix = {arXiv},
  primaryclass  = {stat.ME}
}

@article{Yiu2023Semiparametric,
  author        = {Andrew Yiu and Edwin Fong and Chris Holmes and Judith Rousseau},
  title         = {Semiparametric posterior corrections},
  journal       = {Journal of the Royal Statistical Society Series B: Statistical Methodology},
  year          = {2025},
  volume        = {87},
  number        = {4},
  pages         = {1025--1054},
  doi           = {10.1093/jrsssb/qkaf005},
  eprint        = {2306.06059},
  archiveprefix = {arXiv},
  primaryclass  = {stat.ME}
}

@article{Zhang2006-sq,
  author    = {Zhang, Tong},
  title     = {Information-theoretic upper and lower bounds for statistical estimation},
  journal   = {IEEE Transactions on Information Theory},
  year      = {2006},
  volume    = {52},
  number    = {4},
  pages     = {1307--1321},
  publisher = {IEEE},
  doi       = {10.1109/tit.2005.864439}
}

@article{Jewson2018-mw,
  author    = {Jewson, Jack and Smith, Jim Q and Holmes, Chris},
  title     = {Principles of {B}ayesian Inference Using General Divergence Criteria},
  journal   = {Entropy},
  year      = {2018},
  volume    = {20},
  number    = {6},
  pages     = {442},
  publisher = {Multidisciplinary Digital Publishing Institute},
  doi       = {10.3390/e20060442},
  language  = {en}
}

@article{Shao2018-ef,
  author    = {Shao, Stephane and Jacob, Pierre E and Ding, Jie and Tarokh, Vahid},
  title     = {{Bayesian} Model Comparison with the {H}yvärinen Score: Computation and Consistency},
  journal   = {Journal of the American Statistical Association},
  year      = {2019},
  volume    = {114},
  number    = {528},
  pages     = {1826--1837},
  publisher = {Taylor \& Francis},
  doi       = {10.1080/01621459.2018.1518237}
}

@article{Fiksel2022,
  author   = {Jacob Fiksel and Abhirup Datta and Agbessi Amouzou and Scott Zeger},
  title    = {Generalized {Bayes} Quantification Learning under Dataset Shift},
  journal  = {Journal of the American Statistical Association},
  year     = {2022},
  volume   = {117},
  number   = {540},
  pages    = {2163--2181},
  doi      = {10.1080/01621459.2021.1909599},
  issn     = {1537274X}
}

@article{Wainwright2008,
  author    = {Wainwright, Martin J. and Jordan, Michael I.},
  title     = {Graphical models, exponential families, and variational inference},
  journal   = {Foundations and Trends in Machine Learning},
  year      = {2008},
  volume    = {1},
  number    = {1--2},
  pages     = {1--305},
  publisher = {Now Publishers, Inc.},
  doi       = {10.1561/2200000001}
}

@book{Ambrosio2005,
  author    = {Luigi Ambrosio and Nicola Gigli and Giuseppe Savaré},
  title     = {Gradient Flows: In Metric Spaces and In the Space of Probability Measures},
  year      = {2005},
  publisher = {Birkh{\"a}user Basel},
  edition   = {First},
  doi       = {10.1007/b137080}
}

@article{Kingma2019survey,
  author   = {Diederik P. Kingma and Max Welling},
  title    = {An introduction to variational autoencoders},
  journal  = {Foundations and Trends in Machine Learning},
  year     = {2019},
  volume   = {12},
  number   = {4},
  pages    = {307--392},
  doi      = {10.1561/2200000056},
  issn     = {19358245}
}

@article{Giordano2018,
  author  = {Ryan Giordano and Tamara Broderick and Michael I Jordan},
  title   = {Covariances, robustness, and variational {Bayes}},
  journal = {Journal of Machine Learning Research},
  year    = {2018},
  volume  = {19},
  number  = {51},
  pages   = {1--49}
}

@article{Amos2023,
  author   = {Brandon Amos},
  title    = {Tutorial on Amortized Optimization},
  journal  = {Foundations and Trends in Machine Learning},
  year     = {2023},
  volume   = {16},
  number   = {5},
  pages    = {592--732},
  doi      = {10.1561/2200000102},
  issn     = {1935-8237}
}

@article{Knoblauch2022,
  author  = {Jeremias Knoblauch and Jack Jewson and Theodoros Damoulas},
  title   = {An optimization-centric view on {Bayes}' rule: Reviewing and generalizing variational inference},
  journal = {Journal of Machine Learning Research},
  year    = {2022},
  volume  = {23},
  number  = {132},
  pages   = {1--109}
}

@article{Blei2017,
  author    = {David M Blei and Alp Kucukelbir and Jon D McAuliffe},
  title     = {Variational inference: A review for statisticians},
  journal   = {Journal of the American Statistical Association},
  year      = {2017},
  volume    = {112},
  number    = {518},
  pages     = {859--877},
  publisher = {Taylor \& Francis},
  doi       = {10.1080/01621459.2017.1285773}
}

@article{Miller2018,
  author    = {Jeffrey W Miller and David B Dunson},
  title     = {Robust {Bayesian} inference via coarsening},
  journal   = {Journal of the American Statistical Association},
  year      = {2019},
  volume    = {114},
  number    = {527},
  pages     = {1113--1125},
  publisher = {Taylor \& Francis},
  doi       = {10.1080/01621459.2018.1469995}
}

@article{Miller2021,
  author  = {Jeffrey W Miller},
  title   = {Asymptotic normality, concentration, and coverage of generalized posteriors},
  journal = {Journal of Machine Learning Research},
  year    = {2021},
  volume  = {22},
  number  = {168},
  pages   = {1--53}
}

@article{Kleijn2012,
  author    = {Bas J K Kleijn and Aad W van der Vaart},
  title     = {The {Bernstein}-von-{Mises} theorem under misspecification},
  journal   = {Electronic Journal of Statistics},
  year      = {2012},
  volume    = {6},
  pages     = {354--381},
  publisher = {Institute of Mathematical Statistics and Bernoulli Society},
  doi       = {10.1214/12-ejs675},
  issn      = {1935-7524}
}

@article{Minsker2017,
  author    = {Stanislav Minsker and Sanvesh Srivastava and Lizhen Lin and David B Dunson},
  title     = {Robust and scalable {Bayes} via a median of subset posterior measures},
  journal   = {Journal of Machine Learning Research},
  year      = {2017},
  volume    = {18},
  number    = {124},
  pages     = {1--40},
  publisher = {JMLR. org},
  issn      = {1532-4435}
}

@article{Bissiri2016,
  author    = {Pier Giovanni Bissiri and Chris C Holmes and Stephen G Walker},
  title     = {A general framework for updating belief distributions},
  journal   = {Journal of the Royal Statistical Society Series B: Statistical Methodology},
  year      = {2016},
  volume    = {78},
  number    = {5},
  pages     = {1103--1130},
  publisher = {Oxford University Press},
  doi       = {10.1111/rssb.12158}
}

@inproceedings{Ranganath2014,
  author    = {Rajesh Ranganath and Sean Gerrish and David Blei},
  title     = {Black box variational inference},
  booktitle = {Proceedings of the Seventeenth International Conference on Artificial Intelligence and Statistics},
  year      = {2014},
  volume    = {33},
  pages     = {814--822},
  publisher = {PMLR},
  series    = {Proceedings of Machine Learning Research}
}

@book{Villani2003,
  author    = {Villani, C{\'e}dric},
  title     = {Topics in optimal transportation},
  year      = {2003},
  volume    = {58},
  publisher = {American Mathematical Society},
  series    = {Graduate Studies in Mathematics}
}

@book{Villani2009,
  author    = {Villani, C{\'e}dric},
  title     = {Optimal Transport: Old and New},
  year      = {2009},
  volume    = {338},
  publisher = {Springer},
  series    = {Grundlehren der mathematischen Wissenschaften},
  doi       = {10.1007/978-3-540-71050-9}
}

@article{Dalalyan2017,
  author  = {Dalalyan, Arnak S.},
  title   = {Theoretical guarantees for approximate sampling from smooth and log-concave densities},
  journal = {Journal of the Royal Statistical Society Series B: Statistical Methodology},
  year    = {2017},
  volume  = {79},
  number  = {3},
  pages   = {651--676},
  doi     = {10.1111/rssb.12183}
}

@article{Jordan1998,
  author  = {Jordan, Richard and Kinderlehrer, David and Otto, Felix},
  title   = {The Variational Formulation of the {Fokker}-{Planck} Equation},
  journal = {SIAM Journal on Mathematical Analysis},
  year    = {1998},
  month   = {1},
  volume  = {29},
  number  = {1},
  pages   = {1--17},
  doi     = {10.1137/S0036141096303359},
  issn    = {0036-1410}
}

@book{Boyd2004,
  author    = {Boyd, Stephen and Vandenberghe, Lieven},
  title     = {Convex optimization},
  year      = {2004},
  publisher = {Cambridge University Press}
}

@inproceedings{Liu2016SVGD,
  author    = {Liu, Qiang and Wang, Dilin},
  title     = {{Stein} variational gradient descent: A general purpose {Bayesian} inference algorithm},
  booktitle = {Advances in Neural Information Processing Systems},
  year      = {2016},
  volume    = {29},
  pages     = {2378--2386}
}

@book{Robert2004,
  author    = {Robert, Christian P. and Casella, George},
  title     = {{Monte Carlo} Statistical Methods},
  year      = {2004},
  publisher = {Springer},
  address   = {New York},
  edition   = {Second},
  doi       = {10.1007/978-1-4757-4145-2}
}

@article{Bickel2012,
  author    = {Bickel, Peter J. and Kleijn, Bas J. K.},
  title     = {The semiparametric {Bernstein--von Mises} theorem},
  journal   = {The Annals of Statistics},
  year      = {2012},
  volume    = {40},
  number    = {1},
  pages     = {206--237},
  publisher = {Institute of Mathematical Statistics},
  doi       = {10.1214/11-aos921}
}

@book{VdV2000,
  author    = {Van der Vaart, Aad W},
  title     = {Asymptotic statistics},
  year      = {2000},
  volume    = {3},
  publisher = {Cambridge University Press},
  series    = {Cambridge Series in Statistical and Probabilistic Mathematics},
  doi       = {10.1017/CBO9780511802256},
  isbn      = {0521784506}
}

@article{Lacker2023,
  author  = {Daniel Lacker},
  title   = {Independent projections of diffusions: gradient flows for variational inference and optimal mean field approximations},
  journal = {Annales de l'Institut Henri Poincar{\'e}, Probabilit{\'e}s et Statistiques},
  year    = {2026},
  volume  = {62},
  number  = {1},
  pages   = {638--666},
  doi     = {10.1214/24-aihp1525}
}

@article{Hoffman2014,
  author  = {Hoffman, Matthew D. and Gelman, Andrew},
  title   = {The {No-U-Turn} sampler: Adaptively setting path lengths in {Hamiltonian Monte Carlo}},
  journal = {Journal of Machine Learning Research},
  year    = {2014},
  volume  = {15},
  number  = {47},
  pages   = {1593--1623}
}

@misc{Chewi2023,
  author = {Sinho Chewi},
  title  = {Log-Concave Sampling},
  year   = {2023},
  note   = {Book draft}
}

@article{Jiang2023,
  author  = {Yiheng Jiang and Sinho Chewi and Aram-Alexandre Pooladian},
  title   = {Algorithms for mean-field variational inference via polyhedral optimization in the {Wasserstein} space},
  journal = {Foundations of Computational Mathematics},
  year    = {2026},
  volume  = {26},
  number  = {3},
  pages   = {1859--1910},
  doi     = {10.1007/s10208-025-09721-x}
}

@article{Blanchet2019,
  author   = {Jose Blanchet and Yang Kang and Karthyek Murthy},
  title    = {Robust {Wasserstein} profile inference and applications to machine learning},
  journal  = {Journal of Applied Probability},
  year     = {2019},
  volume   = {56},
  number   = {3},
  pages    = {830--857},
  doi      = {10.1017/jpr.2019.49},
  issn     = {00219002}
}

@article{gao2023distributionally,
  author    = {Gao, Rui and Kleywegt, Anton},
  title     = {Distributionally robust stochastic optimization with {Wasserstein} distance},
  journal   = {Mathematics of Operations Research},
  year      = {2023},
  volume    = {48},
  number    = {2},
  pages     = {603--655},
  publisher = {INFORMS},
  doi       = {10.1287/moor.2022.1275}
}

@inproceedings{nietert2024outlier,
  author    = {Nietert, Sloan and Goldfeld, Ziv and Shafiee, Soroosh},
  title     = {Outlier-robust {Wasserstein} {DRO}},
  booktitle = {Advances in Neural Information Processing Systems},
  year      = {2023},
  volume    = {36},
  pages     = {62792--62820},
  doi       = {10.52202/075280-2743}
}

@article{nietert2023robust,
  author  = {Nietert, Sloan and Cummings, Rachel and Goldfeld, Ziv},
  title   = {Robust estimation under the {Wasserstein} distance},
  journal = {arXiv preprint arXiv:2302.01237},
  year    = {2023}
}

@inproceedings{nietert2022outlier,
  author    = {Nietert, Sloan and Goldfeld, Ziv and Cummings, Rachel},
  title     = {Outlier-robust optimal transport: Duality, structure, and statistical analysis},
  booktitle = {Proceedings of the Twenty-Fifth International Conference on Artificial Intelligence and Statistics},
  year      = {2022},
  volume    = {151},
  pages     = {11691--11719},
  publisher = {PMLR},
  series    = {Proceedings of Machine Learning Research}
}

@article{sagawa2019distributionally,
  title={Distributionally robust neural networks for group shifts: On the importance of regularization for worst-case generalization},
  author={Sagawa, Shiori and Koh, Pang Wei and Hashimoto, Tatsunori B and Liang, Percy},
  journal={arXiv preprint arXiv:1911.08731},
  year={2019}
}

@article{blanchet2019quantifying,
  author    = {Blanchet, Jose and Murthy, Karthyek},
  title     = {Quantifying distributional model risk via optimal transport},
  journal   = {Mathematics of Operations Research},
  year      = {2019},
  volume    = {44},
  number    = {2},
  pages     = {565--600},
  publisher = {INFORMS},
  doi       = {10.1287/moor.2018.0936}
}

@article{sinha2017certifying,
  title={Certifying some distributional robustness with principled adversarial training},
  author={Sinha, Aman and Namkoong, Hongseok and Volpi, Riccardo and Duchi, John},
  journal={arXiv preprint arXiv:1710.10571},
  year={2017}
}

@inproceedings{shafieezadeh2015distributionally,
  author    = {Shafieezadeh Abadeh, Soroosh and Mohajerin Esfahani, Peyman M and Kuhn, Daniel},
  title     = {Distributionally robust logistic regression},
  booktitle = {Advances in Neural Information Processing Systems},
  year      = {2015},
  volume    = {28}
}

@article{Dehejia1999,
  author   = {R.H. Dehejia and S. Wahba},
  title    = {Causal Effects in Nonexperimental Studies: Reevaluating the Evaluation of Training Programs},
  journal  = {Journal of the American Statistical Association},
  year     = {1999},
  volume   = {94},
  number   = {448},
  pages    = {1053--1062},
  doi      = {10.1080/01621459.1999.10473858}
}

@article{Gustafson2002,
  author   = {Paul Gustafson and Larry Wasserman},
  title    = {Local sensitivity diagnostics for {Bayesian} inference},
  journal  = {The Annals of Statistics},
  year     = {1995},
  volume   = {23},
  number   = {6},
  pages    = {2153--2167},
  doi      = {10.1214/aos/1034713652}
}

@book{Berger1985book,
  author    = {James O Berger},
  title     = {Statistical decision theory and {Bayesian} analysis},
  year      = {1985},
  publisher = {Springer},
  edition   = {Second},
  doi       = {10.1007/978-1-4757-4286-2},
  isbn      = {147574286X}
}

@article{Berger1986,
  author   = {James Berger and L. Mark Berliner},
  title    = {Robust {Bayes} and empirical {Bayes} analysis with $\epsilon$-contaminated priors},
  journal  = {The Annals of Statistics},
  year     = {1986},
  volume   = {14},
  number   = {2},
  pages    = {461--486},
  doi      = {10.1214/aos/1176349933}
}

@article{Sivaganesan1989,
  author   = {S. Sivaganesan and James O. Berger},
  title    = {Ranges of Posterior Measures for Priors with Unimodal Contaminations},
  journal  = {The Annals of Statistics},
  year     = {1989},
  volume   = {17},
  number   = {2},
  pages    = {868--889},
  doi      = {10.1214/aos/1176347148}
}

@inproceedings{lee2018minimax,
  author    = {Lee, Jaeho and Raginsky, Maxim},
  title     = {Minimax statistical learning with {W}asserstein distances},
  booktitle = {Advances in Neural Information Processing Systems},
  year      = {2018},
  volume    = {31}
}

@article{pflug2007ambiguity,
  author    = {Pflug, Georg and Wozabal, David},
  title     = {Ambiguity in portfolio selection},
  journal   = {Quantitative Finance},
  year      = {2007},
  volume    = {7},
  number    = {4},
  pages     = {435--442},
  publisher = {Taylor \& Francis},
  doi       = {10.1080/14697680701455410}
}

@misc{RobinMedical2019,
  author       = {{Robin Medical Inc.}},
  title        = {{MotionScout}: Motion artifact correction},
  year         = {n.d.},
  howpublished = {Product information},
  note         = {Accessed 26 October 2026}
}

@book{HuberRonchetti2009,
  author     = {Huber, Peter J. and Ronchetti, Elvezio M.},
  title      = {Robust statistics},
  year       = {2009},
  pages      = {xvi+354 pp. + loose erratum},
  publisher  = {John Wiley \& Sons, Inc., Hoboken, NJ},
  edition    = {Second},
  series     = {Wiley Series in Probability and Statistics},
  doi        = {10.1002/9780470434697},
  isbn       = {978-0-470-12990-6},
  mrclass    = {62-02 (62G35)},
  mrnumber   = {2488795},
  mrreviewer = {Rustam\ Ibragimov}
}

@article{loh2025theoretical,
  author    = {Loh, Po-Ling},
  title     = {A theoretical review of modern robust statistics},
  journal   = {Annual Review of Statistics and Its Application},
  year      = {2025},
  volume    = {12},
  number    = {1},
  pages     = {477--496},
  publisher = {Annual Reviews},
  doi       = {10.1146/annurev-statistics-112723-034446}
}

@article{barreno2010security,
  author    = {Barreno, Marco and Nelson, Blaine and Joseph, Anthony D and Tygar, J Doug},
  title     = {The security of machine learning},
  journal   = {Machine Learning},
  year      = {2010},
  volume    = {81},
  number    = {2},
  pages     = {121--148},
  publisher = {Springer},
  doi       = {10.1007/s10994-010-5188-5}
}

@inproceedings{tran2018spectral,
  author    = {Tran, Brandon and Li, Jerry and Madry, Aleksander},
  title     = {Spectral signatures in backdoor attacks},
  booktitle = {Advances in Neural Information Processing Systems},
  year      = {2018},
  volume    = {31}
}

@inproceedings{biggio2012poisoning,
  author    = {Biggio, Battista and Nelson, Blaine and Laskov, Pavel},
  title     = {Poisoning attacks against support vector machines},
  booktitle = {Proceedings of the Twenty-Ninth International Conference on Machine Learning},
  year      = {2012}
}

@inproceedings{steinhardt2017certified,
  author    = {Steinhardt, Jacob and Koh, Pang Wei W and Liang, Percy S},
  title     = {Certified defenses for data poisoning attacks},
  booktitle = {Advances in Neural Information Processing Systems},
  year      = {2017},
  volume    = {30}
}

@article{Sheng2025Stability,
  author  = {Shunan Sheng and Bohan Wu and Alberto González-Sanz and Marcel Nutz},
  title   = {Stability of mean-field variational inference},
  journal = {arXiv preprint arXiv:2506.07856},
  year    = {2025}
}

@article{DuchiNamkoong2021DROTheory,
  author   = {John C. Duchi and Hongseok Namkoong},
  title    = {Learning models with uniform performance via distributionally robust optimization},
  journal  = {The Annals of Statistics},
  year     = {2021},
  volume   = {49},
  number   = {3},
  pages    = {1378--1406},
  doi      = {10.1214/20-aos2004},
  issn     = {21688966}
}

@article{Trillos2023DRO,
  author  = {Camilo Garcia Trillos and Nicolas Garcia Trillos},
  title   = {On adversarial robustness and the use of {Wasserstein} ascent-descent dynamics to enforce it},
  journal = {Information and Inference: A Journal of the IMA},
  year    = {2024},
  volume  = {13},
  number  = {3},
  pages   = {iaae018},
  doi     = {10.1093/imaiai/iaae018}
}

@inproceedings{Cai2025MinMaxLangevin,
  author    = {Yang Cai and Siddharth Mitra and Xiuyuan Wang and Andre Wibisono},
  title     = {On the Convergence of Min-Max {Langevin} Dynamics and Algorithm},
  booktitle = {Proceedings of the Thirty-Eighth Conference on Learning Theory},
  year      = {2025},
  volume    = {291},
  pages     = {677--754},
  publisher = {PMLR},
  series    = {Proceedings of Machine Learning Research},
  note      = {arXiv:2412.20471}
}

@article{blanchet2024distributionally,
  author  = {Blanchet, Jose and Li, Jiajin and Lin, Sirui and Zhang, Xuhui},
  title   = {Distributionally robust optimization and robust statistics},
  journal = {Statistical Science},
  year    = {2025},
  volume  = {40},
  number  = {3},
  pages   = {351--377},
  doi     = {10.1214/24-STS955}
}

@article{huber1964robust,
  author  = {Huber, Peter J},
  title   = {Robust Estimation of a Location Parameter},
  journal = {The Annals of Mathematical Statistics},
  year    = {1964},
  volume  = {35},
  number  = {1},
  pages   = {73--101},
  doi     = {10.1214/aoms/1177703732}
}

@article{box1953non,
  author  = {Box, George E. P.},
  title   = {Non-normality and tests on variances},
  journal = {Biometrika},
  year    = {1953},
  volume  = {40},
  number  = {3-4},
  pages   = {318--335},
  doi     = {10.1093/biomet/40.3-4.318}
}

@incollection{tukey1960survey,
  author    = {Tukey, John Wilder},
  title     = {A survey of sampling from contaminated distributions},
  booktitle = {Contributions to Probability and Statistics: Essays in Honor of Harold Hotelling},
  year      = {1960},
  pages     = {448--485},
  publisher = {Stanford University Press}
}

@article{marusic2025theoretical,
  author  = {Marusic, Juraj and Avella Medina, Marco and Rush, Cynthia},
  title   = {A theoretical framework for {M}-posteriors: Frequentist guarantees and robustness properties},
  journal = {arXiv preprint arXiv:2510.01358},
  year    = {2025}
}

@article{wu2024adaptive,
  author  = {Wu, Bohan and Weinstein, Eli N. and Salehi, Sohrab and Wang, Yixin and Blei, David M.},
  title   = {Adaptive nonparametric perturbations of parametric models with generalized {Bayes}},
  journal = {Journal of Machine Learning Research},
  year    = {2026},
  volume  = {27},
  number  = {123},
  pages   = {1--63}
}

@article{Gretton2012-do,
  author  = {Gretton, Arthur and Borgwardt, Karsten M and Rasch, Malte J and Sch{\"o}lkopf, Bernhard and Smola, Alexander},
  title   = {A Kernel two-sample Test},
  journal = {Journal of Machine Learning Research},
  year    = {2012},
  volume  = {13},
  number  = {25},
  pages   = {723--773}
}

@book{CheNilRig25OT,
  author    = {Chewi, Sinho and Niles-Weed, Jonathan and Rigollet, Philippe},
  title     = {Statistical optimal transport},
  year      = {2025},
  volume    = {2364},
  pages     = {xiv+260},
  publisher = {Springer, Cham},
  series    = {Lecture Notes in Mathematics},
  doi       = {10.1007/978-3-031-85160-5},
  isbn      = {978-3-031-85159-9; 978-3-031-85160-5},
  note      = {\'Ecole d'\'Et\'e{} de Probabilit\'es de Saint-Flour
              XLIX---2019,
              \'Ecole d'\'Et\'e{} de Probabilit\'es de Saint-Flour.},
  mrclass   = {49-01 (49Q22 60D05 62Gxx)},
  mrnumber  = {4901218}
}

@inproceedings{Liu2016-bp,
  author    = {Liu, Qiang and Lee, Jason D and Jordan, Michael},
  title     = {A Kernelized {Stein} Discrepancy for Goodness-of-fit Tests},
  booktitle = {Proceedings of the Thirty-Third International Conference on Machine Learning},
  year      = {2016},
  volume    = {48},
  pages     = {276--284},
  publisher = {PMLR},
  series    = {Proceedings of Machine Learning Research}
}

@article{Matsubara2022robust,
  author     = {Matsubara, Takuo and Knoblauch, Jeremias and Briol, Fran{\c{c}}ois-Xavier and Oates, Chris J.},
  title      = {Robust generalised {B}ayesian inference for intractable
              likelihoods},
  journal    = {Journal of the Royal Statistical Society Series B: Statistical Methodology},
  year       = {2022},
  volume     = {84},
  number     = {3},
  pages      = {997--1022},
  doi        = {10.1111/rssb.12500},
  issn       = {1369-7412,1467-9868},
  fjournal   = {Journal of the Royal Statistical Society. Series B.
              Statistical Methodology},
  mrclass    = {62F15},
  mrnumber   = {4460583},
  mrreviewer = {Lin\ Zhang}
}

@article{ghosh2016robust,
  author    = {Ghosh, Abhik and Basu, Ayanendranath},
  title     = {Robust {Bayes} estimation using the density power divergence},
  journal   = {Annals of the Institute of Statistical Mathematics},
  year      = {2016},
  volume    = {68},
  number    = {2},
  pages     = {413--437},
  publisher = {Springer},
  doi       = {10.1007/s10463-014-0499-0}
}

@article{hooker2014bayesian,
  author    = {Hooker, Giles and Vidyashankar, Anand N},
  title     = {{Bayesian} model robustness via disparities},
  journal   = {TEST},
  year      = {2014},
  volume    = {23},
  number    = {3},
  pages     = {556--584},
  publisher = {Springer},
  doi       = {10.1007/s11749-014-0360-z}
}

@inproceedings{Husain2022,
  author    = {Hisham Husain and Jeremias Knoblauch},
  title     = {Adversarial Interpretation of {Bayesian} Inference},
  booktitle = {Proceedings of the Thirty-Third International Conference on Algorithmic Learning Theory},
  year      = {2022},
  volume    = {167},
  pages     = {553--572},
  publisher = {PMLR},
  series    = {Proceedings of Machine Learning Research},
  issn      = {26403498}
}

@misc{frazier2024exact,
  author       = {Frazier, David T. and Knoblauch, Jeremias and Jewson, Jack and Drovandi, Christopher},
  title        = {Exact sampling of {G}ibbs measures with estimated losses},
  year         = {2026},
  howpublished = {arXiv:2404.15649v3}
}

@article{KhuMaaPed25LInf,
  author   = {Khudiakova, Ksenia A. and Maas, Jan and Pedrotti, Francesco},
  title    = {{$L^\infty$}-optimal transport of anisotropic log-concave
              measures and exponential convergence in {F}isher's
              infinitesimal model},
  journal  = {The Annals of Applied Probability},
  year     = {2025},
  volume   = {35},
  number   = {3},
  pages    = {1913--1940},
  doi      = {10.1214/25-aap2162},
  issn     = {1050-5164,2168-8737},
  fjournal = {The Annals of Applied Probability},
  mrclass  = {49Q22 (60J60 92D25)},
  mrnumber = {4921347}
}

@article{mohajerin2018data,
  author    = {Mohajerin Esfahani, Peyman and Kuhn, Daniel},
  title     = {Data-driven distributionally robust optimization using the {Wasserstein} metric: Performance guarantees and tractable reformulations},
  journal   = {Mathematical Programming},
  year      = {2018},
  volume    = {171},
  number    = {1--2},
  pages     = {115--166},
  publisher = {Springer},
  doi       = {10.1007/s10107-017-1172-1}
}

@article{dewaskar2025robustifying,
  author    = {Dewaskar, Miheer and Tosh, Christopher and Knoblauch, Jeremias and Dunson, David B},
  title     = {Robustifying likelihoods by optimistically re-weighting data},
  journal   = {Journal of the American Statistical Association},
  year      = {2025},
  volume    = {120},
  number    = {551},
  pages     = {1787--1798},
  publisher = {Taylor \& Francis},
  doi       = {10.1080/01621459.2025.2468012}
}

@article{Bhatia2023BayesianRobustness,
  author   = {Bhatia, Kush and Ma, Yi-An and Dragan, Anca D. and Bartlett, Peter L. and Jordan, Michael I.},
  title    = {{Bayesian} Robustness: A Nonasymptotic Viewpoint},
  journal  = {Journal of the American Statistical Association},
  year     = {2024},
  volume   = {119},
  number   = {546},
  pages    = {1112--1123},
  doi      = {10.1080/01621459.2023.2174121},
  issn     = {1537274X}
}

@article{Bernton2019ABCWasserstein,
  author   = {Espen Bernton and Pierre E. Jacob and Mathieu Gerber and Christian P. Robert},
  title    = {Approximate {Bayesian} computation with the {Wasserstein} distance},
  journal  = {Journal of the Royal Statistical Society Series B: Statistical Methodology},
  year     = {2019},
  volume   = {81},
  number   = {2},
  pages    = {235--269},
  doi      = {10.1111/rssb.12312},
  issn     = {14679868}
}

@article{Tipping1999PPCA,
  author   = {Michael E. Tipping and Christopher M. Bishop},
  title    = {Probabilistic principal component analysis},
  journal  = {Journal of the Royal Statistical Society Series B: Statistical Methodology},
  year     = {1999},
  volume   = {61},
  number   = {3},
  pages    = {611--622},
  doi      = {10.1111/1467-9868.00196},
  issn     = {13697412}
}

@article{Berger1994,
  author    = {James O. Berger},
  title     = {An overview of robust {Bayesian} analysis},
  journal   = {TEST},
  year      = {1994},
  volume    = {3},
  number    = {1},
  pages     = {5--124},
  note      = {With discussion},
  publisher = {Springer},
  doi       = {10.1007/BF02562676},
  issn      = {1133-0686}
}

@book{Tsybakov2008,
  author    = {Tsybakov, Alexandre B.},
  title     = {Introduction to Nonparametric Estimation},
  year      = {2009},
  publisher = {Springer},
  series    = {Springer Series in Statistics},
  doi       = {10.1007/b13794},
  isbn      = {9780387790527}
}

@article{lalondedata,
  author    = {Robert J. LaLonde},
  title     = {Evaluating the Econometric Evaluations of Training Programs with Experimental Data},
  journal   = {American Economic Review},
  year      = {1986},
  volume    = {76},
  number    = {4},
  pages     = {604--620},
  publisher = {American Economic Association},
  issn      = {00028282}
}

@article{kucukelbir2017advi,
  author  = {Kucukelbir, Alp and Tran, Dustin and Ranganath, Rajesh and
             Gelman, Andrew and Blei, David M.},
  title   = {Automatic Differentiation Variational Inference},
  journal = {Journal of Machine Learning Research},
  year    = {2017},
  volume  = {18},
  number  = {14},
  pages   = {1--45}
}

@incollection{neal2011mcmc,
  author    = {Neal, Radford M.},
  editor    = {Brooks, Steve and Gelman, Andrew and Jones, Galin L. and Meng, Xiao-Li},
  title     = {{MCMC} Using {Hamiltonian} Dynamics},
  booktitle = {Handbook of Markov Chain Monte Carlo},
  year      = {2011},
  pages     = {113--162},
  publisher = {Chapman and Hall/CRC},
  doi       = {10.1201/b10905-6}
}

@article{metropolis1953equation,
  title   = {Equation of State Calculations by Fast Computing Machines},
  author  = {Metropolis, Nicholas and Rosenbluth, Arianna W. and
             Rosenbluth, Marshall N. and Teller, Augusta H. and Teller, Edward},
  journal = {The Journal of Chemical Physics},
  volume  = {21},
  number  = {6},
  pages   = {1087--1092},
  year    = {1953},
  doi     = {10.1063/1.1699114}
}

@article{papamakarios2021normalizingflowsprobabilisticmodeling,
  author  = {George Papamakarios and Eric Nalisnick and Danilo Jimenez Rezende and Shakir Mohamed and Balaji Lakshminarayanan},
  title   = {Normalizing Flows for Probabilistic Modeling and Inference},
  journal = {Journal of Machine Learning Research},
  year    = {2021},
  volume  = {22},
  number  = {57},
  pages   = {1--64}
}

@article{envelop_theorem,
  author   = {Milgrom, Paul and Segal, Ilya},
  title    = {Envelope Theorems for Arbitrary Choice Sets},
  journal  = {Econometrica},
  year     = {2002},
  volume   = {70},
  number   = {2},
  pages    = {583--601},
  doi      = {10.1111/1468-0262.00296}
}

@article{JeongRothenhausler2025,
  author  = {Yujin Jeong and Dominik Rothenh{\"a}usler},
  title   = {Calibrated Inference: Statistical Inference that Accounts for Both Sampling Uncertainty and Distributional Uncertainty},
  journal = {Journal of Machine Learning Research},
  year    = {2025},
  volume  = {26},
  number  = {196},
  pages   = {1--48}
}

@inproceedings{KingmaBa2015,
  author    = {Kingma, Diederik P. and Ba, Jimmy},
  title     = {Adam: A method for stochastic optimization},
  booktitle = {Proceedings of the Third International Conference on Learning Representations},
  year      = {2015},
  eprint    = {1412.6980}
}

@article{Csiszar1967,
  author  = {Csisz{\'a}r, Imre},
  title   = {Information-type measures of difference of probability distributions and indirect observations},
  journal = {Studia Scientiarum Mathematicarum Hungarica},
  year    = {1967},
  volume  = {2},
  pages   = {299--318}
}

@article{diabetes_sklearn,
author = {Bradley Efron and Trevor Hastie and Iain Johnstone and Robert Tibshirani},
title = {{Least angle regression}},
volume = {32},
journal = {The Annals of Statistics},
number = {2},
publisher = {Institute of Mathematical Statistics},
pages = {407 -- 499},
year = {2004},
doi = {10.1214/009053604000000067}
}
}
\clearpage
\endgroup
\loadgeometry{drvb-appendix-layout}
\singlespacing
\appendix

\section{Background for Wasserstein DRVB} \label{app-WGF}
This appendix contains useful definitions of optimal transport and gradient flow. Here $\mu,\nu$ are probability measures on the data space $\cX$ or the parameter space $\Theta$, and $\q$ a posterior on $\Theta$. The $p$-Wasserstein distance and the spaces $\cP_p$ are defined in \Cref{sec-divergence}. In the sampling step the same $\W_2$ metric is applied to posteriors on $\cP_{2,ac}(\Theta)$.

\subsection{First Variations and Wasserstein Gradients} \label{app-Wass-geometry}
We distinguish two notions of convexity for a functional on probability measures: it is \emph{convex} if it is convex under mixtures of measures, and \emph{geodesically convex} if it is convex along Wasserstein geodesics \citep[Chs.~16--17]{Villani2009}. We reserve ``convex'' for linear convexity and state geodesic convexity explicitly. 

For a functional $\cG$ on densities over a Euclidean space $\cZ$, the first variation $\delta\cG(\mu):\cZ\to\R$ is defined, up to an additive constant, by
\begin{equation*}
\left.\frac{\dd}{\dd\epsilon}\right|_{\epsilon=0}\cG(\mu+\epsilon\chi)=\int_{\cZ}\delta\cG(\mu)(z)\,\dd\chi(z)
\end{equation*}
for every signed measure $\chi$ of total mass zero. 

The \emph{Wasserstein space} of order $p$ is defined as
\begin{equation*}
\cP_p(\cX) := \left\{ \mu \in \cP(\cX) : \int_{\cX} \| x^\diamond  - x\|^p \, \mu(dx) < \infty \right\},
\end{equation*}
where $x^\diamond \in \cX$ is an arbitrary point.

The $\W_2$ gradient is defined as $\GradW\cG(\mu)=\nabla\delta\cG(\mu)$. For posterior sampling the relevant functional is $\cG(\q)=\EE{\q}{V(\theta)}+\H(\q)$ with $\H(\q):=\EE{\q}{\log\q(\theta)}$. If $V$ is $\alpha$-strongly convex, then $\cG$ is $\alpha$-geodesically convex on $(\cP_2(\Theta),\W_2)$ \citep{Villani2003}, the Wasserstein counterpart of strong log-concavity of the target posterior.

\subsection{Wasserstein Gradient Flows}
The Wasserstein gradient flow of $\cG$ is the curve $(\mu_t)_{t\ge0}$ solving $\partial_t\mu_t=\nabla\cdot\!\left(\mu_t\nabla\delta\cG(\mu_t)\right)$, equivalently the limit of the JKO \citep{Jordan1998,Ambrosio2005} proximal scheme 
\begin{equation*}
    \mu_{k+1}\in\argmin_{\mu\in\cP_2(\cZ)}\{\cG(\mu)+\tfrac{1}{2\eta}\W_2^2(\mu,\mu_k)\}. 
\end{equation*}
When $\q^\star(\theta)\propto\exp(-V(\theta))$ and $\cG(\q)=\KL{\q}{\q^\star}$, the associated particle dynamics are the Langevin diffusion
\begin{equation*}
\dd\theta_t=-\nabla V(\theta_t)\,\dd t+\sqrt{2}\,\dd B_t,
\end{equation*}
which is the basis for the $\theta$-flow in \Cref{joint-flow}. The $x$-flow applies the same first-variation calculus to the adversarial data distribution.

\subsection{Transport-Information Inequality}
The robustness proofs require the following $L^p$ transport-information inequality. For Lebesgue densities $\mu,\nu$ on $\R^d$ with $\nu=e^{-H}\mu$ for some $H\in\cC^1(\R^d)$ and $p\in[1,\infty)$, the $L^p$ relative Fisher information is $I_p(\nu\parallel\mu):=\EE{\nu}{\|\nabla\log\nu-\nabla\log\mu\|^p}$.
\begin{proposition}[Theorem~A.1 of \citet{KhuMaaPed25LInf}]
\label{prop:tii}
If $\mu$ is $\eta$-log-concave for some $\eta>0$, then
\begin{equation*}
\W_p^p(\mu,\nu)\le \frac{1}{\eta^p}\,I_p(\nu\parallel\mu)
\end{equation*}
holds for all densities $\nu=e^{-H}\mu$ with $H\in\cC^1(\R^d)$.
\end{proposition}

\section{Additional Robustness Results}\label{app-additional-robustness}
\begingroup
We extend the stability analysis in \Cref{sect-robustness} to global and weighted contamination. We retain the notation $\tilde\p_n$ and $\tilde\q_n$ for the clean empirical distribution and posterior, and the regularity and curvature conditions in \Cref{ass:stability-regularity,assum:scx}.

\subsection{Global Contamination}\label{sect:global-contam}

\begin{model}[Global Contamination]\label{model:global-contam}
Let $\epsilon\in (0,1/2)$, and let $S$ be a multiset of $n$ points in $\R^{\kappa}$. Consider all multisets in $\R^{\kappa}$ that differ from $S$ in at most an $\epsilon$-fraction of points:
\begin{equation*}
\cO(S,\epsilon)
:=
\left\{
S' \subset \R^{\kappa} :
|S'|= n
\;\text{and}\;
|S'\cap S| \ge (1 - \epsilon)n
\right\}.
\end{equation*}
The adversary may return any set $T \in \cO(S,\epsilon)$ as $\bx_n$.
\end{model}

The global contamination model (\Cref{model:global-contam}) is a sample-replacement analogue of the classical Huber contamination model \citep{huber1964robust}. Intuitively, \Cref{model:global-contam} describes an adversary who inspects the clean samples and replaces up to an $\epsilon$-fraction of its points with arbitrary values. 

To tackle the global contamination (\Cref{model:global-contam}), we take $\diverge$ to be the TV distance.

{
The sensitivity of the posterior depends on how the score varies across observations. We first retain a familiar sufficient condition.
\begin{assumption}[Bounded gradient]
\label{ass:bounded-score}
For every $\theta\in\Theta$, $\sup_{x\in\cX}\|\nabla_\theta\ell(x,\theta)\|\le B_\theta<\infty$.
\end{assumption}
For the stability bounds, it suffices to control score differences.
\begin{assumption}[Bounded score oscillation]
\label{ass:score-oscillation}
There is a measurable function $\theta\mapsto S_\theta<\infty$ such that
\begin{equation*}
\sup_{x,x'\in\cX}
\|\nabla_\theta\ell(x,\theta)-\nabla_\theta\ell(x',\theta)\|
\le S_\theta,
\qquad \theta\in\Theta.
\end{equation*}
\end{assumption}
\Cref{ass:bounded-score} implies \Cref{ass:score-oscillation} with $S_\theta=2B_\theta$. A common prior or penalty contributes the same score at every $x$ and cancels from this difference. For example, quadratic losses on a bounded data domain have uniformly bounded score oscillation even though their scores grow with $\|\theta\|$. Logistic losses with bounded covariates also have bounded score oscillation; a common quadratic penalty can supply the required curvature.

\begin{theorem}
\label{thm:finite-sample-global}
Let $\diverge$ be the TV distance, and suppose \Cref{model:global-contam} holds with contamination proportion $\epsilon$. Under \Cref{ass:stability-regularity,assum:scx,ass:score-oscillation}, for any radius $\delta_n\ge0$ and every $r\in[1,\infty)$ such that $\EE{\tilde\q_n}{S_\theta^r}<\infty$,
\begin{equation*}
\W_r(\tilde\q_n,\q^\star_{\delta_n,n})
\le \frac{\left(\EE{\tilde\q_n}{S_\theta^r}\right)^{1/r}}{\alpha}
\min\{1,\delta_n+\epsilon\}.
\end{equation*}
If $S_\theta\le S$ for every $\theta$, the bound
\begin{equation*}
\W_\infty(\tilde\q_n,\q^\star_{\delta_n,n})
\le \frac{S}{\alpha}\min\{1,\delta_n+\epsilon\}
\end{equation*}
holds. In particular, $\delta_n\ge\epsilon$ and $S_\theta\le2B_\theta$ recover the bound $4\alpha^{-1}(\EE{\tilde\q_n}{B_\theta^r})^{1/r}\delta_n$.
\end{theorem}
The curvature $\alpha$ controls the response of the posterior to a score perturbation, and $S_\theta$ measures the largest score change caused by replacing an observation. The bound separates the ambiguity radius from the contamination level and remains valid when the chosen radius is smaller than the contamination level. Total variation measures the fraction of mass moved, so the displacement of a replacement point enters only through its effect on the score.
}

\subsection{Weighted Contamination}\label{sect:weighted-contam}

\begin{model}[Weighted Contamination]
\label{model:weighted-contam}
Let $\epsilon\ge 0$, and let $\tilde \p_n=n^{-1}\sum_{i=1}^n\delta_{\tilde x_i}$ be the empirical distribution of samples $\tilde \bx_n=(\tilde x_1,\ldots,\tilde x_n)$. The adversary returns a weighted empirical distribution $\hat \p_n=\sum_{i=1}^n  \hat w_i\delta_{\tilde x_i}$ for some $ \hat \bw=( \hat w_1,\ldots, \hat w_n)\in\Delta_n$ such that $n^{-1}\sum_{i=1}^n f(n\hat w_i)\le \epsilon$, where $f:[0,\infty)\to \R\cup\{+\infty\}$ is a proper lower semicontinuous convex function satisfying $f(1)=0$.
\end{model}
The weighted contamination model captures perturbations that alter the relative importance of observations without introducing new support points. For example, some subpopulations may be systematically overrepresented or underrepresented, or certain observations may carry different reliability weights. A related population-level model of distributional uncertainty randomly reweights a partition of the population \citep{JeongRothenhausler2025}. The $f$-divergence radius controls the extent to which the contaminated weights $\hat\bw$ deviate from the uniform weights associated with the clean empirical distribution.

Ambiguity sets based on $f$-divergences are designed to handle contamination that preserves the support of the empirical distribution while changing the relative weights assigned to the observed samples. In this setting, the adversary cannot introduce new support points. It can only upweight or downweight the observations, subject to an $f$-divergence budget. This model is natural when the observed sample overrepresents or underrepresents certain subpopulations, as studied by \citet{DuchiNamkoong2021DROTheory}.

To handle weighted contamination, we take $\diverge(\p, \hat \p_n)$ to be the $f$-divergence $D_f(\p\|\hat \p_n)$ between the adversarial data distribution $\p$ and the empirical distribution $\hat \p_n$. Throughout this subsection, we use the convention that $D_f(\p\|\hat \p_n)=+\infty$ whenever $\p$ is not absolutely continuous with respect to $\hat \p_n$. Thus, every feasible adversarial distribution is supported on the observed samples and differs from $\hat \p_n$ only through its sampling weights.

{The finite-dimensional characterization in \Cref{prop:f-minimax} expresses the $f$-DR posterior as a generalized posterior formed from an adversarially reweighted empirical criterion. The optimal weights maximize the negative log normalizing constant.}

The theory does not apply to all $f$-divergences. To make the class concrete, we impose a Pinsker-type condition on the $f$-divergence.
\begin{assumption}[$f$-Pinsker condition]
\label{ass:f-pinsker}
There exists a constant $\kappa_f>0$ such that, for every pair of probability measures $\mu$ and $\nu$ with $\mu\ll \nu$,
\begin{equation*}
\TV(\mu,\nu)
\le
\kappa_f
\sqrt{D_f(\mu\|\nu)}.
\end{equation*}
\end{assumption}

For KL divergence, Pinsker's inequality gives $\kappa_f=1/\sqrt{2}$. More generally, a sufficient condition is
\begin{equation*}
\bar f(t):=f(t)-s(t-1)\ge c\,\frac{(t-1)^2}{1+t},
\qquad t\ge0,
\end{equation*}
for some $s\in\partial f(1)$ and $c>0$. Writing $t=\dd\mu/\dd\nu$, Cauchy--Schwarz gives
\begin{equation*}
\TV(\mu,\nu)^2\le\frac12\int\frac{(t-1)^2}{1+t}\,\dd\nu
\le\frac{D_f(\mu\|\nu)}{2c},
\end{equation*}
so $\kappa_f=(2c)^{-1/2}$.

\begin{theorem}
\label{thm:finite-sample-weighted}
Let $\diverge=D_f$ and suppose $D_f(\hat\p_n\|\tilde\p_n)\le\epsilon$. Under \Cref{ass:stability-regularity,assum:scx,ass:score-oscillation,ass:f-pinsker}, for any radius $\delta_n\ge0$ and every $r\in[1,\infty)$ such that $\EE{\tilde\q_n}{S_\theta^r}<\infty$,
\begin{equation*}
\W_r(\tilde\q_n,\q^\star_{\delta_n,n})
\le \frac{\left(\EE{\tilde\q_n}{S_\theta^r}\right)^{1/r}}{\alpha}
\min\left\{1,\kappa_f(\sqrt{\delta_n}+\sqrt\epsilon)\right\}.
\end{equation*}
If $S_\theta\le S$ for every $\theta$, then
\begin{equation*}
\W_\infty(\tilde\q_n,\q^\star_{\delta_n,n})
\le \frac{S}{\alpha}
\min\left\{1,\kappa_f(\sqrt{\delta_n}+\sqrt\epsilon)\right\}.
\end{equation*}
For $\delta_n\ge\epsilon$ and $S_\theta\le2B_\theta$, we obtain the bound $4\kappa_f\alpha^{-1}(\EE{\tilde\q_n}{B_\theta^r})^{1/r}\sqrt{\delta_n}$ for $\W_r(\tilde\q_n,\q^\star_{\delta_n,n})$.
\end{theorem}
The argument uses a triangle inequality for TV after applying the $f$-Pinsker bound to each discrepancy. 

The proofs of the robustness guarantees in this section, together with the supporting regularizer bounds and \Cref{prop:f-minimax}, are deferred to \Cref{sect-proof-robustness}.

\endgroup

\section{Proofs of Theoretical Results}\label{app-proofs}
This appendix collects the proofs of the results in \Cref{sect-theory}.

\subsection{Proof of Asymptotic Results} \label{sec-proof1}

In this section, we define the following notation:
\begin{align*}
f_{\delta, n}(\theta) := \EE{\p_{\delta, n}^\star}{\ell(x, \theta)}, \quad
f_n(\theta) := \EE{\hat \p_n}{\ell(x, \theta)}, \quad
f(\theta) := \EE{\p_0}{\ell(x, \theta)}.
\end{align*}

\begin{lemma}\label{lemma:ptwise-cvg}
Let $\diverge$ be a metric. Under \Cref{assum:radius}, $f_{\delta_n,n}(\theta)\xrightarrow{\p_0}f(\theta)$ for every fixed $\theta\in\Theta$.
\end{lemma}
\begin{proof}
For fixed $\theta$, condition~(ii) of \Cref{assum:radius} gives
\begin{equation*}
a_n(\theta):=\sup_{\p:\diverge(\p,\p_0)\le2\delta_n}
\left|\EE{\p}{\ell(x,\theta)}-f(\theta)\right|\longrightarrow0.
\end{equation*}
Otherwise, a violating subsequence of distributions, completed by $\p_0$ at the remaining indices, would contradict condition~(ii). On $A_n=\{\diverge(\hat\p_n,\p_0)\le\delta_n\}$, feasibility and the triangle inequality imply
\begin{equation*}
\diverge(\p^\star_{\delta_n,n},\p_0)\le2\delta_n,
\qquad |f_{\delta_n,n}(\theta)-f(\theta)|\le a_n(\theta).
\end{equation*}
The conclusion follows from $\P_0(A_n)\to1$.
\end{proof}
\begingroup
\begin{proof}[Proof of \Cref{thm:const}]
Set $g_n=f_{\delta_n,n}$. Convexity and \Cref{lemma:ptwise-cvg} give
\begin{equation*}
\sup_{\theta\in K}|g_n(\theta)-f(\theta)|\xrightarrow{\p_0}0
\qquad(K\subset\Theta\text{ compact}).
\end{equation*}
Indeed, every subsequence has a further subsequence converging almost surely on a countable dense subset. For finite convex functions on an open convex domain, this implies uniform convergence on compact subsets.

Fix $\epsilon>0$ and choose $0<r<\epsilon$ with $\overline B_r(\theta_0)\subset\Theta$. Continuity and uniqueness of the minimizer give
\begin{equation*}
\min_{\|\theta-\theta_0\|=r}\{f(\theta)-f(\theta_0)\}>0.
\end{equation*}
Choose $a>0$ below this minimum and $0<s<r$ with
$\sup_{B_s(\theta_0)}\{f-f(\theta_0)\}<a/8$. Uniform convergence implies that the event
\begin{equation*}
A_n=\left\{\inf_{\|\theta-\theta_0\|=r}[g_n(\theta)-g_n(\theta_0)]\ge a,
\quad \sup_{B_s(\theta_0)}[g_n-g_n(\theta_0)]\le a/4\right\}
\end{equation*}
has probability tending to one. On $A_n$, convexity along rays from $\theta_0$ gives
\begin{equation*}
g_n(\theta)-g_n(\theta_0)\ge (a/r)\|\theta-\theta_0\|
\qquad(\theta\in\Theta\setminus B_r(\theta_0)).
\end{equation*}
Consequently,
\begin{equation*}
\begin{aligned}
\int_{\Theta\setminus B_r(\theta_0)}e^{-n[g_n(\theta)-g_n(\theta_0)]}\,\dd\theta
&\le C_r e^{-na/2},\\
\int_\Theta e^{-n[g_n(\theta)-g_n(\theta_0)]}\,\dd\theta
&\ge |B_s|e^{-na/4},
\end{aligned}
\end{equation*}
where $C_r=\int_{\R^d}e^{-a\|z\|/(2r)}\,\dd z<\infty$. The linear tail bound also proves integrability. Taking the ratio gives
\begin{equation*}
\q^\star_{\delta_n,n}\bigl(\Theta\setminus B_\epsilon(\theta_0)\bigr)
\le \frac{C_r}{|B_s|}e^{-na/4}
\qquad\text{on }A_n,
\end{equation*}
which proves consistency.
\end{proof}

\endgroup

\begin{proof}[Proof of \Cref{prop:f-consistency}]
Write $M_\theta=\sup_x|\ell(x,\theta)|<\infty$. Feasibility, the $f$-Pinsker bound, and the strong law give
\begin{equation*}
\begin{aligned}
|f_{\delta_n,n}(\theta)-f(\theta)|
&\le 2M_\theta\,\TV(\p^\star_{\delta_n,n},\hat\p_n)
  +|f_n(\theta)-f(\theta)|\\
&\le 2M_\theta\kappa_f\sqrt{\delta_n}
  +|f_n(\theta)-f(\theta)|\longrightarrow0
\qquad\text{almost surely}.
\end{aligned}
\end{equation*}
Apply this convergence on a countable dense subset of $\Theta$. Convexity then gives almost sure uniform convergence on compact subsets. The tail argument in the proof of \Cref{thm:const} proves posterior consistency.
\end{proof}

\begingroup
\begin{proof}[Proof of \Cref{thm:bvm1}]
Set $g_n=f_{\delta_n,n}$ and $B_n=\{\diverge(\hat\p_n,\p_0)\le\delta_n\}$. As in the consistency proof,
\begin{equation*}
\P_0(B_n)\to1,
\qquad \sup_K|g_n-f|\xrightarrow{\p_0}0
\quad(K\subset\Theta\text{ compact}).
\end{equation*}
On $B_n$, $\diverge(\p^\star_{\delta_n,n},\p_0)\le2\delta_n$, so the derivative assumptions apply. For compact sets $K\subset\operatorname{int}K'\subset K'\subset E$, centered second differences and polarization give, for small $h>0$,
\begin{equation*}
\sup_K\|\nabla^2g_n-\nabla^2f\|
\le C_1h+C_2h^{-2}\sup_{K'}|g_n-f|
\qquad\text{on }B_n.
\end{equation*}
Taking $n\to\infty$ and then $h\to0$ yields local uniform Hessian convergence in probability.

Choose $r,c>0$ such that $\overline B_{2r}(\theta_0)\subset E$ and
$\inf_{B_{2r}(\theta_0)}\lambda_{\min}(\nabla^2f)\ge2c$. The event
\begin{equation*}
D_n=B_n\cap
\left\{\inf_{\|\theta-\theta_0\|=r}[g_n(\theta)-g_n(\theta_0)]>0\right\}
\cap\left\{\inf_{B_{2r}(\theta_0)}\lambda_{\min}(\nabla^2g_n)\ge c\right\}
\end{equation*}
satisfies $\P_0(D_n)\to1$. On $D_n$, minimizing $g_n$ over $\overline B_r(\theta_0)$ gives an interior minimizer $\theta_n$. Global convexity and local positive curvature make it the unique global minimizer. Set $\theta_n=\theta_0$ and $H_n=H_0$ on $D_n^c$, and set $H_n=\nabla^2g_n(\theta_n)$ on $D_n$. Repeating the sphere argument for arbitrarily small radii gives
\begin{equation*}
\theta_n\xrightarrow{\p_0}\theta_0,
\qquad H_n\xrightarrow{\p_0}H_0.
\end{equation*}

On $D_n$, Taylor's theorem shows
\begin{equation*}
n[g_n(\theta_n+h/\sqrt n)-g_n(\theta_n)]
=\tfrac12h^\top H_nh+R_n(h),
\qquad |R_n(h)|\le\frac{C\|h\|^3}{6\sqrt n}
\quad(\|h\|\le r\sqrt n).
\end{equation*}
Define $k_n(h)$ as the exponential of the negative expression on the left when $\theta_n+h/\sqrt n\in\Theta$, and as zero otherwise. Local curvature and convexity along rays imply
\begin{equation*}
g_n(\theta_n+u)-g_n(\theta_n)
\ge\frac c2\min\{\|u\|^2,r\|u\|\},
\qquad \theta_n+u\in\Theta.
\end{equation*}
Thus, on $D_n$ and for $n\ge1$,
\begin{equation*}
0\le k_n(h)\le
\exp\!\left[-\frac c2\min\{\|h\|^2,r\|h\|\}\right],
\end{equation*}
an integrable envelope on $\R^d$. Taylor's expansion and dominated convergence along almost surely convergent subsequences give
\begin{equation*}
\int_{\R^d}\left|k_n(h)-e^{-h^\top H_0h/2}\right|\,\dd h
\xrightarrow{\p_0}0,
\qquad
\int k_n(h)\,\dd h\xrightarrow{\p_0}(2\pi)^{d/2}|H_0|^{-1/2}.
\end{equation*}
Normalizing proves the total variation limit.
\end{proof}

\endgroup

\begingroup
\begin{proof}[Proof of \Cref{thm:robust-bvm}]
Write $g_n=f_{\delta,n}$. The finite $\alpha$-strongly convex risks have unique minimizers, and pointwise convergence gives local uniform convergence in probability. Convexity also gives convergence of the gradients at points where $f_\delta$ is differentiable. Hence
\begin{equation*}
\alpha\|\theta_n-\theta_\delta\|
\le\|\nabla g_n(\theta_\delta)\|
\xrightarrow{\p_{\mathrm{c}}}\|\nabla f_\delta(\theta_\delta)\|=0.
\end{equation*}
The centered-difference argument in the preceding proof, using the continuity of $\nabla^2f_\delta$ and the tight third-derivative bound, yields
\begin{equation*}
H_n:=\nabla^2g_n(\theta_n)\xrightarrow{\p_{\mathrm{c}}}H_\delta.
\end{equation*}
For fixed $h$, Taylor's theorem and strong convexity give
\begin{equation*}
\begin{aligned}
n[g_n(\theta_n+h/\sqrt n)-g_n(\theta_n)]
&=\tfrac12h^\top H_nh+o_{\p_{\mathrm{c}}}(1),\\
\exp\{-n[g_n(\theta_n+h/\sqrt n)-g_n(\theta_n)]\}
&\le e^{-\alpha\|h\|^2/2}.
\end{aligned}
\end{equation*}
Dominated convergence and normalization prove the Gaussian limit.

For the displacement, let $s_\delta=\EE{\p^\star_\delta}{\nabla_\theta\ell(X,\theta_0)}$. The score is integrable by its Lipschitz property and the finite first moment of $\p^\star_\delta$. Convexity gives $s_\delta\in\partial f_\delta(\theta_0)$. Since $0\in\partial f_\delta(\theta_\delta)$ and $\EE{\p_0}{\nabla_\theta\ell(X,\theta_0)}=0$, strong monotonicity and a transport coupling yield
\begin{equation*}
\alpha\|\theta_\delta-\theta_0\|
\le\|s_\delta\|
\le L\W_1(\p^\star_\delta,\p_0)
\le L\W_p(\p^\star_\delta,\p_0)
\le L(\delta+\epsilon).
\end{equation*}
\end{proof}

\begin{proof}[Proof of \Cref{cor:robust-normal-location}]
For $m=\EE{\p}{X}$, completing the square gives
\begin{equation*}
\EE{\p}{\ell(X,\theta)}
=\tfrac12(\theta-m)^\top\Sigma^{-1}(\theta-m)+c_\p,
\end{equation*}
so $\q^\star_{\delta,n}=\cN(m_n,\Sigma/n)$. Jensen's inequality under transport couplings gives
\begin{equation*}
\|m_n-\bar x_n\|\le\delta,
\qquad
\|\EE{\p_{\mathrm{c}}}{X}-\theta_0\|\le\epsilon.
\end{equation*}
The triangle inequality proves the displacement bound, and the strong law gives $\bar x_n\to\EE{\p_{\mathrm{c}}}{X}$ almost surely.

For $p=2$, write $b=m_n-\bar x_n$ and choose a coupling $(X,Y)$ of $\p^\star_{\delta,n}$ and $\hat\p_n$ with $\mathbb E\|X-Y\|^2\le\delta^2$. Since $\mathbb E(X-Y)=b$,
\begin{equation*}
\mathbb E\|X-2b-Y\|^2=\mathbb E\|X-Y\|^2,
\end{equation*}
so the law of $X-2b$ remains feasible. For an independent $\theta\sim\q^\star_{\delta,n}$, adversarial optimality implies
\begin{equation*}
0\ge\mathbb E[\ell(X-2b,\theta)-\ell(X,\theta)]
=2b^\top\Sigma^{-1}b\ge0.
\end{equation*}
Thus $b=0$ and $m_n=\bar x_n$.

For \eqref{eq:gaussian-exact-stability}, translation couples the two Gaussian posteriors at the distance between their means. Jensen's inequality gives the matching lower bound for every transport order. Applying the preceding mean bounds to the clean and adversarial data laws gives the local-contamination bound.
\end{proof}
\endgroup

\subsection{Proof of Robustness Results}\label{sect-proof-robustness}
{
We first bound how changes in the data law affect the posterior score, then apply the bound to each contamination model. 

\subsubsection{A Posterior Perturbation Bound}
\begin{lemma}[Posterior score comparison]
\label{lem:posterior-score}
\label{lem:TV-posterior-bound}
\label{lem:Wp-posterior-bound}
\label{lem:Wp-clean-DR}
\label{lem:f-posterior-bound}
Let $\mu,\nu$ be data distributions such that $F_\xi(\theta):=\EE{\xi(x)}{\ell(x,\theta)}$, $\xi\in\{\mu,\nu\}$, is finite, continuously differentiable, and $\alpha$-strongly convex on $\R^d$, with $\nabla F_\xi=\EE{\xi}{\nabla_\theta\ell}$. Define $\q_\xi\propto e^{-nF_\xi}$ and
\begin{equation*}
D_{\mu,\nu}(\theta):=
\left\|\EE{\mu}{\nabla_\theta\ell(x,\theta)}-
\EE{\nu}{\nabla_\theta\ell(x,\theta)}\right\|.
\end{equation*}
Then, for every $r\in[1,\infty)$,
\begin{equation}\label{eq:posterior-score-bound}
\W_r(\q_\mu,\q_\nu)
\le \frac{1}{\alpha}
\min\left\{
\left(\EE{\q_\mu}{D_{\mu,\nu}^r}\right)^{1/r},
\left(\EE{\q_\nu}{D_{\mu,\nu}^r}\right)^{1/r}
\right\}.
\end{equation}
If $\sup_\theta D_{\mu,\nu}(\theta)\le K<\infty$, then
\begin{equation}\label{eq:posterior-score-infty}
\W_\infty(\q_\mu,\q_\nu)\le K/\alpha.
\end{equation}
\end{lemma}
\begin{proof}
Strong convexity supplies a quadratic lower bound for each $F_\xi$, so the partition functions are positive and finite and both Gibbs laws have moments of every order. Their potentials are $n\alpha$-strongly convex. Taking $\mu$ in \Cref{prop:tii} to be the posterior $\q_\mu$ and $\nu$ there to be $\q_\nu$, we have
\begin{equation*}
\nabla\log\q_\nu-\nabla\log\q_\mu
=n(\nabla F_\mu-\nabla F_\nu).
\end{equation*}
Hence \Cref{prop:tii} yields
\begin{equation*}
\W_r(\q_\mu,\q_\nu)
\le\frac{n}{n\alpha}
\left(\EE{\q_\nu}{D_{\mu,\nu}^r}\right)^{1/r}.
\end{equation*}
Interchanging the two posteriors gives \eqref{eq:posterior-score-bound}. If $D_{\mu,\nu}\le K$, the log-density ratio is $nK$-Lipschitz. The $\W_\infty$ transport-information inequality of \citet[Proposition~1.1]{KhuMaaPed25LInf} gives \eqref{eq:posterior-score-infty}.
\end{proof}

\begin{definition}[Score regularizers]
\label{def:TV-regularizer}
\label{defn:Wasserstein regularizer}
For a discrepancy $\mathsf D$ and a data law $\nu$ whose expected score is finite and continuous in $\theta$, define the nonnegative score regularizer
\begin{equation*}
\mathfrak R_{\nu,\mathsf D}(\delta;\theta)
:=\sup_{\mu:\mathsf D(\mu,\nu)\le\delta}
D_{\mu,\nu}(\theta).
\end{equation*}
The supremum ranges over data laws $\mu$ with the same expected-score regularity. As a supremum of continuous functions, the regularizer is measurable. For $\mathsf D=D_f$, the constraint has the direction $D_f(\mu\|\nu)\le\delta$ and uses the absolute-continuity convention of \Cref{sect:weighted-contam}.
\end{definition}
For $\mu,\nu$ satisfying the hypotheses of \Cref{lem:posterior-score} and $\mathsf D(\mu,\nu)\le\delta$,
\begin{equation*}
\W_r(\q_\mu,\q_\nu)\le\frac1\alpha\left(\EE{\q_\nu}{\mathfrak R_{\nu,\mathsf D}(\delta;\theta)^r}\right)^{1/r}.
\end{equation*}
The same comparison applies to every data discrepancy considered here.

\begin{lemma}[Bounds for the score regularizers]
\label{lem:TV-reg-bound}
\label{lem:Wreg-bound}
\label{lem:f-reg-bound}
Under \Cref{ass:score-oscillation},
\begin{equation*}
D_{\mu,\nu}(\theta)\le S_\theta\TV(\mu,\nu),
\qquad
\mathfrak R_{\nu,\TV}(\delta;\theta)
\le S_\theta\min\{1,\delta\}.
\end{equation*}
Under \Cref{ass:lipschitz-score}, for $\mu,\nu\in\cP_p(\cX)$ and $p\ge1$,
\begin{equation*}
D_{\mu,\nu}(\theta)\le L_\theta\W_1(\mu,\nu)
\le L_\theta\W_p(\mu,\nu),
\qquad
\mathfrak R_{\nu,\W_p}(\delta;\theta)\le L_\theta\delta.
\end{equation*}
Under \Cref{ass:score-oscillation,ass:f-pinsker},
\begin{equation*}
\mathfrak R_{\nu,D_f}(\delta;\theta)
\le S_\theta\min\{1,\kappa_f\sqrt\delta\}.
\end{equation*}
\end{lemma}
\begin{proof}
Write $g_\theta(x)=\nabla_\theta\ell(x,\theta)$. If $t:=\TV(\mu,\nu)>0$, the positive and negative parts of $\mu-\nu$ each have mass $t$. Normalize them to probability laws $a$ and $b$. Then
\begin{equation*}
\left\|\int g_\theta\,\dd(\mu-\nu)\right\|
=t\left\|\int\bigl(g_\theta(x)-g_\theta(y)\bigr)\,\dd a(x)\,\dd b(y)\right\|
\le tS_\theta.
\end{equation*}
For $t=0$ the difference vanishes, and $t\le1$ gives the TV regularizer bound. For any coupling $\gamma\in\Pi(\mu,\nu)$, Lipschitz continuity gives
\begin{equation*}
D_{\mu,\nu}(\theta)
\le\int\|g_\theta(x)-g_\theta(y)\|\,\dd\gamma(x,y)
\le L_\theta\int\|x-y\|\,\dd\gamma(x,y).
\end{equation*}
Taking the infimum over couplings and using $\W_1\le\W_p$ proves the Wasserstein bounds. The $f$-divergence bound follows from the TV bound and \Cref{ass:f-pinsker}.
\end{proof}

\subsubsection{Proofs of the Stability Theorems}
\begin{proof}[Proof of \Cref{thm:finite-sample-global}]
Match the common observations in the clean and contaminated multisets. At most $\epsilon n$ observations remain unmatched, so for every measurable $A$,
\begin{equation*}
|\hat\p_n(A)-\tilde\p_n(A)|\le\epsilon.
\end{equation*}
Since  $\p^\star_{\delta_n,n}$ is feasible, by triangle inequality, we have
\begin{equation*}
\TV(\p^\star_{\delta_n,n},\tilde\p_n)
\le\min\{1,\delta_n+\epsilon\}.
\end{equation*}
The saddle-point property identifies $\q^\star_{\delta_n,n}$ as the generalized posterior associated with $\p^\star_{\delta_n,n}$. Apply \Cref{lem:TV-reg-bound} followed by \Cref{lem:posterior-score}, with $\mu=\p^\star_{\delta_n,n}$ and $\nu=\tilde\p_n$. This gives the finite-$r$ inequality, and \eqref{eq:posterior-score-infty} gives the uniform bound. Finally, $\delta_n+\epsilon\le2\delta_n$ when $\delta_n\ge\epsilon$, and $S_\theta\le2B_\theta$ gives the stated result.
\end{proof}

\begin{proof}[Proof of \Cref{thm:finite-sample-local}]
The empirical coupling $n^{-1}\sum_{i=1}^n\delta_{(x_i,\tilde x_i)}$ gives
\begin{equation*}
\W_p(\hat\p_n,\tilde\p_n)^p
\le\frac1n\sum_{i=1}^n\|x_i-\tilde x_i\|^p\le\rho.
\end{equation*}
Feasibility and the triangle inequality imply
\begin{equation*}
\W_p(\p^\star_{\delta_n,n},\tilde\p_n)
\le\delta_n+\rho^{1/p}.
\end{equation*}
By \Cref{lem:Wreg-bound}, the corresponding score difference is at most $L_\theta(\delta_n+\rho^{1/p})$. Applying \Cref{lem:posterior-score} gives both conclusions. The comparison acts on parameter-space order $r$, independently of the data-space order $p$.
\end{proof}

\begin{proof}[Proof of \Cref{thm:finite-sample-weighted}]
Feasibility gives $D_f(\p^\star_{\delta_n,n}\|\hat\p_n)\le\delta_n$. Apply \Cref{ass:f-pinsker} to this pair and to the assumed contamination discrepancy, then use the TV triangle inequality:
\begin{equation*}
\TV(\p^\star_{\delta_n,n},\tilde\p_n)
\le\min\left\{1,\kappa_f(\sqrt{\delta_n}+\sqrt\epsilon)\right\}.
\end{equation*}
\Cref{lem:TV-reg-bound} bounds the score difference by $S_\theta$ times this quantity, and \Cref{lem:posterior-score} proves the claims. The specialization follows from $\sqrt\epsilon\le\sqrt{\delta_n}$ and $S_\theta\le2B_\theta$.
\end{proof}

\subsubsection{Finite-dimensional Form of the Weighted Adversary}
Write $\hat\p_n=\sum_{j=1}^{n_{\mathrm{s}}}\hat w_j\delta_{z_j}$ with distinct observed values $z_j$ and positive weights $\hat w_j$. Here $n_{\mathrm{s}}\le n$ is the number of distinct observed values, allowing repeated observations.
\begin{proposition}
\label{prop:f-minimax}
Let $f:[0,\infty)\to\R\cup\{+\infty\}$ be proper, lower semicontinuous and convex, with $f(1)=0$, and use the absolute-continuity convention of \Cref{sect:weighted-contam}. Define
\begin{equation*}
\cW_{\delta_n}:=\left\{\bw\in\Delta_{n_{\mathrm{s}}}:
\sum_{j=1}^{n_{\mathrm{s}}}\hat w_jf(w_j/\hat w_j)\le\delta_n\right\},
\qquad
Z(\bw):=\int_\Theta
\exp\left(-n\sum_{j=1}^{n_{\mathrm{s}}} w_j\ell(z_j,\theta)\right)\dd\theta.
\end{equation*}
Suppose the standing finite saddle-point assumption holds. Assume also that for every $\bw\in\cW_{\delta_n}$, $0<Z(\bw)<\infty$, and the Gibbs density $\q_{\bw}:=Z(\bw)^{-1}\exp(-n\sum_jw_j\ell(z_j,\cdot))$ has finite second moment and satisfies $\EE{\q_{\bw}}{|\ell(z_j,\theta)|}<\infty$ for every $j$. Then
\begin{equation}\label{eq:f-reweighted-posterior}
\q^\star_{\delta_n,n}(\theta)
=\frac{1}{Z(\bw^\star)}
\exp\left(-n\sum_{j=1}^{n_{\mathrm{s}}} w_j^\star\ell(z_j,\theta)\right),
\end{equation}
where
\begin{equation}\label{eq:f-weight-opt}
\bw^\star\in\argmax_{\bw\in\cW_{\delta_n}}\{-\log Z(\bw)\}.
\end{equation}
The objective is concave and upper semicontinuous on the compact convex feasible set, so \eqref{eq:f-weight-opt} is an attained convex optimization problem. Conversely, every maximizer in \eqref{eq:f-weight-opt} gives the same DR posterior through \eqref{eq:f-reweighted-posterior}.
\end{proposition}
\begin{proof}
Absolute continuity restricts feasible data laws to $\sum_jw_j\delta_{z_j}$, and their $f$-divergence is exactly $\sum_j\hat w_j f(w_j/\hat w_j)$. The positivity of $\hat w_j$ makes this formula well defined even when $w_j=0$. Lower semicontinuity and convexity of $f$ make $\cW_{\delta_n}$ closed and convex; it is compact as a subset of the simplex and contains $\hat\bw$.

Write $\cL(\q,\bw):=n\EE{\q}{\sum_jw_j\ell(z_j,\theta)}+\H(\q)$. Gibbs' variational principle and the stated integrability give
\begin{equation*}
\inf_\q\cL(\q,\bw)=-\log Z(\bw)=:G(\bw),
\end{equation*}
with unique minimizer $\q_{\bw}$. If $(\q^\star,\bw^\star)$ is a saddle point, then $\q^\star=\q_{\bw^\star}$ and, for every feasible $\bw$,
\begin{equation*}
G(\bw)\le\cL(\q^\star,\bw)
\le\cL(\q^\star,\bw^\star)=G(\bw^\star).
\end{equation*}
This proves \eqref{eq:f-weight-opt}. Conversely, for any maximizing $\bw$, both inequalities become equalities, so $\q^\star$ minimizes $\cL(\cdot,\bw)$ and equals its unique Gibbs minimizer $\q_{\bw}$.

For $t\in(0,1)$, H\"older's inequality gives
\begin{equation*}
Z(t\bw+(1-t)\bv)\le Z(\bw)^tZ(\bv)^{1-t},
\end{equation*}
so $G=-\log Z$ is concave. Fatou's lemma makes $Z$ lower semicontinuous in $\bw$, and hence $G$ is upper semicontinuous. Compactness gives attainment. 
\end{proof}
}

\section{DRVB Computation}\label{app-drvb-computation}

\begingroup
\subsection{Convergence of WGDA}\label{sec-wgda-convergence}
The convergence result concerns the simultaneous mean-field flow \eqref{joint-flow}. Its key condition is concavity along transport of the adversarial particles. Although $\cU$ is always affine in the coupling and convex under mixtures in $\q$, these mixture properties alone do not imply convergence of a Wasserstein ascent--descent flow.

\begin{assumption}[Adversary curvature]\label{ass:adv-curvature}
The data domain $\cX$ is nonempty, compact and convex, $\Theta=\R^d$, and $\ell$ is twice continuously differentiable on a neighborhood of $\cX\times\R^d$. There are finite constants
\[
M=\sup_{x,\theta}\|\nabla_x^2\ell(x,\theta)\|,
\qquad L=\sup_{x,\theta}\|\nabla_{(x,\theta)}^2\ell(x,\theta)\|.
\]
\end{assumption}
For $u(x;y,\q)=n\EE{\q}{\ell(x,\theta)}-\lambda\|x-y\|^p$, \Cref{lem:adv-concave} gives global strong concavity when $p=2$ and $\lambda>nM/2$. Disintegrate $\pi(dx,dy)=\pi(dx\mid y)\hat\p_n(dy)$ and define the distance
\[
\mathsf D^2\big((\q,\pi),(\q',\pi')\big)
=\W_2^2(\q,\q')+\int\W_2^2\big(\pi(\cdot\mid y),\pi'(\cdot\mid y)\big)\,d\hat\p_n(y).
\]
The second term compares perturbation distributions conditional on each observed sample.

\begin{theorem}[Mean-field contraction]\label{thm:wgda-convergence}
Suppose \Cref{ass:adv-curvature,assum:scx} hold, $p=2$, and $\lambda>nM/2$. Set $\beta_{\mathrm{adv}}=2\lambda-nM$ and $\gamma=\min(n\alpha,\beta_{\mathrm{adv}})$. Then \eqref{alg-setp-reparam} has a unique saddle point $(\q_\lambda^\star,\pi_\lambda^\star)$, with
\[
\pi_\lambda^\star=\frac1n\sum_{i=1}^n\delta_{(x_i^\star,y_i)},
\qquad
\q_\lambda^\star(\theta)\propto\exp\left\{-\sum_{i=1}^n\ell(x_i^\star,\theta)\right\}.
\]
For a mean-field solution of \eqref{joint-flow} initialized with $\q_0\in\cP_{2,ac}(\R^d)$ and $\pi_{0,y}=\hat\p_n$,
\[
\mathsf D^2\big((\q_t,\pi_t),(\q_\lambda^\star,\pi_\lambda^\star)\big)
\le e^{-2\gamma t}
\mathsf D^2\big((\q_0,\pi_0),(\q_\lambda^\star,\pi_\lambda^\star)\big),\qquad t\ge0.
\]
\end{theorem}
The proof in \Cref{app-wgda-convergence} uses cancellation of the mixed Hessian terms and applies to simultaneous updates in continuous time. For the rescaled dynamics in \Cref{alg-WGDA}, elapsed time is $t_k=\sum_{j<k}\eta_j/\lambda$. Discretization and finite-particle errors require separate bounds. Related Wasserstein ascent--descent methods use different dynamics \citep{Trillos2023DRO}, while \citet{Cai2025MinMaxLangevin} analyze a game with entropy regularization for both players.

\paragraph{An extension for $p>2$.}
For $p>2$, the Hessian of $\|x-y\|^p$ vanishes at $x=y$, so $\lambda>nM/2$ alone does not guarantee global strong concavity. The exterior bound in \Cref{lem:adv-concave} applies on convex subsets sufficiently far from the observed sample $y$. A global guarantee follows with the modified cost
\[
c_{p,a}(x,y)=\|x-y\|^p+\frac a2\|x-y\|^2,\qquad a>0.
\]
Replacing $\cC_p^p(\pi)$ by $\int c_{p,a}\,d\pi$ yields the same theorem with $\beta_{\mathrm{adv}}=\lambda a-nM>0$, for every $p\ge2$. This defines a modified ambiguity penalty, and adds $-\lambda a(x-y)$ to the ascent velocity.
\endgroup

\subsection{Amortized DRVB Algorithms}\label{app-amortized-DRVB}
Let the discrepancy $\diverge$ be the $p$-Wasserstein distance. The penalized amortized DRVB problem in \Cref{amortized-DRVB} is
\begin{equation*}
{\begin{aligned}
&(f_\lambda^\star,\q_\lambda^\star,\pi_\lambda^\star)\in
\arg\min_{\substack{f\in\cE\\\q\in\cP_{2,ac}(\Theta)}}
\max_{\substack{\pi\in\cP_p(\cX\times\cX)\\\pi_y=\hat\p_n}}\\
&\hspace{1em}\left\{n\EE{\q(\theta)}{\EE{\pi_x(x)}{\Psi(x,\theta,f)}}+\H(\q)-\lambda\cC_p^p(\pi)\right\}.
\end{aligned}}
\end{equation*}
The algorithm uses WGDA to update the posterior and coupling. For a fixed pair $(\q,\pi)$, the encoder update solves
\begin{equation}
    \min_{f \in \cE}
    \left\{n\EE{\q(\theta)}{\EE{\pi_x(x)}{\Psi(x,\theta,f)}}\right\},
\end{equation}
where $\cE$ is a class of neural networks.

{For the adversary update, define the full derivative
\[
G_{x,k}(x)=\nabla_x\left\{\EE{\q_k(\theta)}{\EE{\q(z;f_k(x))}{\ell(x,z,\theta)}}+\H(\q(z;f_k(x)))\right\}.
\]
It includes derivatives through the encoder and its local entropy. It reduces to the expected partial score $\EE{\q_k(\theta)}{\EE{\q(z;f_k(x))}{s_x(x,z,\theta)}}$ when the local distribution is held fixed during the data perturbation step, or when an exact differentiable pointwise optimum over the local variational law permits an envelope argument. The following updates use a common physical step $\eta_k$ and projection on a constrained data domain.}
The full algorithm updates $\q(\theta)$, $\pi(x,y)$, and $f$ iteratively:
\begin{equation}
\begin{aligned}
\theta_{k + 1} &= \theta_k - \eta_{k} n
\EE{\pi_{k, x}(x)}{\EE{\q(z; f_k(x))}{s_\theta(x, z,\theta_k)}}
+ \sqrt{2 \eta_{k}} \xi, \quad \xi \sim \cN\left(0, I_d \right), \\
{x_{k+1}}&{=\operatorname{Proj}_{\cX}\left[x_k+\eta_knG_{x,k}(x_k)-\eta_k\lambda p\|x_k-x_0\|^{p-2}(x_k-x_0)\right],} \\
{f_{k+1}}&{\in\arg\min_{f\in\cE}
\left\{n\EE{\pi_{k+1,x}(x)}{\EE{\q(z;f(x))}{\EE{\q_{k+1}(\theta)}{\ell(x,z,\theta)}}+\H(\q(z;f(x)))}\right\}.}
\end{aligned}
\end{equation}

The complete procedure is given in \Cref{alg-amortized-WGDA}.

\begin{algorithm}[H]
\caption{Amortized Wasserstein Gradient Descent-Ascent (WGDA)}
\label{alg-amortized-WGDA}
\KwIn{Initial parameter particles $\{\theta_0^j\}_{j=1}^m$, initial data particles $\{x_0^i\}_{i=1}^n$, initial encoder network $f_0$, terminal iteration count $T$, step-size sequence $\{\eta_k\}_{k=0}^{T-1}$; {$K\ge1$ latent draws per sampled observation, data minibatch sizes $n_k$, and penalty $\lambda>0$}}
\For{$k = 0$ to $T - 1$}{
    Estimate the $\theta$-score via Monte Carlo:
    \begin{equation*}
        \EE{\pi_{k,x}(x)}{\EE{\q(z; f_k(x))}{s_\theta(x, z, \theta_k)}}
        \approx \frac{1}{n_k K} \sum_{i = 1}^{n_k} \sum_{s = 1}^K
        s_\theta\left(x^i, z_i^s, \theta_k\right),
    \end{equation*}
    where ${x^i \iid \frac{1}{n} \sum_{r=1}^n \delta_{x^r_k}}$
    and $z_i^s \iid \q(z; f_k(x^i))$.
    Update parameter particles $\theta$:
    \begin{equation*}
        \theta_{k+1}^j = \theta_k^j - \eta_k n
        \EE{\pi_{k, x}(x)}{\EE{\q(z; f_k(x))}{s_\theta\left(x, z, \theta^j_k \right)}}
        + \sqrt{2 \eta_k} \,\xi^j,
        \quad \xi^j \sim \cN(0, I_d).
    \end{equation*}

    {Estimate $G_{x,k}(x_k^i)$ by differentiating the Monte Carlo local variational objective through $f_k(x)$ and its sampling representation, including the entropy derivative; denote the estimate by $\widehat G_{x,k}(x_k^i)$. Update the data particles:}
    \begin{equation*}
    {x_{k+1}^i=\operatorname{Proj}_{\cX}\left[x_k^i+\eta_kn\widehat G_{x,k}(x_k^i)-\eta_k\lambda p\|x_k^i-x_0^i\|^{p-2}(x_k^i-x_0^i)\right].}
    \end{equation*}

    Update amortized encoder network $f$:
    \begin{equation*}
        f_{k+1} \in \arg \min_{f}
        \biggl\{
        \sum_{i=1}^n \EE{\q(z_i; f(x_{k+1}^i))}{
        \frac{1}{m} \sum_{j=1}^m \ell(x_{k+1}^i, z_i, \theta_{k+1}^j)
        }
        + \sum_{i=1}^n \H\bigl( \q(z_i; f(x_{k+1}^i)) \bigr)
        \biggr\}.
    \end{equation*}
}
\Return{posterior samples $\{\theta_T^j\}_{j=1}^m$, perturbed data $\{x_T^i\}_{i=1}^n$, trained encoder $f_T$}\;
\end{algorithm}

\begin{algorithm}[H]
\caption{First-Order Amortization Oracle}
\label{alg-amortization}
\KwIn{Initial network parameters $\phi^{\init}$, data $\{x^i\}_{i=1}^n$, global latents $\{\theta^j\}_{j=1}^m$}
\While{not converged}{
    {Update network parameters by a descent step, subtracting a positive step size times}
    \begin{equation*}
        \frac{1}{m} \sum_{i=1}^n \sum_{j=1}^m
        \nabla_{\phi} \EE{\q(z_i; f(x^i; \phi))}{\ell(x^i, z_i, \theta^j)}
        + \sum_{i=1}^n \nabla_{\phi} \H\bigl(\q(z_i; f(x^i; \phi))\bigr).
    \end{equation*}
}
\Return{optimized network parameters $\phi^\star$}\;
\end{algorithm}

Amortization induces an optimization problem over the potentially nonconvex encoder class $\cE$. The $\arg\min$ denotes the exact minimization, which can be approximated in practice using a gradient-based optimizer such as Adam \citep{KingmaBa2015}. The mean-field contraction theorem applies to WGDA without these encoder updates.

\subsection{Proofs for the Sampling Algorithm}\label{app-wgda-convergence}
\begin{proposition}\label{prop:reparam-equiv}
For $\lambda > 0$, the inner supremum in \eqref{alg-setup} agrees with that in \eqref{alg-setp-reparam} for every $\q$ for which the objectives are defined. Thus their minimizing sets agree. When optimizers exist, an optimal transport coupling lifts a maximizing $\p$ to a maximizing $\pi$, and the first marginal of a coupling $\pi$ that maximizes the lifted problem also maximizes the original problem.
\end{proposition}

\begin{proof}[Proof of \Cref{prop:reparam-equiv}]
For every fixed $\q$, partitioning couplings by their first marginal gives
\begin{equation*}
\begin{aligned}
\sup_{\pi:\,\pi_y=\hat\p_n}\cU(\q,\pi)
&=\sup_{\p\in\cP_p(\cX)}
  \sup_{\pi\in\Pi(\p,\hat\p_n)}\cU(\q,\pi)\\
&=\H(\q)+\sup_{\p\in\cP_p(\cX)}
\left\{
n\EE{\q}{\EE{\p}{\ell}}
-\lambda\inf_{\pi\in\Pi(\p,\hat\p_n)}
\int\|x-y\|^p\,d\pi
\right\}\\
&=\H(\q)+\sup_{\p\in\cP_p(\cX)}
\left\{
n\EE{\q}{\EE{\p}{\ell}}
-\lambda\W_p^p(\p,\hat\p_n)
\right\}.
\end{aligned}
\end{equation*}
Thus the objectives agree pointwise in $\q$, and their minimizing sets agree.

For any maximizing coupling $\pi^\star$ with finite objective, let
$\p^\star=\pi_x^\star$ and let $\bar\pi\in\Pi(\p^\star,\hat\p_n)$
be an optimal transport plan, which exists on the closed Euclidean domain
$\cX$. Since $\lambda>0$,
\begin{equation*}
0\ge
\cU(\q,\bar\pi)-\cU(\q,\pi^\star)
=\lambda\left[
\int\|x-y\|^p\,d\pi^\star
-\W_p^p(\p^\star,\hat\p_n)
\right]\ge0.
\end{equation*}
Hence $\pi^\star$ is optimal for its marginals, and $\p^\star$
maximizes the original objective. Conversely, any optimal transport
plan for a maximizing $\p^\star$ maximizes the coupling objective.
\end{proof}
\begingroup
\begin{lemma}\label{lem:adv-concave}
Under \Cref{ass:adv-curvature}, let $\q\in\cP_2(\R^d)$. If $p=2$ and $\lambda>nM/2$, then $u(\cdot;y,\q)$ is $(2\lambda-nM)$-strongly concave on $\cX$. If $p>2$, then for $\|x-y\|\ge r>0$ its Hessian satisfies
\[
\nabla_x^2u(x;y,\q)\preceq-\bigl(\lambda p r^{p-2}-nM\bigr)I_\kappa.
\]
Consequently it is strongly concave with this positive modulus on any convex subset of $\cX\cap\{x:\|x-y\|\ge r\}$. For the modified cost $c_{p,a}$, it is globally $(\lambda a-nM)$-strongly concave when $\lambda a>nM$.
\end{lemma}
\begin{proof}[Proof of \Cref{lem:adv-concave}]
Writing $w=x-y$, bounded Hessians justify differentiation under the expectation, and
\[
\nabla_x^2u=n\EE{\q}{\nabla_x^2\ell}-\lambda\nabla_x^2\|w\|^p.
\]
For $p=2$ the cost Hessian is $2I_\kappa$. For $p>2$ and $w\ne0$,
\[
\nabla_x^2\|w\|^p=p\|w\|^{p-2}I_\kappa+p(p-2)\|w\|^{p-4}ww^\top
\succeq p\|w\|^{p-2}I_\kappa,
\]
and this Hessian extends continuously to zero at $w=0$. These inequalities prove the bounds. A Hessian bound implies the strong-concavity inequality by integration along segments contained in the stated convex domain. The exterior of a ball need not contain those segments, so the exterior Hessian bound alone gives no global concavity statement. Finally, the quadratic component of $c_{p,a}$ contributes $aI_\kappa$ everywhere.
\end{proof}

\begin{proof}[Proof of \Cref{thm:wgda-convergence}]
For $z=(z_1,\ldots,z_n)\in\cX^n$, define
\begin{equation*}
\pi^z=\frac1n\sum_i\delta_{(z_i,y_i)},\qquad
V_z(\theta)=\sum_i\ell(z_i,\theta),\qquad
q_z(\theta)=\frac{e^{-V_z(\theta)}}{Z_z},
\end{equation*}
and
\begin{equation*}
F(z)=-\log Z_z-\frac{\lambda}{n}\sum_i\|z_i-y_i\|^2
=\inf_\q\cU(\q,\pi^z).
\end{equation*}
Strong convexity, compactness of $\cX$, and the bounded joint Hessian give constants $c,C>0$, independent of $z$, such that
\begin{equation*}
V_z(\theta)\ge c\|\theta\|^2-C,
\qquad
\|\nabla_zV_z(\theta)\|\le C(1+\|\theta\|).
\end{equation*}
Thus $0<Z_z<\infty$, $q_z\in\cP_{2,ac}(\R^d)$, and differentiation under the integral is valid.

Each map $z\mapsto\cU(\q,\pi^z)$ is $\beta_{\mathrm{adv}}/n$-strongly concave. Its infimum $F$ has the same curvature and attains a unique maximum $z^\star$ on $\cX^n$. Set $q^\star=q_{z^\star}$ and $\pi^\star=\pi^{z^\star}$. Since
\begin{equation*}
n\nabla_{z_i}F(z^\star)
=n\EE{q^\star}{s_x(z_i^\star,\theta)}
-2\lambda(z_i^\star-y_i)
=b_{q^\star}(z_i^\star;y_i),
\end{equation*}
the first-order optimality condition gives
\begin{equation*}
\langle b_{q^\star}(z_i^\star;y_i),x-z_i^\star\rangle
\le0,\qquad x\in\cX.
\end{equation*}
Strong concavity makes $z_i^\star$ the unique maximizer of $u(\cdot;y_i,q^\star)$. Gibbs' variational identity then yields
\begin{equation*}
\cU(q^\star,\pi)\le\cU(q^\star,\pi^\star)
\le\cU(\q,\pi^\star).
\end{equation*}
Every saddle has deterministic conditional maximizers and maximizes $F$, proving uniqueness. Repeated observed values may be combined using their empirical masses.

For contraction, define
\begin{equation*}
A_i(\theta,x)=
\begin{pmatrix}
n\nabla_\theta\ell(x,\theta)\\
-n\nabla_x\ell(x,\theta)+2\lambda(x-y_i)
\end{pmatrix}.
\end{equation*}
The mixed Hessians cancel:
\begin{equation*}
\frac{\nabla A_i+(\nabla A_i)^\top}{2}
=
\begin{pmatrix}
n\nabla_\theta^2\ell&0\\
0&2\lambda I_\kappa-n\nabla_x^2\ell
\end{pmatrix}
\succeq
\begin{pmatrix}
n\alpha I_d&0\\
0&\beta_{\mathrm{adv}} I_\kappa
\end{pmatrix}.
\end{equation*}
Integrating along a line segment gives
\begin{equation*}
\langle a-a',A_i(a)-A_i(a')\rangle
\ge n\alpha\|\theta-\theta'\|^2+\beta_{\mathrm{adv}}\|x-x'\|^2,
\qquad a=(\theta,x),\quad a'=(\theta',x').
\end{equation*}

Couple $\theta_0\sim\q_0$ optimally with $\theta_0^\star\sim q^\star$ and use the same Brownian motion. The reference diffusion uses $\pi^\star$, so its law remains $q^\star$. Independently, let $X_{i,t}\sim\pi_t(\cdot\mid y_i)$ follow the projected adversary dynamics. Write
\begin{equation*}
\dot X_{i,t}
=b_{\q_t}(X_{i,t};y_i)-N_{i,t},
\qquad N_{i,t}\in N_\cX(X_{i,t}),
\end{equation*}
where $N_\cX(x)=\{v:\langle v,z-x\rangle\le0\text{ for all }z\in\cX\}$.
At equilibrium, $b_{q^\star}(z_i^\star;y_i)=N_i^\star\in N_\cX(z_i^\star)$.
Monotonicity of the normal cone implies
\begin{equation*}
\langle X_{i,t}-z_i^\star,N_{i,t}-N_i^\star\rangle\ge0.
\end{equation*}
For
\begin{equation*}
D_t=\mathbb E\|\theta_t-\theta_t^\star\|^2
+\frac1n\sum_i\mathbb E\|X_{i,t}-z_i^\star\|^2,
\end{equation*}
the Brownian increments cancel, and independence reproduces the mean-field expectations. Almost everywhere in time,
\begin{equation*}
\begin{aligned}
\frac{dD_t}{dt}
&\le-\frac2n\sum_i\mathbb E
\left\langle
\begin{pmatrix}\theta_t-\theta_t^\star\\X_{i,t}-z_i^\star\end{pmatrix},
A_i(\theta_t,X_{i,t})-A_i(\theta_t^\star,z_i^\star)
\right\rangle\\
&\le-2n\alpha\,\mathbb E\|\theta_t-\theta_t^\star\|^2
-\frac{2\beta_{\mathrm{adv}}}{n}\sum_i\mathbb E\|X_{i,t}-z_i^\star\|^2
\le-2\gamma D_t.
\end{aligned}
\end{equation*}
Gronwall's inequality gives $D_t\le e^{-2\gamma t}D_0$. The initial coupling is optimal, and transport to each conditional point mass has cost $\mathbb E\|X_{i,t}-z_i^\star\|^2$. Hence $\mathsf D_t^2\le D_t$ and $D_0=\mathsf D_0^2$, where $\mathsf D_t=\mathsf D((\q_t,\pi_t),(q^\star,\pi^\star))$, proving the claim.

For $c_{p,a}$, the lower-right Hessian block becomes
\begin{equation*}
\lambda\nabla_x^2c_{p,a}-n\nabla_x^2\ell
\succeq(\lambda a-nM)I_\kappa.
\end{equation*}
The same argument applies with $\beta_{\mathrm{adv}}=\lambda a-nM$.
\end{proof}
\endgroup

\section{Optimization for the Weighted-Contamination Posterior}
\label{app:weighted-convex-optimization}
\label{app-weighted-convex}

Under weighted contamination, the DR posterior is the reweighted Gibbs posterior
\eqref{eq:f-reweighted-posterior}. We solve the weight optimization problem in
\Cref{prop:f-minimax} by Frank--Wolfe optimization over a KL ball. Linear
regression admits a closed-form Gaussian posterior. For PPCA, we use a concave
profile objective to approximate the weight optimization.

\subsection{Frank--Wolfe Solver}
\label{app:wco-program}
The support points $\tilde x_i$ are unchanged by weighted contamination. Let $\hat\bw\in\Delta_n$ be the positive observed weights and define
\begin{equation*}
\mathcal W_\delta
=\left\{\bw\in\Delta_n:
\sum_{i=1}^n w_i\log\frac{w_i}{\hat w_i}\le\delta\right\}
\end{equation*}
The objective and associated posterior are
\begin{equation*}
\label{eq:wco-grad}
\begin{aligned}
F(\bw)&=-\log Z(\bw),\qquad
\bw^\star\in\arg\max_{\bw\in\mathcal W_\delta}F(\bw),\\
Z(\bw)&=\int_\Theta
\exp\left\{-n\sum_{i=1}^n w_i\ell(\tilde x_i,\theta)\right\}\,d\theta,\\
q_{\bw}(\theta)&=Z(\bw)^{-1}
\exp\left\{-n\sum_{i=1}^n w_i\ell(\tilde x_i,\theta)\right\}.
\end{aligned}
\end{equation*}

The set $\mathcal W_\delta$ is compact and convex, and $F$ is concave.
Where $0<Z(\bw)<\infty$ and differentiation under the integral is
valid through order two,
\begin{equation*}
\nabla_iF(\bw)=n\mathbb E_{q_{\bw}}[\ell(\tilde x_i,\theta)],
\qquad
\nabla^2F(\bw)=-n^2\operatorname{Cov}_{q_{\bw}}
\bigl((\ell(\tilde x_i,\theta))_{i=1}^n\bigr)\preceq0.
\end{equation*}
With an exact gradient and linear oracle, the Frank--Wolfe gap gives the computable upper bound
\begin{equation*}
0\le F(\bw^\star)-F(\bw)
\le G(\bw):=\max_{s\in\mathcal W_\delta}
\langle\nabla F(\bw),s-\bw\rangle.
\end{equation*}
This bound follows from concavity. A smooth Frank--Wolfe convergence
guarantee additionally requires a uniform smoothness bound on the feasible
set. With numerical gradients or an inexact oracle, the stopping tolerance
must also account for their errors.

For a gradient vector $g$, the linear oracle maximizes $\langle g,s\rangle$
over $\mathcal W_\delta$. If its KL constraint is active with a positive
multiplier $\lambda_{\mathrm{KL}}$, the stationarity condition gives
\begin{equation*}
g_i-\lambda_{\mathrm{KL}}\left(\log\frac{s_i}{\hat w_i}+1\right)-\nu=0.
\end{equation*}
Normalizing and writing $\tau=1/\lambda_{\mathrm{KL}}$ yields
\begin{equation}
\label{eq:wco-tilt}
s_i(\tau)=\frac{\hat w_i e^{\tau g_i}}
{\sum_j\hat w_j e^{\tau g_j}}.
\end{equation}
For $A(\tau)=\log\sum_i\hat w_i e^{\tau g_i}$,
\begin{equation*}
D_{\mathrm{KL}}(s(\tau)\|\hat\bw)=\tau A'(\tau)-A(\tau),
\qquad
\frac{d}{d\tau}D_{\mathrm{KL}}(s(\tau)\|\hat\bw)
=\tau\operatorname{Var}_{s(\tau)}(g)\ge0.
\end{equation*}
The active constraint reduces to a scalar equation. If $g$ is
nonconstant, let $I=\arg\max_i g_i$ and $a=\sum_{i\in I}\hat w_i$.
A unique finite positive root exists for $0<\delta<-\log a$.
For $\delta\ge-\log a$, the oracle assigns $s_i=\hat w_i/a$ on $I$
and zero elsewhere. This attains the largest possible linear objective,
and the KL constraint may be slack. For $\delta=0$ or constant $g$,
the oracle can return $\hat\bw$.

\subsection{$f$-DRVB Algorithm}
\label{app:wco:fw_method}
\Cref{alg:drvb-fw} combines this oracle with a line search. The displayed
step is an exact line search. In numerical calculations, we compare the
approximate solution with both endpoints, including the current iterate,
to keep the objective nondecreasing.

\begin{algorithm}[H]
\caption{$f$-DRVB with a Frank--Wolfe solver (KL ambiguity)}
\label{alg:drvb-fw}
\label{alg-FW}
\KwIn{Nominal weights $\hat\bw\in\Delta_n$, radius $\delta\ge0$,
objective $F$, tolerance $\varepsilon\ge0$, number of iterations $K\ge1$.}
\KwOut{Computed weights $\bw^{\mathrm{out}}\in\mathcal W_\delta$.}
Initialize $\bw^{(0)}\leftarrow\hat\bw$\;
\If{$\delta=0$}{\Return $\bw^{(0)}$\;}
\For{$k=0,1,\ldots,K-1$}{
Compute $g^{(k)}=\nabla F(\bw^{(k)})$\;
Set $I_k=\arg\max_i g_i^{(k)}$ and $a_k=\sum_{i\in I_k}\hat w_i$\;
\eIf{$g^{(k)}$ is constant}{
Set $s^{(k)}=\hat\bw$\;
}{
\eIf{$\delta\ge-\log a_k$}{
Set $s_i^{(k)}=\hat w_i/a_k$ for $i\in I_k$ and $s_i^{(k)}=0$ otherwise\;
}{
Find $\tau_k>0$ such that $D_{\mathrm{KL}}(s(\tau_k)\|\hat\bw)=\delta$
using \eqref{eq:wco-tilt}, and set $s^{(k)}=s(\tau_k)$\;
}
}
Compute $G_k=\langle g^{(k)},s^{(k)}-\bw^{(k)}\rangle$\;
\If{$G_k\le\varepsilon$}{\Return $\bw^{(k)}$\;}
Choose $\gamma_k\in\arg\max_{\gamma\in[0,1]}
F\bigl((1-\gamma)\bw^{(k)}+\gamma s^{(k)}\bigr)$\;
Update $\bw^{(k+1)}\leftarrow(1-\gamma_k)\bw^{(k)}+\gamma_k s^{(k)}$\;
}
\Return $\bw^{(K)}$\;
\end{algorithm}

\subsection{Linear Regression: Closed-Form Objective}
\label{app:wco-linreg}

Consider $y_i\mid x_i,\beta\sim\mathcal N(x_i^\top\beta,\sigma^2)$
with known $\sigma^2>0$, a flat prior on $\beta\in\mathbb R^d$,
and loss $\ell((x_i,y_i),\beta)=(y_i-x_i^\top\beta)^2/(2\sigma^2)$. Assume the design has full column rank.
Define $A(w)=\sum_i w_i x_i x_i^\top$,
$b(w)=\sum_i w_i y_i x_i$, and $c(w)=\sum_i w_i y_i^2$,
and evaluate the posterior on weights for which $A(w)\succ0$.

The posterior is proper under the flat prior when $A(w)\succ0$. If $A(w)$ is singular, we have $F(w)=-\infty$. For $A(w)\succ0$, completing the square gives
\begin{equation}
\label{eq:wco-linreg-F}
F(w)=-\log Z(w)
=\frac{n}{2\sigma^2}
\left[c(w)-b(w)^\top A(w)^{-1}b(w)\right]
+\frac12\log\det A(w)+C,
\end{equation}
where $C=-\frac d2\log(2\pi\sigma^2/n)$ is independent of $w$. 

For any such $w$, the reweighted posterior is
$q_w=\mathcal N(\mu_w,\Sigma_w)$, with
$\mu_w=A(w)^{-1}b(w)$ and
$\Sigma_w=(\sigma^2/n)A(w)^{-1}$.
Let $r_i(w)=y_i-x_i^\top\mu_w$. The gradient
$g(w)=\nabla F(w)$ has components
\begin{equation}
\label{eq:wco-linreg-g}
g_i(w)
=n\,\mathbb E_{q_w}[\ell((x_i,y_i),\beta)]
=\frac{n}{2\sigma^2}r_i(w)^2
+\frac12 x_i^\top A(w)^{-1}x_i.
\end{equation}
The two terms represent the squared residual and posterior
uncertainty in the fitted response, respectively.

We use the preceding Frank--Wolfe procedure with objective $F$ and gradient $g$
to solve the optimization problem $w^\star\in\arg\max_{w\in\mathcal W_\delta}F(w)$, where
$\mathcal W_\delta
=\{w\in\Delta_n:D_{\mathrm{KL}}(w\|\hat w)\le\delta\}$.
Each iteration uses the KL-ball linear oracle and a bounded line
search. The algorithm stops when the Frank--Wolfe gap meets the tolerance or
the iteration limit is reached. At the optimal weights, the
DR posterior is
\begin{equation}
\label{eq:wco-linreg-posterior}
q^\star(\beta)=q_{w^\star}(\beta)
=\mathcal N\!\left(
A(w^\star)^{-1}b(w^\star),
\frac{\sigma^2}{n}A(w^\star)^{-1}
\right).
\end{equation}

At the computed weights, we draw directly from the corresponding Gaussian
posterior.

\subsection{PPCA: A Concave Profile Objective}
\label{app:wco-ppca}

Consider the PPCA model $x_i\sim\mathcal N(\mu,C)$, where
$x_i\in\mathbb R^\kappa$, $C=WW^\top+\sigma^2I_\kappa$, and
$W\in\mathbb R^{\kappa\times d}$ with $d<\kappa$.
Writing $\theta=(\mu,W,\sigma^2)$, define the marginal loss
$\ell(x_i,\theta)=\frac12[\kappa\log(2\pi)+\log\det C
+(x_i-\mu)^\top C^{-1}(x_i-\mu)]$
and the weighted loss $L_w(\theta)=\sum_iw_i\ell(x_i,\theta)$.
The exact weight objective is
$F(w)=-\log\int e^{-nL_w(\theta)}\p(\theta)\,d\theta$,
where $\p(\theta)$ is the prior density.

We approximate the weight objective by the profile likelihood criterion
\begin{equation*}
F_{\mathrm{prof}}(w)=\min_\theta L_w(\theta).
\end{equation*}
This retains the minimized loss and omits the posterior integration and
prior contributions. It defines a tractable surrogate for choosing the
weights. The resulting weights need not maximize the exact objective $F$.

The inner minimization uses the closed-form PPCA solution
\citep{Tipping1999PPCA}, which
identifies the loading space with the leading covariance eigenvectors
and estimates the noise variance from the remaining eigenvalues.
To apply this result, define $\mu_w=\sum_iw_ix_i$ and
$S(w)=\sum_iw_i(x_i-\mu_w)(x_i-\mu_w)^\top$.
The weighted loss has the same covariance form as the ordinary
PPCA loss, namely
$L_w(\mu_w,C)=\frac12[\kappa\log(2\pi)+\log\det C
+\operatorname{tr}(C^{-1}S(w))]$.
Replacing the empirical covariance with $S(w)$ gives the
weighted solution. Let $\lambda_1\ge\cdots\ge\lambda_\kappa$ be the eigenvalues of
$S(w)$, and let $U_d$ contain its leading $d$ eigenvectors.
Then $\hat\sigma_w^2=(\kappa-d)^{-1}\sum_{j>d}\lambda_j$ and
$\hat W_w=U_d(\operatorname{diag}(\lambda_1,\ldots,\lambda_d)
-\hat\sigma_w^2I_d)^{1/2}$, choosing one representative of the
rotationally equivalent solutions.
Substituting these estimates yields
\begin{equation}
\label{eq:wco-ppca-F}
F_{\mathrm{prof}}(w)
=
\frac12\left[
\sum_{j=1}^{d}\log\lambda_j
+(\kappa-d)\log\hat\sigma_w^2
+\kappa\bigl(1+\log(2\pi)\bigr)
\right].
\end{equation}
This expression requires $\hat\sigma_w^2>0$. If the fitted noise variance
is zero, the unconstrained profile likelihood is degenerate and the
displayed formulas do not define a finite fit.
The term $\kappa$ follows from
$\operatorname{tr}(\hat C_w^{-1}S(w))
=d+\sum_{j>d}\lambda_j/\hat\sigma_w^2=\kappa$,
where $\hat C_w=\hat W_w\hat W_w^\top+\hat\sigma_w^2I_\kappa$.

The profile objective is concave because it is a pointwise minimum
of functions linear in $w$.
Wherever it is differentiable, the envelope theorem \citep{envelop_theorem} gives
\begin{equation}
\label{eq:wco-ppca-g}
\begin{aligned}
g_i(w)
&=\frac{\partial F_{\mathrm{prof}}(w)}{\partial w_i}
=\ell(x_i,\hat\theta_w)\\
&=\frac12\left[
\kappa\log(2\pi)+\log\det\hat C_w
+(x_i-\mu_w)^\top\hat C_w^{-1}(x_i-\mu_w)
\right].
\end{aligned}
\end{equation}
At a nondifferentiable weight vector, any exact minimizing fit gives a
supergradient, since
\begin{equation*}
F_{\mathrm{prof}}(v)\le L_v(\hat\theta_w)
=F_{\mathrm{prof}}(w)
+\sum_i\ell(x_i,\hat\theta_w)(v_i-w_i).
\end{equation*}
The linear-oracle gap remains an upper bound on suboptimality for this
profile criterion. A smooth Frank--Wolfe convergence guarantee requires
additional regularity, such as a uniformly positive noise variance and
control of the eigenvalue gap at the retained dimension. We use the same
weight constraint to maximize $F_{\mathrm{prof}}$ and denote the computed
weights by $\bar w$.

We fix the mean at $\bar\mu=\mu_{\bar w}$ and sample the remaining global parameters
from the posterior associated with the computed weights,
\begin{equation}
\label{eq:wco-ppca-posterior}
q_{\bar w}(W,\sigma^2\mid\bar\mu)
=
\frac{\p(W,\sigma^2)}{Z_{\bar w}}
\exp\left[
-n\sum_i\bar w_i
\ell\bigl(x_i,(\bar\mu,W,\sigma^2)\bigr)
\right].
\end{equation}
Weighted Langevin sampling approximates this posterior by replacing
empirical averages in the likelihood score with $\sum_i\bar w_i(\cdot)$
and including the prior score once. This target conditions on the fitted
mean $\bar\mu$, treating it as fixed.

\section{Empirical Details}
\label{app:empirical_details}
This appendix specifies the models, score functions, and contamination parameters used in the empirical studies. Results summarize up to $10$ independent replicates.

\subsection{Linear Regression}
\label{app:linear_regression_details}

Each sample is a covariate vector $x_i\in\R^d$ and a response $y_i\in\R$, modeled as
$y_i\mid x_i,\beta\sim\cN(x_i^\top\beta,\sigma^2)$ with a Gaussian prior
$\beta\sim\cN(0,\tau_{\mathrm{pr}}^{-1}I_d)$, where $\tau_{\mathrm{pr}}$ is the prior precision. The per-sample loss is the penalized negative log-likelihood
\begin{equation*}
\ell(x_i,y_i,\beta)=\frac{1}{2\sigma^2}\left(y_i-x_i^\top\beta\right)^2+\frac{\tau_{\mathrm{pr}}}{2n}\|\beta\|^2 .
\end{equation*}
The factor $1/n$ ensures that summing the losses counts the prior once. WGDA uses the partial gradients $s_\beta=\nabla_\beta\ell$ for the parameter update and $s_y=\nabla_{y_i}\ell$ for the response update,
\begin{equation*}
s_\beta(x_i,y_i,\beta)=\frac{1}{\sigma^2}\left(x_i^\top\beta-y_i\right)x_i+\frac{\tau_{\mathrm{pr}}}{n}\beta,
\qquad
s_y(x_i,y_i,\beta)=\frac{1}{\sigma^2}\left(y_i-x_i^\top\beta\right).
\end{equation*}
The adversary updates each response $y_i$ through $s_y$, while the covariates $x_i$ remain fixed. In \Cref{alg-WGDA} these scores enter through Monte Carlo
averages over the parameter particles $\{\beta^j\}_{j=1}^m$ and the data particles
$\{(x_i,y_i)\}_{i=1}^n$. The Diabetes and LaLonde experiments use the flat-prior, unit-variance form of the
score, $n^{-1}\sum_i(x_i^\top\beta-y_i)x_i$, with $\sigma^2=1$ and no prior term.

The univariate simulation uses $n=500$ i.i.d.\ observations, where $\tilde x_i\sim\cN(0,0.1)$, $\tilde y_i\mid\tilde x_i\sim\cN(\tilde x_i\beta^\star,1)$, and
$\beta^\star=1.25$. We apply the global contamination mechanism of \Cref{sec:empirical-setting} with parameters in \Cref{tab:Contamination_SLR_Simulation}.

\begin{table}[htbp]
\centering
\small
\begin{tabular}{ccc}
\toprule
\textbf{Distribution} & \textbf{Ratio $\epsilon$} & \textbf{Formula} \\
\midrule
$c_i\sim\mathrm{Exp}(1)$     & $10\%$ & $y_i=(1-b_i)\tilde y_i+3\,b_ic_i$ \\
$c_i\sim\mathrm{Laplace}(0,1)$ & $10\%$ & $y_i=(1-b_i)\tilde y_i+3\,b_ic_i$ \\
$c_i\sim\cN(0,1)$            & $10\%$ & $y_i=(1-b_i)\tilde y_i+3\,b_ic_i$ \\
$c_i\sim\mathrm{Cauchy}(0,1)$ & $10\%$ & $y_i=(1-b_i)\tilde y_i+3\,b_ic_i$ \\
$c_i\sim\mathrm{Unif}(-1,1)$ & $10\%$ & $y_i=(1-b_i)\tilde y_i+3\,b_ic_i$ \\
\bottomrule
\end{tabular}
\caption{Global contamination in the univariate linear regression simulation.}
\label{tab:Contamination_SLR_Simulation}
\end{table}

The Diabetes and LaLonde NSW experiments use an $80/20$ training--validation split. Diabetes has $442$ observations, of which $n=353$ are used for training, and $d=11$ coefficients including the intercept. For LaLonde NSW, $n=356$ and $d=10$. The reduced LaLonde model retains treatment participation and earnings in 1975, giving $d=3$ including the intercept. The contamination parameters are listed in \Cref{tab:Contamination_Diabetes,tab:Contamination_Lalonde,tab:Contamination_Lalonde_Control}.

The tables use the mechanisms in \Cref{sec:empirical-setting}: $\epsilon$ is the fraction of selected observations, $\upsilon$ is the replacement or additive noise scale, and $m_{\mathrm{w}}$ is the exponential-tilt intensity.

\begin{table}[htbp]
\centering
\normalsize
\setlength{\tabcolsep}{5pt}
\renewcommand{\arraystretch}{1.2}
\caption{Contamination parameters for Diabetes ($n=353$ training observations, $d=11$).}
\label{tab:Contamination_Diabetes}
\begin{tabular}{lccccc}
\toprule
& \multicolumn{2}{c}{Global} & \multicolumn{2}{c}{Local} & Weighted \\
\cmidrule(lr){2-3}\cmidrule(lr){4-5}
Noise family & $\epsilon$ & $\upsilon$ & $\epsilon$ & $\upsilon$ & $m_{\mathrm{w}}$ \\
\midrule
$\mathrm{Exp}(1)$ & $30.0\%$ & $30$ & $90.1\%$ & $16$ & $1.6$ \\
$\mathrm{Laplace}(0,1)$ & $30.0\%$ & $30$ & $2.27\%$ & $200$ & $0.6$ \\
$\cN(0,1)$ & $30.0\%$ & $30$ & $0.85\%$ & $600$ & $3$ \\
$\mathrm{Cauchy}(0,1)$ & $30.0\%$ & $10$ & $2.27\%$ & $10$ & $0.02$ \\
$\mathrm{Unif}(-1,1)$ & $30.0\%$ & $30$ & $0.57\%$ & $800$ & $5$ \\
\bottomrule
\end{tabular}
\end{table}

\begin{table}[htbp]
\centering
\normalsize
\setlength{\tabcolsep}{5pt}
\renewcommand{\arraystretch}{1.2}
\caption{Contamination parameters for LaLonde NSW ($n=356$, $d=10$).}
\label{tab:Contamination_Lalonde}
\begin{tabular}{lccccc}
\toprule
& \multicolumn{2}{c}{Global} & \multicolumn{2}{c}{Local} & Weighted \\
\cmidrule(lr){2-3}\cmidrule(lr){4-5}
Noise family & $\epsilon$ & $\upsilon$ & $\epsilon$ & $\upsilon$ & $m_{\mathrm{w}}$ \\
\midrule
$\mathrm{Exp}(1)$ & $28\%$ & $30$ & $15/356$ & $5\times10^{4}$ & $0.9$ \\
$\mathrm{Laplace}(0,1)$ & $28\%$ & $30$ & $15/356$ & $2\times10^{3}$ & $0.9$ \\
$\cN(0,1)$ & $28\%$ & $30$ & $30/356$ & $2\times10^{4}$ & $2.75$ \\
$\mathrm{Cauchy}(0,1)$ & $28\%$ & $10$ & $15/356$ & $2\times10^{3}$ & $0.01$ \\
$\mathrm{Unif}(-1,1)$ & $28\%$ & $30$ & $15/356$ & $8.5\times10^{4}$ & $14$ \\
\bottomrule
\end{tabular}
\end{table}

\begin{table}[htbp]
\centering
\normalsize
\setlength{\tabcolsep}{5pt}
\renewcommand{\arraystretch}{1.2}
\caption{Contamination parameters for the reduced LaLonde model ($n=356$, $d=3$).}
\label{tab:Contamination_Lalonde_Control}
\begin{tabular}{lccccc}
\toprule
& \multicolumn{2}{c}{Global} & \multicolumn{2}{c}{Local} & Weighted \\
\cmidrule(lr){2-3}\cmidrule(lr){4-5}
Noise family & $\epsilon$ & $\upsilon$ & $\epsilon$ & $\upsilon$ & $m_{\mathrm{w}}$ \\
\midrule
$\mathrm{Exp}(1)$ & $28\%$ & $30$ & $15/356$ & $5\times10^{4}$ & $1.3$ \\
$\mathrm{Laplace}(0,1)$ & $28\%$ & $30$ & $8/356$ & $3.5\times10^{4}$ & $0.6$ \\
$\cN(0,1)$ & $28\%$ & $30$ & $10/356$ & $2\times10^{4}$ & $2.5$ \\
$\mathrm{Cauchy}(0,1)$ & $28\%$ & $10$ & $15/356$ & $5\times10^{2}$ & $0.02$ \\
$\mathrm{Unif}(-1,1)$ & $28\%$ & $30$ & $15/356$ & $8.5\times10^{4}$ & $20$ \\
\bottomrule
\end{tabular}
\end{table}

\subsection{Simulated PPCA}
\label{app:simulated_ppca_details}

In PPCA, each observation $x_i\in\R^\kappa$ follows $x_i=\mu+Wz_i+e_i$, where $e_i\sim\cN(0,\sigma^2 I_\kappa)$ and $\mu$ is set to the empirical mean. We generate synthetic data from $W^\star\sim\cN(0,1)^{\kappa\times d}$, a bimodal latent matrix $Z^\star$ ($\cN(-1,1)$ for the first half of the rows and $\cN(5,1)$ for the remaining half), and $\widetilde X=Z^\star(W^\star)^\top+\sigma^\star\,\cN(0,1)^{n\times\kappa}$ with $\sigma^{2\star}=0.5$, $\kappa=10$, $d=2$, $n=100$.

We fit the model with independent priors $W_{rs}\sim\cN(0,\tau_{\mathrm{pr}}^{-1})$, $z_i\sim\cN(0,I_d)$, and $\sigma^2\sim\mathrm{InvGamma}(a,b)$, where the prior precision is $\tau_{\mathrm{pr}}=1$ and $a=b=2$. We sample the global parameters in coordinates $(W,\eta)$, where $\eta=\log\sigma^2$. The transformed prior satisfies
\begin{equation*}
p(\eta)=p(\sigma^2=e^\eta)e^\eta
\propto\exp\{-a\eta-be^{-\eta}\}.
\end{equation*}
Thus, up to an additive constant, the per-observation loss is
\begin{equation*}
\ell(x,z,W,\eta)
=\frac{\kappa}{2}\eta
+\frac{e^{-\eta}}{2}\|x-\mu-Wz\|^2
+\frac12\|z\|^2
+\frac1n\left\{\frac{\tau_{\mathrm{pr}}}{2}\|W\|_F^2+a\eta+be^{-\eta}\right\}.
\end{equation*}
The global prior contributes once to the summed loss. The coefficient $a$ includes the Jacobian of the log-variance transformation.

For global particles $\{(W_j,\eta_j)\}_{j=1}^m$ and local draws $\{z_i^k\}_{k=1}^K$, let $r_{ij}^k=x_i-\mu-W_jz_i^k$. The Monte Carlo averages of the partial scores are
\begin{align*}
\widehat s_W^j
&=-\frac{e^{-\eta_j}}{nK}\sum_{i=1}^n\sum_{k=1}^K r_{ij}^k(z_i^k)^\top+\frac{\tau_{\mathrm{pr}}}{n}W_j,\\
\widehat s_\eta^j
&=\frac\kappa2+\frac an-e^{-\eta_j}\left\{\frac{1}{2nK}\sum_{i=1}^n\sum_{k=1}^K\|r_{ij}^k\|^2+\frac bn\right\},\\
\widehat s_{z,i}^k
&=-\frac1m\sum_{j=1}^m e^{-\eta_j}W_j^\top r_{ij}^k+z_i^k,\\
\widehat s_{x,i}
&=\frac{1}{mK}\sum_{j=1}^m\sum_{k=1}^K e^{-\eta_j}r_{ij}^k.
\end{align*}
The global Langevin drift uses $n\widehat s_W^j$ and $n\widehat s_\eta^j$. The local score $\widehat s_{z,i}^k$ supplies latent-particle updates. The data score $\widehat s_{x,i}$ holds the local draws fixed. With a shared encoder, the adversarial update uses the full derivative of $\Psi$, including the encoder and local entropy terms, as in \Cref{app-amortized-DRVB}.

Contamination is applied to the observation rows,
following the three mechanisms of \Cref{sec:empirical-setting}. The contamination parameters appear in \Cref{tab:Contamination_PPCA}.

\begin{table}[htbp]
\centering
\normalsize
\setlength{\tabcolsep}{5pt}
\renewcommand{\arraystretch}{1.2}
\caption{Contamination parameters for PPCA ($n=100$, $\kappa=10$, $d=2$). Perturbations act on observation vectors.}
\label{tab:Contamination_PPCA}
\begin{tabular}{lccccc}
\toprule
& \multicolumn{2}{c}{Global} & \multicolumn{2}{c}{Local} & Weighted \\
\cmidrule(lr){2-3}\cmidrule(lr){4-5}
Noise family & $\epsilon$ & $\upsilon$ & $\epsilon$ & $\upsilon$ & $D_{\mathrm{KL}}(\hat\bw\|n^{-1}\mathbf1)$ \\
\midrule
$\mathrm{Exp}(1)$ & $20\%$ & $10$ & $20\%$ & $10$ & $1.5$ \\
$\mathrm{Laplace}(0,1)$ & $20\%$ & $8$ & $20\%$ & $8$ & $1.5$ \\
$\cN(0,1)$ & $25\%$ & $10$ & $25\%$ & $10$ & $1.5$ \\
$\mathrm{Cauchy}(0,1)$ & $10\%$ & $3$ & $10\%$ & $3$ & $1.5$ \\
$\mathrm{Unif}(-1,1)$ & $25\%$ & $18$ & $25\%$ & $18$ & $1.5$ \\
\bottomrule
\end{tabular}
\end{table}

\section{Baselines}
\label{app:baselines-methods}

We compare DRVB with posterior samplers, variational approximations, and robust Bayesian methods. Below, $\p_{\mathrm{post}}$ denotes the target posterior for the fitted model and $\mathcal D$ denotes the observed data.

The regression baseline specification uses $\beta\sim\cN(0,100I_d)$ and $\sigma\sim\mathrm{HalfNormal}(1)$. LMC and WGDA use the flat-prior, fixed-variance scores in \Cref{app:linear_regression_details}. These comparisons assess the fitted procedures, including their prior and noise specifications, as well as their sampling methods.

\begin{itemize}
\item \textbf{Metropolis MCMC} \citep{metropolis1953equation}: We use the Metropolis algorithm to generate samples from the target posterior distribution. At each iteration, a candidate state $\theta'$ is proposed from a symmetric proposal distribution and accepted with probability
\begin{equation*}
a(\theta,\theta')=\min\left\{1,\frac{\p_{\mathrm{post}}(\theta')}{\p_{\mathrm{post}}(\theta)}\right\}
\end{equation*}
If rejected, the current state is retained.

\item \textbf{HMC} \citep{neal2011mcmc}: Hamiltonian Monte Carlo augments the parameter space with momentum variables and uses Hamiltonian dynamics to construct proposals. With momentum $r\sim\mathcal N(0,M)$, these dynamics are defined by
\begin{equation*}
H(\theta,r)=-\log\p_{\mathrm{post}}(\theta)+\frac12 r^\top M^{-1}r,
\qquad
\dot\theta=M^{-1}r,
\qquad
\dot r=\nabla_\theta\log\p_{\mathrm{post}}(\theta)
\end{equation*}
where $M$ is a positive-definite mass matrix. The sampler is initialized using the posterior mode and a problem-specific mass matrix, which is adapted during warm-up.

\item \textbf{NUTS} \citep{Hoffman2014}: The No-U-Turn sampler adapts the trajectory length of Hamiltonian Monte Carlo to explore the posterior without fixing the number of integration steps in advance.

\item \textbf{ADVI} \citep{kucukelbir2017advi}: Automatic differentiation variational inference approximates the posterior distribution with a tractable variational family by maximizing the evidence lower bound:
\begin{equation*}
\phi^\star=\arg\max_\phi\left\{
\mathbb E_{q_\phi(\theta)}
\left[\log\p(\mathcal D,\theta)-\log q_\phi(\theta)\right]
\right\}
\end{equation*}
Here $q_\phi$ is the variational approximation, and maximizing this objective is equivalent to minimizing $D_{\mathrm{KL}}(q_\phi\|\p_{\mathrm{post}})$.

\item \textbf{SVGD} \citep{Liu2016SVGD}: Stein variational gradient descent represents the posterior using a set of interacting particles, updated by
\begin{equation*}
\theta_{t+1}^{(i)}=\theta_t^{(i)}+
\frac{\eta_t}{m}\sum_{j=1}^{m}\left[
 k(\theta_t^{(j)},\theta_t^{(i)})\nabla_{\theta_t^{(j)}}\log\p_{\mathrm{post}}(\theta_t^{(j)})
 +\nabla_{\theta_t^{(j)}}k(\theta_t^{(j)},\theta_t^{(i)})
\right]
\end{equation*}
with $m$ particles, step size $\eta_t$, and positive-definite kernel $k$. The number of particles matches the target number of posterior draws.

\item \textbf{NF (Normalizing-Flow-Adapted NUTS)}: We run NUTS \citep{Hoffman2014} in coordinates given by a normalizing flow $\theta=T_\psi(z)$ \citep{papamakarios2021normalizingflowsprobabilisticmodeling}. The target in these coordinates is
\begin{equation*}
\p_{\mathrm{post},z}(z)=\p_{\mathrm{post}}(T_\psi(z))\left|\det J_{T_\psi}(z)\right|
\end{equation*}
The flow is intended to make the target geometry closer to that of a standard Gaussian. We use a five-layer flow with width $32$ and adapt the transformation during warm-up.

\item \textbf{PP (Power Posterior)} \citep{Miller2018}: The coarsened power posterior tempers the likelihood, $\q_\zeta^c(\theta\mid\mathcal D)\propto\p(\theta)\prod_{i=1}^n \p(y_i\mid x_i,\theta)^\zeta$. We set $\zeta=a_{\mathrm{PP}}/(a_{\mathrm{PP}}+n)$ and choose the concentration parameter $a_{\mathrm{PP}}$ by $K$-fold cross-validation using the held-out, untempered log predictive density. Parameterizing the tuning grid by $a_{\mathrm{PP}}$ keeps it comparable across datasets of different sizes. We sample the resulting posterior using NUTS.

\item \textbf{WABC (Wasserstein ABC)} \citep{Bernton2019ABCWasserstein}: Wasserstein approximate Bayesian computation compares simulated and observed responses using
\begin{equation*}
d(y^\star,y)=W_2\!\left(
\tfrac1n\sum_{i=1}^{n}\delta_{y_i^\star},\ \tfrac1n\sum_{i=1}^{n}\delta_{y_i}
\right)
=\left[\tfrac1n\sum_{i=1}^{n}(y_{(i)}^\star-y_{(i)})^2\right]^{1/2}
\end{equation*}
where $y_{(i)}$ denotes the $i$th order statistic. We use the adaptive SMC-ABC sampler of \citet{Bernton2019ABCWasserstein}. This response-marginal discrepancy compares simulated and observed responses without using their pairing with covariates. Its interpretation is specific to regression.

\end{itemize}

The MCMC baselines retain $50$ posterior draws from one chain. Variational methods produce samples from their fitted approximations.

\section{LaLonde with Two Covariates}
\label{app:lalonde-control}

We apply the LaLonde analysis using two covariates: participation in the NSW job-training program (discrete covariate) and earnings (continuous covariate) in 1975. The design includes one binary and one continuous covariate, plus an intercept. This reduced model examines whether the empirical pattern persists with fewer covariates.

\begin{figure}[t]
\centering
\includegraphics[width=\textwidth]{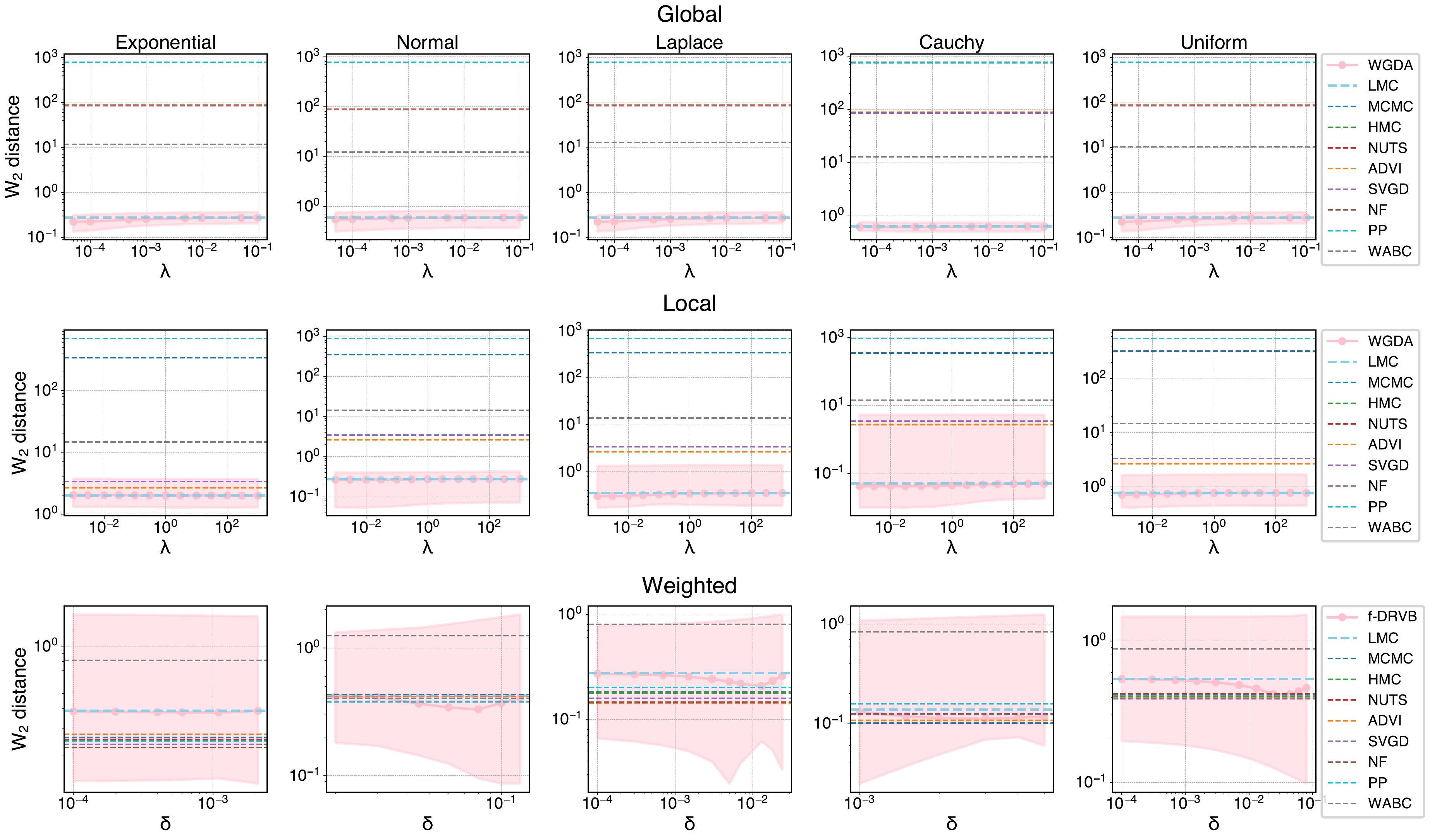}
\caption{\textbf{Median $\W_2$ distance to the clean posterior for $\beta$ in the reduced LaLonde model.} Panels compare DRVB, the contaminated LMC posterior, and baselines (\Cref{app:baselines-methods}) over $10$ replicates. The horizontal axis is $\lambda$ for global and local contamination and $\delta$ for weighted contamination. Smaller distances indicate better recovery.}
\label{fig:lalonde_control_core}
\end{figure}

We use the same $80/20$ split and three contamination mechanisms as in \Cref{app:linear_regression_details}. \Cref{fig:lalonde_control_core} reports the median $\W_2$ distance to the clean posterior for $\beta$ over up to $10$ replicates. WGDA improves recovery under global and local contamination. Under weighted contamination, several baselines remain closer to the clean posterior than $f$-DRVB.

\section{Properties of the Amortized WGDA Algorithm}
\label{app-amortized-wgda-property}

This section examines parameter trajectories and latent recovery in the PPCA experiment of \Cref{sec:ppca-simulation}. We use the experiment with $\lambda = 0.01$ under global contamination as an example for the visualization.

\begin{figure}[t]
    \centering
    \includegraphics[width=\textwidth]{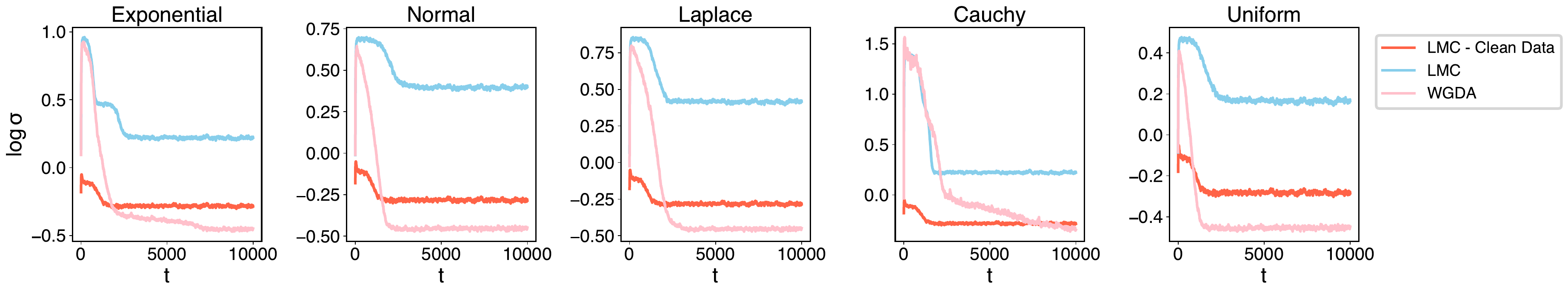}
    \caption{{\textbf{Empirical stabilization of amortized WGDA in PPCA.} The noise-variance estimate stabilizes over the displayed horizon for the exponential, Laplace, normal, and uniform settings and is less stable under Cauchy contamination. These traces are numerical diagnostics of the amortized implementation.}}
    \label{fig:PPCA_Convergence}
\end{figure}

\Cref{fig:PPCA_Convergence} tracks the noise variance $\sigma^2$. The trajectory stabilizes under exponential, normal, Laplace, and uniform contamination, while it is less stable under Cauchy contamination.

\begin{figure}[t]
    \centering
    \includegraphics[width=\textwidth]{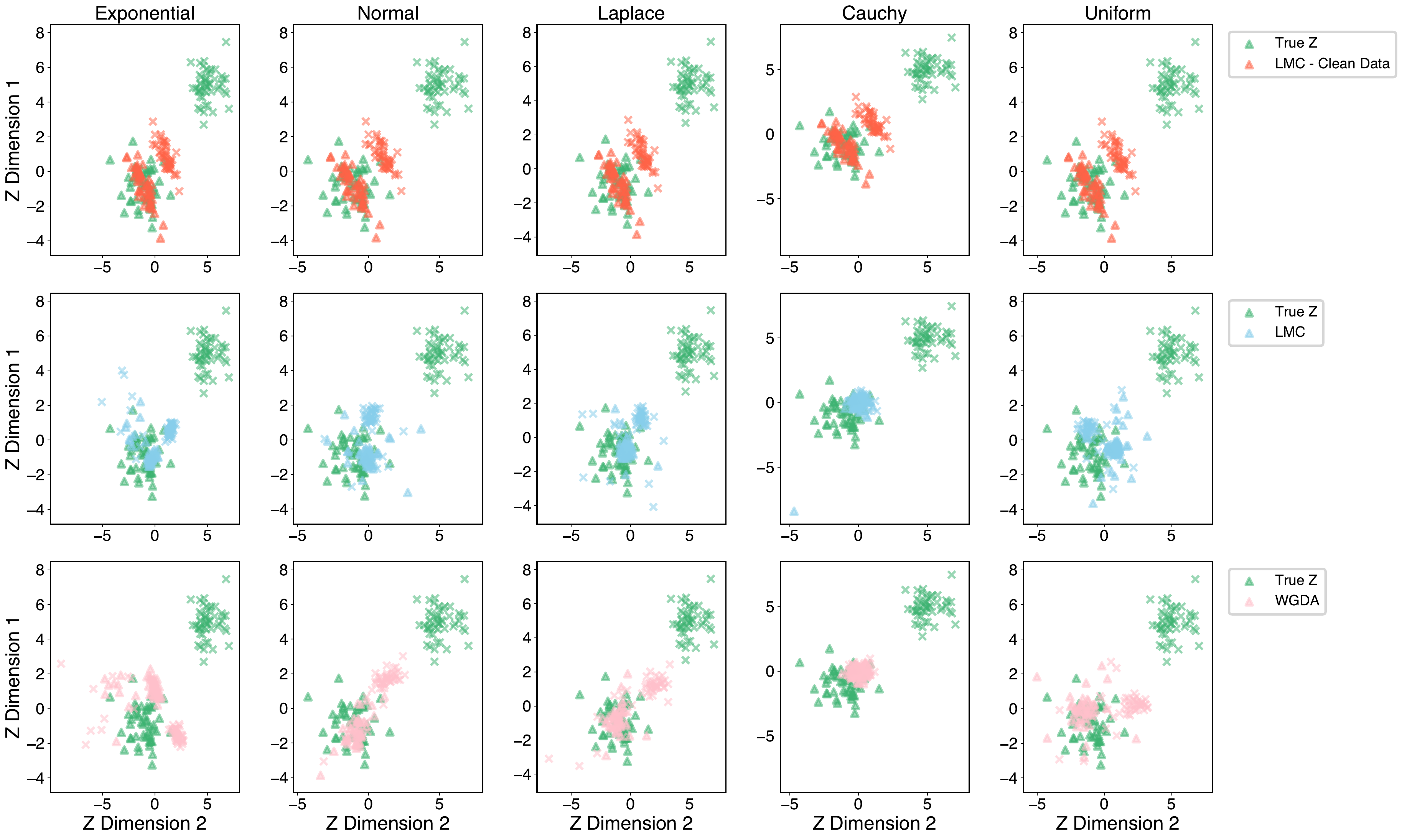}
    \caption{\textbf{Latent recovery of the PPCA representations.} Posterior mean embeddings are aligned to the true latent coordinates by an orthogonal transformation. The panels compare embeddings from the clean posterior, the contaminated LMC posterior, and the WGDA posterior across noise families.}
    \label{fig:PPCA_latent_vis}
\end{figure}

\begin{figure}[t]
    \centering
    \includegraphics[width=\textwidth]{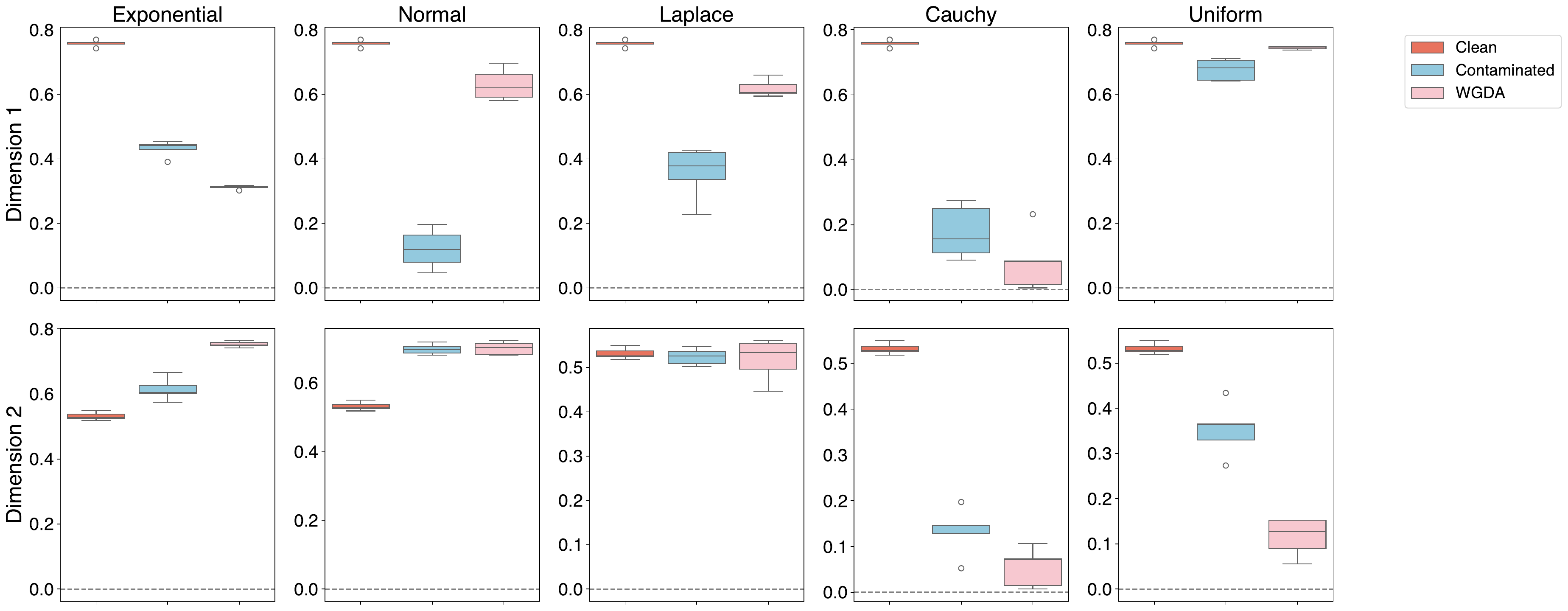}
    \caption{\textbf{Coordinate-wise latent recovery.} Absolute correlations between aligned posterior mean embeddings and the true latent coordinates vary across methods, coordinates, and noise families.}
    \label{fig:PPCA_latent_corr}
\end{figure}

To compare the ground truth and recovery results in latent space, we align each estimated embedding $\hat z_i$ via orthogonal Procrustes alignment:
\begin{equation*}
\hat A=\argmin_{A^\top A=I_d}\sum_{i=1}^n\|z_i^\star-A\hat z_i\|^2
=UV^\top\qquad
U\Sigma V^\top=\operatorname{svd}\!\left(\sum_i z_i^\star\hat z_i^\top\right)
\end{equation*}
\Cref{fig:PPCA_latent_vis} shows the aligned embeddings for WGDA and the LMC baselines. \Cref{fig:PPCA_latent_corr} summarizes their absolute correlations with the true latent values. WGDA improves on the contaminated LMC posterior in the first coordinate under normal, Laplace, and uniform contamination. The correlation is lower under exponential and Cauchy contamination. In the second coordinate, WGDA achieves better performance than the contaminated LMC posterior under exponential noise contamination, similar performance under normal and Laplace contamination, and worse performance under uniform and Cauchy contamination. The lower correlations under uniform and Cauchy contamination may reflect sensitivity to perturbations of the observations, including the heavy tails of the Cauchy noise.

\section{Additional Experimental Results}
\label{app:additional_results}

This appendix reports 95\% posterior intervals for each coefficient in the regression experiments in \Cref{sec:realistic-linreg,app:lalonde-control}. Each table compares intervals from the clean posterior, the contaminated LMC posterior, and the WGDA posterior across the five noise families. The intervals describe posterior uncertainty and coefficient recovery relative to the clean-data fit.

\begingroup
\normalsize
\setlength{\tabcolsep}{5pt}
\renewcommand{\arraystretch}{1.12}
\begin{longtable}{lccc}
\caption{95\% posterior intervals for the coefficients in the Diabetes linear regression. (Global contamination, seed = 84, $\lambda = 0.001$)}\label{tab:diabetes_global_ci_full}\\
\toprule
Coefficient & Clean posterior & Contaminated LMC posterior & WGDA \\
\midrule
\endfirsthead
\multicolumn{4}{l}{\tablename\ \thetable\ (continued)}\\
\toprule
Coefficient & Clean posterior & Contaminated LMC posterior & WGDA \\
\midrule
\endhead
\midrule
\multicolumn{4}{r}{Continued on the next page}\\
\endfoot
\bottomrule
\endlastfoot
\multicolumn{4}{l}{\textit{Exponential contamination}}\\*
$\beta_{1}$ & $(-1.874,\ 1.845)$ & $(-1.870,\ 1.849)$ & $(-1.909,\ 1.809)$ \\*
$\beta_{2}$ & $(-0.213,\ -0.056)$ & $(-0.351,\ -0.194)$ & $(-0.432,\ -0.275)$ \\*
$\beta_{3}$ & $(1.190,\ 3.184)$ & $(0.184,\ 2.178)$ & $(0.465,\ 2.459)$ \\*
$\beta_{4}$ & $(0.891,\ 1.280)$ & $(0.239,\ 0.627)$ & $(0.226,\ 0.615)$ \\*
$\beta_{5}$ & $(0.738,\ 1.273)$ & $(0.643,\ 1.178)$ & $(0.852,\ 1.387)$ \\*
$\beta_{6}$ & $(-1.259,\ -0.735)$ & $(-1.096,\ -0.571)$ & $(-1.336,\ -0.812)$ \\*
$\beta_{7}$ & $(-2.615,\ -2.124)$ & $(-1.856,\ -1.365)$ & $(-2.142,\ -1.651)$ \\*
$\beta_{8}$ & $(-1.511,\ 1.791)$ & $(-1.603,\ 1.699)$ & $(-1.594,\ 1.708)$ \\*
$\beta_{9}$ & $(-1.921,\ 2.449)$ & $(-1.983,\ 2.387)$ & $(-1.965,\ 2.406)$ \\*
$\beta_{10}$ & $(0.294,\ 0.671)$ & $(0.512,\ 0.889)$ & $(0.511,\ 0.888)$ \\*
$\beta_{11}$ & $(-2.022,\ 1.599)$ & $(-2.018,\ 1.602)$ & $(-2.021,\ 1.600)$ \\
\addlinespace
\multicolumn{4}{l}{\textit{Laplace contamination}}\\*
$\beta_{1}$ & $(-1.874,\ 1.845)$ & $(-1.882,\ 1.836)$ & $(-1.926,\ 1.793)$ \\*
$\beta_{2}$ & $(-0.213,\ -0.056)$ & $(-0.339,\ -0.182)$ & $(-0.413,\ -0.256)$ \\*
$\beta_{3}$ & $(1.190,\ 3.184)$ & $(0.099,\ 2.093)$ & $(0.350,\ 2.344)$ \\*
$\beta_{4}$ & $(0.891,\ 1.280)$ & $(0.115,\ 0.504)$ & $(0.089,\ 0.477)$ \\*
$\beta_{5}$ & $(0.738,\ 1.273)$ & $(0.610,\ 1.145)$ & $(0.811,\ 1.346)$ \\*
$\beta_{6}$ & $(-1.259,\ -0.735)$ & $(-1.044,\ -0.520)$ & $(-1.273,\ -0.749)$ \\*
$\beta_{7}$ & $(-2.615,\ -2.124)$ & $(-1.902,\ -1.412)$ & $(-2.181,\ -1.690)$ \\*
$\beta_{8}$ & $(-1.511,\ 1.791)$ & $(-1.631,\ 1.671)$ & $(-1.633,\ 1.669)$ \\*
$\beta_{9}$ & $(-1.921,\ 2.449)$ & $(-1.995,\ 2.375)$ & $(-1.981,\ 2.390)$ \\*
$\beta_{10}$ & $(0.294,\ 0.671)$ & $(0.585,\ 0.962)$ & $(0.604,\ 0.981)$ \\*
$\beta_{11}$ & $(-2.022,\ 1.599)$ & $(-2.021,\ 1.600)$ & $(-2.024,\ 1.596)$ \\
\addlinespace
\multicolumn{4}{l}{\textit{Normal contamination}}\\*
$\beta_{1}$ & $(-1.874,\ 1.845)$ & $(-1.789,\ 1.930)$ & $(-1.801,\ 1.917)$ \\*
$\beta_{2}$ & $(-0.213,\ -0.056)$ & $(-0.786,\ -0.629)$ & $(-0.928,\ -0.771)$ \\*
$\beta_{3}$ & $(1.190,\ 3.184)$ & $(-0.149,\ 1.846)$ & $(0.019,\ 2.013)$ \\*
$\beta_{4}$ & $(0.891,\ 1.280)$ & $(0.311,\ 0.699)$ & $(0.310,\ 0.699)$ \\*
$\beta_{5}$ & $(0.738,\ 1.273)$ & $(0.487,\ 1.022)$ & $(0.671,\ 1.206)$ \\*
$\beta_{6}$ & $(-1.259,\ -0.735)$ & $(-0.994,\ -0.469)$ & $(-1.205,\ -0.681)$ \\*
$\beta_{7}$ & $(-2.615,\ -2.124)$ & $(-1.907,\ -1.417)$ & $(-2.181,\ -1.691)$ \\*
$\beta_{8}$ & $(-1.511,\ 1.791)$ & $(-1.543,\ 1.758)$ & $(-1.517,\ 1.785)$ \\*
$\beta_{9}$ & $(-1.921,\ 2.449)$ & $(-1.985,\ 2.386)$ & $(-1.967,\ 2.403)$ \\*
$\beta_{10}$ & $(0.294,\ 0.671)$ & $(0.829,\ 1.206)$ & $(0.889,\ 1.266)$ \\*
$\beta_{11}$ & $(-2.022,\ 1.599)$ & $(-2.015,\ 1.606)$ & $(-2.016,\ 1.605)$ \\
\addlinespace
\multicolumn{4}{l}{\textit{Cauchy contamination}}\\*
$\beta_{1}$ & $(-1.874,\ 1.845)$ & $(-1.781,\ 1.937)$ & $(-1.791,\ 1.928)$ \\*
$\beta_{2}$ & $(-0.213,\ -0.056)$ & $(-0.540,\ -0.383)$ & $(-0.636,\ -0.479)$ \\*
$\beta_{3}$ & $(1.190,\ 3.184)$ & $(-0.103,\ 1.891)$ & $(0.050,\ 2.045)$ \\*
$\beta_{4}$ & $(0.891,\ 1.280)$ & $(0.658,\ 1.047)$ & $(0.688,\ 1.076)$ \\*
$\beta_{5}$ & $(0.738,\ 1.273)$ & $(0.055,\ 0.590)$ & $(0.145,\ 0.680)$ \\*
$\beta_{6}$ & $(-1.259,\ -0.735)$ & $(-0.778,\ -0.254)$ & $(-0.891,\ -0.366)$ \\*
$\beta_{7}$ & $(-2.615,\ -2.124)$ & $(-1.559,\ -1.069)$ & $(-1.730,\ -1.239)$ \\*
$\beta_{8}$ & $(-1.511,\ 1.791)$ & $(-1.626,\ 1.676)$ & $(-1.624,\ 1.678)$ \\*
$\beta_{9}$ & $(-1.921,\ 2.449)$ & $(-2.036,\ 2.334)$ & $(-2.036,\ 2.335)$ \\*
$\beta_{10}$ & $(0.294,\ 0.671)$ & $(0.784,\ 1.161)$ & $(0.807,\ 1.185)$ \\*
$\beta_{11}$ & $(-2.022,\ 1.599)$ & $(-2.020,\ 1.601)$ & $(-2.023,\ 1.598)$ \\
\addlinespace
\multicolumn{4}{l}{\textit{Uniform contamination}}\\*
$\beta_{1}$ & $(-1.874,\ 1.845)$ & $(-1.879,\ 1.840)$ & $(-1.921,\ 1.797)$ \\*
$\beta_{2}$ & $(-0.213,\ -0.056)$ & $(-0.477,\ -0.320)$ & $(-0.572,\ -0.415)$ \\*
$\beta_{3}$ & $(1.190,\ 3.184)$ & $(0.156,\ 2.150)$ & $(0.424,\ 2.418)$ \\*
$\beta_{4}$ & $(0.891,\ 1.280)$ & $(0.201,\ 0.590)$ & $(0.184,\ 0.573)$ \\*
$\beta_{5}$ & $(0.738,\ 1.273)$ & $(0.637,\ 1.173)$ & $(0.848,\ 1.383)$ \\*
$\beta_{6}$ & $(-1.259,\ -0.735)$ & $(-1.116,\ -0.592)$ & $(-1.356,\ -0.832)$ \\*
$\beta_{7}$ & $(-2.615,\ -2.124)$ & $(-1.895,\ -1.404)$ & $(-2.180,\ -1.690)$ \\*
$\beta_{8}$ & $(-1.511,\ 1.791)$ & $(-1.595,\ 1.707)$ & $(-1.584,\ 1.717)$ \\*
$\beta_{9}$ & $(-1.921,\ 2.449)$ & $(-1.988,\ 2.383)$ & $(-1.972,\ 2.399)$ \\*
$\beta_{10}$ & $(0.294,\ 0.671)$ & $(0.580,\ 0.958)$ & $(0.594,\ 0.971)$ \\*
$\beta_{11}$ & $(-2.022,\ 1.599)$ & $(-2.018,\ 1.603)$ & $(-2.021,\ 1.600)$ \\
\end{longtable}
\endgroup

\begingroup
\normalsize
\setlength{\tabcolsep}{5pt}
\renewcommand{\arraystretch}{1.12}
\begin{longtable}{lccc}
\caption{95\% posterior intervals for the coefficients in the LaLonde NSW linear regression. (Global contamination, seed = 84, $\lambda = 10$)}\label{tab:lalonde_ci_full}\\
\toprule
Coefficient & Clean posterior & Contaminated LMC posterior & WGDA \\
\midrule
\endfirsthead
\multicolumn{4}{l}{\tablename\ \thetable\ (continued)}\\
\toprule
Coefficient & Clean posterior & Contaminated LMC posterior & WGDA \\
\midrule
\endhead
\midrule
\multicolumn{4}{r}{Continued on the next page}\\
\endfoot
\bottomrule
\endlastfoot
\multicolumn{4}{l}{\textit{Exponential contamination}}\\*
$\beta_1$ & $(-2.596,\ 2.806)$ & $(-2.688,\ 2.713)$ & $(-2.652,\ 2.750)$ \\*
$\beta_2$ & $(-1.115,\ 2.178)$ & $(-1.233,\ 2.060)$ & $(-1.160,\ 2.133)$ \\*
$\beta_3$ & $(-1.539,\ 2.236)$ & $(-1.563,\ 2.211)$ & $(-1.553,\ 2.221)$ \\*
$\beta_4$ & $(-1.983,\ 2.095)$ & $(-1.984,\ 2.094)$ & $(-1.971,\ 2.107)$ \\*
$\beta_5$ & $(-1.775,\ 2.936)$ & $(-1.890,\ 2.821)$ & $(-1.822,\ 2.889)$ \\*
$\beta_6$ & $(12.026,\ 15.284)$ & $(8.218,\ 11.476)$ & $(10.656,\ 13.914)$ \\*
$\beta_7$ & $(3.921,\ 7.501)$ & $(2.298,\ 5.878)$ & $(3.278,\ 6.858)$ \\*
$\beta_8$ & $(0.076,\ 0.078)$ & $(0.077,\ 0.080)$ & $(0.075,\ 0.078)$ \\*
$\beta_9$ & $(0.622,\ 0.630)$ & $(0.427,\ 0.435)$ & $(0.421,\ 0.429)$ \\*
$\beta_{10}$ & $(-1.281,\ 2.555)$ & $(-1.435,\ 2.401)$ & $(-1.339,\ 2.497)$ \\
\addlinespace
\multicolumn{4}{l}{\textit{Laplace contamination}}\\*
$\beta_1$ & $(-2.596,\ 2.806)$ & $(-1.344,\ 1.570)$ & $(-1.301,\ 1.613)$ \\*
$\beta_2$ & $(-1.115,\ 2.178)$ & $(-1.804,\ 2.086)$ & $(-1.734,\ 2.155)$ \\*
$\beta_3$ & $(-1.539,\ 2.236)$ & $(-1.422,\ 1.904)$ & $(-1.409,\ 1.917)$ \\*
$\beta_4$ & $(-1.983,\ 2.095)$ & $(-2.039,\ 1.996)$ & $(-2.032,\ 2.004)$ \\*
$\beta_5$ & $(-1.775,\ 2.936)$ & $(-1.135,\ 1.484)$ & $(-1.072,\ 1.547)$ \\*
$\beta_6$ & $(12.026,\ 15.284)$ & $(9.335,\ 12.245)$ & $(11.634,\ 14.544)$ \\*
$\beta_7$ & $(3.921,\ 7.501)$ & $(2.786,\ 6.025)$ & $(3.755,\ 6.993)$ \\*
$\beta_8$ & $(0.076,\ 0.078)$ & $(0.094,\ 0.097)$ & $(0.092,\ 0.095)$ \\*
$\beta_9$ & $(0.622,\ 0.630)$ & $(0.459,\ 0.466)$ & $(0.453,\ 0.460)$ \\*
$\beta_{10}$ & $(-1.281,\ 2.555)$ & $(-1.844,\ 2.627)$ & $(-1.752,\ 2.719)$ \\
\addlinespace
\multicolumn{4}{l}{\textit{Normal contamination}}\\*
$\beta_1$ & $(-2.596,\ 2.806)$ & $(-1.472,\ 1.793)$ & $(-1.432,\ 1.833)$ \\*
$\beta_2$ & $(-1.115,\ 2.178)$ & $(-1.175,\ 2.211)$ & $(-1.106,\ 2.280)$ \\*
$\beta_3$ & $(-1.539,\ 2.236)$ & $(-1.670,\ 1.778)$ & $(-1.656,\ 1.792)$ \\*
$\beta_4$ & $(-1.983,\ 2.095)$ & $(-1.366,\ 1.638)$ & $(-1.358,\ 1.647)$ \\*
$\beta_5$ & $(-1.775,\ 2.936)$ & $(-1.462,\ 1.831)$ & $(-1.397,\ 1.897)$ \\*
$\beta_6$ & $(12.026,\ 15.284)$ & $(7.656,\ 10.988)$ & $(9.981,\ 13.312)$ \\*
$\beta_7$ & $(3.921,\ 7.501)$ & $(2.160,\ 5.735)$ & $(3.142,\ 6.717)$ \\*
$\beta_8$ & $(0.076,\ 0.078)$ & $(0.104,\ 0.107)$ & $(0.102,\ 0.105)$ \\*
$\beta_9$ & $(0.622,\ 0.630)$ & $(0.424,\ 0.432)$ & $(0.417,\ 0.426)$ \\*
$\beta_{10}$ & $(-1.281,\ 2.555)$ & $(-1.312,\ 2.017)$ & $(-1.217,\ 2.112)$ \\
\addlinespace
\multicolumn{4}{l}{\textit{Cauchy contamination}}\\*
$\beta_1$ & $(-2.596,\ 2.806)$ & $(-1.715,\ 2.140)$ & $(-1.674,\ 2.181)$ \\*
$\beta_2$ & $(-1.115,\ 2.178)$ & $(-1.049,\ 1.998)$ & $(-0.982,\ 2.066)$ \\*
$\beta_3$ & $(-1.539,\ 2.236)$ & $(-2.014,\ 1.704)$ & $(-2.004,\ 1.713)$ \\*
$\beta_4$ & $(-1.983,\ 2.095)$ & $(-2.191,\ 1.671)$ & $(-2.182,\ 1.679)$ \\*
$\beta_5$ & $(-1.775,\ 2.936)$ & $(-1.566,\ 1.934)$ & $(-1.500,\ 1.999)$ \\*
$\beta_6$ & $(12.026,\ 15.284)$ & $(8.173,\ 12.103)$ & $(10.403,\ 14.333)$ \\*
$\beta_7$ & $(3.921,\ 7.501)$ & $(2.190,\ 6.014)$ & $(3.085,\ 6.909)$ \\*
$\beta_8$ & $(0.076,\ 0.078)$ & $(0.075,\ 0.078)$ & $(0.073,\ 0.076)$ \\*
$\beta_9$ & $(0.622,\ 0.630)$ & $(0.444,\ 0.454)$ & $(0.438,\ 0.448)$ \\*
$\beta_{10}$ & $(-1.281,\ 2.555)$ & $(-1.454,\ 2.321)$ & $(-1.367,\ 2.407)$ \\
\addlinespace
\multicolumn{4}{l}{\textit{Uniform contamination}}\\*
$\beta_1$ & $(-2.596,\ 2.806)$ & $(-1.344,\ 1.570)$ & $(-1.302,\ 1.613)$ \\*
$\beta_2$ & $(-1.115,\ 2.178)$ & $(-1.804,\ 2.086)$ & $(-1.734,\ 2.155)$ \\*
$\beta_3$ & $(-1.539,\ 2.236)$ & $(-1.422,\ 1.904)$ & $(-1.410,\ 1.917)$ \\*
$\beta_4$ & $(-1.983,\ 2.095)$ & $(-2.039,\ 1.996)$ & $(-2.032,\ 2.004)$ \\*
$\beta_5$ & $(-1.775,\ 2.936)$ & $(-1.135,\ 1.484)$ & $(-1.072,\ 1.547)$ \\*
$\beta_6$ & $(12.026,\ 15.284)$ & $(9.333,\ 12.243)$ & $(11.632,\ 14.542)$ \\*
$\beta_7$ & $(3.921,\ 7.501)$ & $(2.785,\ 6.024)$ & $(3.754,\ 6.992)$ \\*
$\beta_8$ & $(0.076,\ 0.078)$ & $(0.094,\ 0.096)$ & $(0.092,\ 0.095)$ \\*
$\beta_9$ & $(0.622,\ 0.630)$ & $(0.460,\ 0.467)$ & $(0.453,\ 0.460)$ \\*
$\beta_{10}$ & $(-1.281,\ 2.555)$ & $(-1.844,\ 2.626)$ & $(-1.752,\ 2.719)$ \\
\end{longtable}
\endgroup

\begingroup
\normalsize
\setlength{\tabcolsep}{5pt}
\renewcommand{\arraystretch}{1.12}
\begin{longtable}{lccc}
\caption{95\% posterior intervals for the three coefficients in the reduced LaLonde NSW regression. (Global contamination, seed = 84, $\lambda = 10$)}\label{tab:lalonde_control_ci_full}\\
\toprule
Coefficient & Clean posterior & Contaminated LMC posterior & WGDA \\
\midrule
\endfirsthead
\multicolumn{4}{l}{\tablename\ \thetable\ (continued)}\\
\toprule
Coefficient & Clean posterior & Contaminated LMC posterior & WGDA \\
\midrule
\endhead
\midrule
\multicolumn{4}{r}{Continued on the next page}\\
\endfoot
\bottomrule
\endlastfoot
\multicolumn{4}{l}{\textit{Exponential contamination}}\\*
$\beta_1$ & $(3.3642,\ 6.6602)$ & $(2.2248,\ 5.5208)$ & $(3.1271,\ 6.4231)$ \\*
$\beta_2$ & $(0.7546,\ 0.7551)$ & $(0.6099,\ 0.6103)$ & $(0.6096,\ 0.6100)$ \\*
$\beta_3$ & $(9.1957,\ 13.0531)$ & $(5.9506,\ 9.8080)$ & $(7.8127,\ 11.6701)$ \\
\addlinespace
\multicolumn{4}{l}{\textit{Laplace contamination}}\\*
$\beta_1$ & $(3.3642,\ 6.6602)$ & $(2.2155,\ 5.5115)$ & $(3.1157,\ 6.4117)$ \\*
$\beta_2$ & $(0.7546,\ 0.7551)$ & $(0.6093,\ 0.6097)$ & $(0.6090,\ 0.6094)$ \\*
$\beta_3$ & $(9.1957,\ 13.0531)$ & $(5.9296,\ 9.7869)$ & $(7.7868,\ 11.6442)$ \\
\addlinespace
\multicolumn{4}{l}{\textit{Normal contamination}}\\*
$\beta_1$ & $(3.3642,\ 6.6602)$ & $(1.6999,\ 5.2799)$ & $(2.5265,\ 6.1065)$ \\*
$\beta_2$ & $(0.7546,\ 0.7551)$ & $(0.6080,\ 0.6084)$ & $(0.6077,\ 0.6081)$ \\*
$\beta_3$ & $(9.1957,\ 13.0531)$ & $(5.9308,\ 9.6647)$ & $(7.7231,\ 11.4570)$ \\
\addlinespace
\multicolumn{4}{l}{\textit{Cauchy contamination}}\\*
$\beta_1$ & $(3.3642,\ 6.6602)$ & $(2.0719,\ 5.7315)$ & $(2.9725,\ 6.6322)$ \\*
$\beta_2$ & $(0.7546,\ 0.7551)$ & $(0.5658,\ 0.5664)$ & $(0.5656,\ 0.5661)$ \\*
$\beta_3$ & $(9.1957,\ 13.0531)$ & $(6.7872,\ 10.1771)$ & $(8.7154,\ 12.1053)$ \\
\addlinespace
\multicolumn{4}{l}{\textit{Uniform contamination}}\\*
$\beta_1$ & $(3.3642,\ 6.6602)$ & $(2.2154,\ 5.5114)$ & $(3.1156,\ 6.4116)$ \\*
$\beta_2$ & $(0.7546,\ 0.7551)$ & $(0.6093,\ 0.6097)$ & $(0.6090,\ 0.6095)$ \\*
$\beta_3$ & $(9.1957,\ 13.0531)$ & $(5.9284,\ 9.7858)$ & $(7.7854,\ 11.6428)$ \\
\end{longtable}
\endgroup

\end{document}